\pdfoutput=1
\documentclass[11pt]{article}

\usepackage[utf8]{inputenc}
\usepackage[T1]{fontenc}
\usepackage{mathpazo}
\usepackage[left=0.82in,right=0.82in,top=0.80in,bottom=0.82in]{geometry}
\usepackage{microtype}
\usepackage{amsmath,amssymb,amsthm}
\usepackage{booktabs,multirow}
\usepackage{graphicx}
\usepackage{subcaption}
\usepackage{adjustbox}
\usepackage{etoolbox}
\usepackage{placeins}
\usepackage{xcolor}
\usepackage{enumitem}
\usepackage{algorithm}
\usepackage{algpseudocode}
\usepackage[numbers,sort&compress]{natbib}
\usepackage[
  colorlinks=true,
  linkcolor=blue!55!black,
  citecolor=teal!60!black,
  urlcolor=blue!55!black
]{hyperref}

\newif\ifintable
\AtBeginEnvironment{table}{\intabletrue}
\AfterEndEnvironment{table}{\intablefalse}
\BeforeBeginEnvironment{tabular}{\ifintable\begin{adjustbox}{max width=\linewidth}\fi}
\AfterEndEnvironment{tabular}{\ifintable\end{adjustbox}\fi}

\newcommand{\method}{\textsc{DCMD-Bridge}}
\newcommand{\E}{\mathbb{E}}
\newcommand{\R}{\mathbb{R}}
\newcommand{\tr}{\mathrm{tr}}
\newcommand{\erank}{\mathrm{erank}}
\newcommand{\ov}{\mathrm{ov}}
\newcommand{\Diag}{\mathrm{Diag}}
\newcommand{\DKL}{D_{\mathrm{KL}}}
\newcommand{\norm}[1]{\left\|#1\right\|}

\newcommand{\cA}{\mathsf{A}}
\newcommand{\cW}{\mathsf{W}}

\newtheorem{proposition}{Proposition}

\title{\vspace{-2.2em}\textbf{Decoupled Dual-Consumer Manifold Distillation:\\
Accelerating Frozen Hierarchical Speech Models}}

\author{
  Yixuan Tang\thanks{Correspondence: \texttt{tangyixuan@stu2022.jnu.edu.cn}.}\\[3pt]
  {\small Jinan University}\\[2pt]
  {\small Code: \url{https://github.com/tangdoou/DCMD-Bridge}}\\[1pt]
  {\small Checkpoints \& Audio Demos: \url{https://huggingface.co/tangdoou/DCMD-Bridge}}
}

\date{\vspace{-2.0em}}

\begin{document}
\maketitle

\vspace{-2pt}
\hrule height 0.5pt
\vspace{6pt}
{\small\setlength{\parskip}{3pt}
\noindent\textbf{Abstract.}\;
Serial residual vector quantization (RVQ) decoding takes $65\%$ of static-KV CUDA graph latency in Qwen3-Omni-30B-A3B, $82\%$ in Sesame CSM-1B, and up to $89\%$ under fused vLLM-Omni Talker decoding. Naive truncation breaks closed-loop generation; single-space resynthesis and isotropic $L_2$ bridges degrade at shallow depths. Jacobian analysis identifies two causes: consumers respond on low-rank slices ($1.9$--$36.4\times$ effective-rank compression) with $33\%$--$93\%$ disjoint subspaces, while $90\%$--$98\%$ of dropped variance is unpredictable ($R^2{<}0.10$), shrinking $L_2$ norms to $0.33\times$. We introduce \method{}, pairing two stateless single-frame heads with optional frozen linear anchors trained via end-to-end nonlinear distillation through each frozen consumer. With pretrained weights frozen, each truncated frame compiles into a single full-frame static CUDA graph. On Qwen3-Omni, $K{=}4$ accelerates standalone graphs $1.9\times$ and fused vLLM-Omni Talker decoding $2.1\times$--$2.8\times$ with near-native automated quality on bilingual ($4.20$ vs.\ $4.27$ UTMOS; $3.8\%$ vs.\ $3.3\%$ word/character error rate, ERR) and zero-shot multimodal speech ($4.18$ vs.\ $4.25$ UTMOS; $0.8\%$ ERR). On 32-codebook CSM-1B across 31 unseen speakers, $K{=}8/4$ reach $2.5{\times}/3.3{\times}$ speedups, outperforming tuned $L_2$ MLPs by up to $+1.93$ UTMOS; omitting only the backbone anchor (Asym-Skip) cuts bridge weights, eliminates runaways ($100\%$ EOS), reaches $3.74/3.52$ UTMOS ($3.76$ native; $2.25\%/1.72\%$ WER), and transfers zero-shot to expressive bilingual prosody and 3-turn conversations.
}
\vspace{4pt}
\hrule height 0.5pt
\vspace{6pt}

\section{Introduction}
\label{sec:intro}

Real-time speech generation in omni-modal and conversational language models relies on hierarchical residual vector quantization (RVQ) decoders~\citep{xu2025qwen3omni,sesame2025csm1b}. Each $80$\,ms audio frame pairs a temporal backbone step for one coarse semantic token ($\mathrm{cb}_0$) with $Q{-}1$ serial depth steps for the remaining acoustic codebooks. Under standard PyTorch execution on an NVIDIA A800 GPU, standalone decoding takes $71$--$82$\,ms/frame on Qwen3-Omni-30B-A3B and Sesame CSM-1B, nearing or exceeding the $80$\,ms frame budget. Capturing each frame inside a static CUDA graph removes Python launch overhead and MoE host synchronization, cutting standalone latency over $3.5\times$ to $20$--$22$\,ms/frame. Even after graph capture, the serial depth loop still dominates frame latency. Its 15 steps in Qwen3-Omni and 31 steps in CSM-1B consume $65\%$ and $82\%$ of frame time, while neural waveform synthesis stays under $0.9\%$ (Table~\ref{tab:profiling}).

A direct way to cut this latency is to truncate the serial depth loop to $K \ll Q{-}1$ steps while keeping the backbone, depth decoder, and vocoder weights frozen. In these models, however, each frame's RVQ tokens feed two distinct frozen consumers through separate embedding tables: the next-frame autoregressive backbone and the streaming waveform decoder. Under teacher forcing, replacing dropped codebooks $q > K$ with their uniform codebook-table mean $\mu_{\mathrm{tab}}$ looks benign on Qwen3-Omni ($3.5\%$ error at $K{=}4$ under unpenalized greedy decoding). In closed-loop rollouts, however, generation breaks down once those truncated sums feed back into the backbone. Greedy error climbs to $26\%$ with half of utterances failing to emit end-of-speech, and official stochastic decoding with a repetition penalty still suffers $12\%$ error for $K{=}4$ and $97\%$ for $K{=}2$.

Existing post-hoc fixes leave one or both bottlenecks unresolved. Codec resynthesis~\citep{liu2024codecresynthesis,schmidttraub2026gir} targets only the waveform decoder, so autoregressive feedback goes uncompensated and projecting its estimate into the backbone space adds distortion. Isotropic Euclidean $L_2$ regression remains viable under moderate truncation on Qwen3-Omni, yet closed-loop quality drops sharply at shallow depths ($K{=}2$ on Qwen3-Omni; $K{=}8$ and $K{=}4$ on CSM-1B). Backbone LoRA~\citep{hu2022lora} still needs a dedicated waveform bridge and alters native weights when active, while lossless RVQ speculative decoding~\citep{durmus2026rvqspec} trades fixed static graph shapes for exact token recovery; we compare both directly in Sections~\ref{sec:qwen_results} and~\ref{sec:related}.

Input--output Jacobian analysis of the autoregressive backbone $\cA$ and waveform decoder $\cW$ on Qwen3-Omni and CSM-1B traces these failures to two distinct causes (Figure~\ref{fig:geometry}, Table~\ref{tab:geometry}). Geometrically, although dropped RVQ residuals span high-rank ambient spaces, each frozen consumer responds to a narrow low-rank slice, and the two consumers' sensitive subspaces overlap weakly once pulled back into shared context space. Narrow per-target bottlenecks therefore suffice, yet a single shared bridge leaks nullspace error into the other consumer's sensitive directions, requiring independent heads ($\theta_\cA \perp \theta_\cW$). Statistically, most fine-codebook variance is conditionally unpredictable from shallow prefixes; an isotropic $L_2$ regressor therefore hedges toward the conditional mean and collapses residual norm to roughly a third of native scale. Feeding norm-shrunk embeddings into a nonlinear waveform decoder damps high-frequency harmonics, while feeding them back into the autoregressive backbone compounds exposure drift and breaks end-of-speech termination. Recovering shallow-depth fidelity therefore requires differentiating directly through each frozen consumer rather than fitting Euclidean residuals.

Guided by both findings, we introduce \method{}, a non-intrusive dual-head bridge for frozen hierarchical speech models (Figure~\ref{fig:arch_pipeline}). Two independent stateless $k{=}1$ heads read a shared causal descriptor $x_t$ built from depth-$K$ states and prefix embeddings, mapping separately into $\cA$ and $\cW$ via consumer distillation on 180--400 offline teacher-forced utterances. Each head pairs a zero-initialized nonlinear bottleneck with an optional frozen linear anchor ($\gamma_m \in \{0,1\}$) toggled independently per consumer. Because both heads are feed-forward with fixed shapes, the truncated $K$-step depth loop and dual-head injection execute directly inside the captured frame graph with zero pretrained weight drift. Our main contributions are:
\begin{enumerate}[leftmargin=1.6em,itemsep=2pt,topsep=2pt]
  \item \textbf{Profiling and Jacobian diagnosis} (Sections~\ref{sec:problem}--\ref{sec:theory}). Post-capture profiling on Qwen3-Omni and CSM-1B isolates the serial depth loop and rules out $\mathrm{cb}_0$ entropy gating; Propositions~\ref{prop:mse}--\ref{prop:drift} and Section~\ref{sec:theory_verify} separate subspace geometry from conditional-entropy curvature (Appendix~\ref{app:proofs}).
  \item \textbf{Non-intrusive manifold distillation} (Sections~\ref{sec:method}, \ref{sec:ablations}). \method{} trains two independent $k{=}1$ heads sequentially on one GPU via consumer distillation, keeping all pretrained weights frozen with zero native-mode drift while allowing independent per-consumer linear anchoring ($\gamma_m \in \{0,1\}$).
  \item \textbf{Full-frame static CUDA graph execution} (Sections~\ref{sec:method}, \ref{sec:systems_mm}). Compiling the temporal backbone, truncated depth loop, and dual heads into one static CUDA graph speeds up standalone PyTorch by up to $3.3\times$, lowers 2-GPU pipelined real-time factor (RTF) by $1.44\times$, and reaches $2.1\times$--$4.1\times$ on Stage-1 Talker decoding inside fused vLLM-Omni.
  \item \textbf{Cross-architecture evaluation} (Section~\ref{sec:results}). Across bilingual Qwen3-Omni, 31 unseen CSM-1B speakers, and zero-shot multimodal, expressive bilingual prosody ($N{=}60$), and 3-turn cross-speaker conversations ($N{=}48$), \method{} preserves near-native automated quality, outperforms tuned $L_2$ MLPs without LoRA edits, and tracks independent waveform and emotion metrics.
\end{enumerate}
\section{Problem Formulation and Hardware Bottleneck}
\label{sec:problem}

\subsection{Dual-Consumer Hierarchical RVQ Decoding}
Consider a frozen streaming speech model operating at $12.5$\,Hz, or $80$\,ms per frame, over discrete RVQ tuples $c_t = (c_{t,0}, c_{t,1}, \dots, c_{t,Q-1})$ with $c_{t,q} \in \{0,\dots,V_q{-}1\}$, where $Q{=}16$ on Qwen3-Omni and $Q{=}32$ on CSM-1B. Each frame $t$ executes three stages:
\begin{enumerate}[leftmargin=1.6em,itemsep=1pt,topsep=1pt]
  \item The temporal autoregressive backbone $\cA$ reads the previous summed embedding $s^{(\cA)}_{t-1} \in \R^{d_\cA}$, together with any multimodal or prompt context, to produce hidden state $h_t \in \R^{d_\cA}$, which determines both the coarse semantic token $c_{t,0} \sim p_t(\cdot \mid s^{(\cA)}_{<t})$ and the conditioning state for all subsequent depth-decoder steps.
  \item Conditioned on $(h_t, c_{t,0})$, a serial depth decoder $\mathcal{D}$, instantiated as Qwen3-Omni's multi-token prediction (MTP) depth decoder or CSM-1B's depth transformer, runs $Q{-}1$ sequential steps to emit fine residual tokens $c_{t,1},\dots,c_{t,Q-1}$ and hidden states $z_{t,1},\dots,z_{t,Q-1}$; under depth-$K$ truncation, $\mathcal{D}(h_t, c_{t,0})$ emits the retained prefix $c_{t,1:K}$ and state $z_{t,K}$.
  \item Separate frozen lookup tables $\{E^{(\cA)}_q\}_{q=0}^{Q-1}$ and $\{E^{(\cW)}_q\}_{q=0}^{Q-1}$ form two distinct embedding sums:
  \begin{equation}
    s^{(m)}_t = \sum_{q=0}^{Q-1} E^{(m)}_q[c_{t,q}] \in \R^{d_m}, \qquad m \in \{\cA, \cW\},
    \label{eq:full_sum}
  \end{equation}
  Here $s^{(\cA)}_t$ feeds back into $\cA$ at frame $t{+}1$ to close the autoregressive loop, while $s^{(\cW)}_{1:T}$ drives the frozen waveform decoder $\cW$ to synthesize $24$\,kHz audio via the causal ConvNet \texttt{Qwen3OmniMoeCode2Wav} with $d_\cW{=}1024$ on Qwen3-Omni or Mimi with $d_\cW{=}512$ on CSM-1B (on CSM-1B, $E^{(\cW)}_q \in \R^{V_q \times 512}$ absorbs Mimi's frozen linear \texttt{output\_proj} from its 256-dimensional quantizer codebooks, which is exact by linearity).
\end{enumerate}

When the serial depth loop stops after $K \in \{0,\dots,Q{-}1\}$ steps, $Q{-}1{-}K$ sequential passes are omitted and each sum splits into an observed prefix and a dropped tail residual:
\begin{equation}
  s^{(m)}_{t,\le K} = \sum_{q=0}^{K} E^{(m)}_q[c_{t,q}], \qquad
  r^{(m)}_{t,>K} = \sum_{q=K+1}^{Q-1} E^{(m)}_q[c_{t,q}] = \mu^{(m)}_{>K} + y^{(m)}_t,
  \label{eq:trunc_decomp}
\end{equation}
where $\mu^{(m)}_{>K}$ is a constant offset and $y^{(m)}_t := r^{(m)}_{t,>K} - \mu^{(m)}_{>K}$ is the centered residual target. The offset is either the uniform table mean $\mu^{(m)}_{\mathrm{tab}} := \sum_{q=K+1}^{Q-1} \frac{1}{V_q}\sum_{v=0}^{V_q-1} E^{(m)}_q[v]$ over the codebook tables, computed in closed form from frozen weights, or the empirical mean $\mu^{(m)}_{\mathrm{emp}}$ over calibration frames. From quantities already computed up to step $K$, we assemble the causal frame descriptor
\begin{equation}
  x_t = \begin{cases}
    \big[h_t,\; z_{t,K},\; E^{(\cA)}_K[c_{t,K}],\; s^{(\cA)}_{t,\le K},\; s^{(\cW)}_{t,\le K}\big], & K \ge 1,\\
    \big[h_t,\; s^{(\cA)}_{t,0},\; s^{(\cW)}_{t,0}\big], & K = 0,
  \end{cases}
  \label{eq:features}
\end{equation}
whose width is $d_{\mathrm{in}} = 3 d_\cA + d_{\mathcal{D}} + d_\cW$ for $K \ge 1$ with depth-decoder hidden size $d_{\mathcal{D}}{=}1024$. Here $x_t$ concatenates the final depth-step embedding $E^{(\cA)}_K[c_{t,K}]$ as an explicit depth-$K$ boundary feature with both cumulative prefixes $s^{(\cA)}_{t,\le K}$ and $s^{(\cW)}_{t,\le K}$; we omit a duplicate $E^{(\cW)}_K[c_{t,K}]$ slice because $z_{t,K}$ and $s^{(\cW)}_{t,\le K}$ already encode the depth-$K$ acoustic prefix while avoiding an extra $d_\cW$ input block. This yields $d_{\mathrm{in}} = 5120$ on Qwen3-Omni ($3072$ at $K{=}0$) and $d_{\mathrm{in}} = 7680$ on CSM-1B. Our goal is to learn lightweight predictors $\hat{y}^{(m)}_t = f^{(m)}_{\theta_m}(x_t)$ that supply $\hat{s}^{(m)}_t = s^{(m)}_{t,\le K} + \mu^{(m)}_{>K} + \hat{y}^{(m)}_t$ while keeping $\cA$, $\mathcal{D}$, $\cW$, and every embedding table frozen.

\subsection{Hardware Profiling and Truncation Diagnostics}
Single-GPU profiling on an NVIDIA A800 quantifies the serial bottleneck before and after graph capture (Table~\ref{tab:profiling}). Although the full Qwen3-Omni-30B-A3B checkpoint houses its bulk parameters in a 48-layer Thinker, the standalone speech-generation subsystem (a 20-layer 3B-A0.3B MoE Talker, MTP depth decoder, and Code2Wav vocoder) occupies roughly $8.1$\,GiB in BF16. Under unfused HuggingFace PyTorch execution, standalone speech decoding takes $71.0$\,ms/frame ($\mathrm{RTF}{=}0.888$) on Qwen3-Omni and $82.48$\,ms/frame with $\mathrm{RTF}{=}1.031$ on CSM-1B. Adding the unscaled 48-layer Thinker LLM and Code2Wav on two A800 GPUs yields an eager end-to-end RTF of $1.073$ serial and $0.966$ pipelined on Qwen3-Omni (Table~\ref{tab:mm_e2e_timing}). Full-frame static-KV CUDA graphs (Unified CG in Table~\ref{tab:profiling}) cut standalone single-GPU latency by $3.5\times$ on Qwen3-Omni to $20.09$\,ms/frame ($\texttt{max\_seq}{=}384$) and by $3.7\times$ on CSM-1B to $22.46$\,ms/frame. Inside each captured frame, the serial depth loop takes $65.2\%$, or $13.10$\,ms, on Qwen3-Omni and $81.6\%$, or $18.33$\,ms, on CSM-1B, while waveform decoding accounts for under $0.9\%$ of standalone Talker CG time on Qwen3-Omni and $0.26\%$ of CG end-to-end time on CSM-1B.

Before designing a learned bridge, we tested training-free dynamic per-frame depth gating over 12 causal uncertainty proxies on 20 bilingual utterances covering $1{,}950$ frames, with the full protocol and proxy list in Appendix~\ref{app:diagnostics}. Coarse token entropy $H(\mathrm{cb}_0)$ shows almost no correlation with oracle per-frame depth $K^*$ or continuous acoustic distortion $D_{K=2}$ (Spearman $\rho{=}0.051$ and $0.073$), and post-step-1 entropy $H(\mathrm{cb}_1)$ reaches only $\rho{=}0.276$ under the strictest distortion tolerance. Variable depth per frame would also break static CUDA graph shapes, so we fix a uniform low $K$ per graph and reconstruct the omitted tail in latent space.

Paired open-loop and closed-loop truncation diagnostics on $N{=}30$ unpenalized greedy Qwen3-Omni utterances with uniform table-mean fill $\hat{y}^{(m)}_t \equiv 0$ show how naive truncation breaks along both paths (Appendix Table~\ref{tab:app_open_vs_closed}). On the autoregressive side, teacher-forced $K{=}4$ speech remains at $3.52\%$ AVG ERR and $3.190$ UTMOS, while closed-loop exposure drift degrades output to $25.71\%$ ERR, $2.286$ UTMOS, $2.47\times$ length drift, and $50\%$ EOS completion; under $K{=}2$, errors climb to $60.00\%$ ERR and $37\%$ EOS. On the waveform side, conditional-expectation regression shrinks residual norms to $0.33$--$0.34\times$ of ground truth and damps high-frequency harmonics inside the frozen vocoder (Appendix Table~\ref{tab:app_open_loop_diag}).

\begin{table}[htbp]
\centering
\caption{Per-frame latency decomposition on one NVIDIA A800 80GB GPU (BF16, $B{=}1$, $12.5$\,Hz / $80$\,ms frames). Standalone Unified CG measurements use $\texttt{max\_seq}{=}384$ on Qwen3-Omni.}
\label{tab:profiling}
\small
\setlength{\tabcolsep}{5pt}
\begin{tabular}{llrrr}
\toprule
Architecture & Stage / Runtime Component & Eager / HF & Unified CG & Share / Ref. \\
\midrule
\multirow{4}{*}{\shortstack[l]{\textbf{Qwen3-Omni-30B-A3B}\\(16-cb RVQ, $Q{-}1{=}15$)}}
 & Talker 20L MoE \texttt{cb0} (ms/frame) & 23.94 & 6.99 & 34.8\% (CG) \\
 & 15-step MTP depth decoder (ms/frame) & 47.10 & 13.10 & \textbf{65.2\% (CG)} \\
 & Code2Wav ConvNet (12f / 100f, ms) & 7.31 / 17.55 & -- & 0.87\% (CG Talker)$^\dagger$ \\
 & Steady 100f Talker RTF & 0.888 & 0.257 & Table~\ref{tab:mm_e2e_timing} (2-GPU E2E) \\
\midrule
\multirow{4}{*}{\shortstack[l]{\textbf{Sesame CSM-1B}\\(32-cb Mimi, $Q{-}1{=}31$)}}
 & 16L Dense Llama-3 backbone (ms/frame) & -- & 4.13 & 18.4\% (CG) \\
 & Full frame w/ 31-step Depth (ms/frame) & 82.48 & 22.46 & \textbf{81.6\% (Depth)} \\
 & Mimi waveform decoder (100f, ms) & 5.96 & -- & 0.26\% (CG E2E)$^\ddagger$ \\
 & Steady 100f E2E RTF & 1.031 & 0.282 & -- \\
\bottomrule
\end{tabular}
\vspace{2pt}

{\scriptsize $^\dagger$Code2Wav share of standalone CG Talker ($17.55$\,ms / $2.01$\,s); unscaled 2-GPU 48L Thinker E2E RTF appears in Table~\ref{tab:mm_e2e_timing}. $^\ddagger$Mimi share of CG E2E ($5.96$\,ms / $2.25$\,s). Benchmarks use unfused HuggingFace PyTorch kernels; see Section~\ref{sec:systems_mm} for fused vLLM-Omni kernels.}
\end{table}

\section{Consumer-Jacobian Geometry and Theoretical Analysis}
\label{sec:theory}

\subsection{Cross-Architecture Consumer-Jacobian Analysis}
\begin{figure}[htbp]
  \centering
  \includegraphics[width=\textwidth]{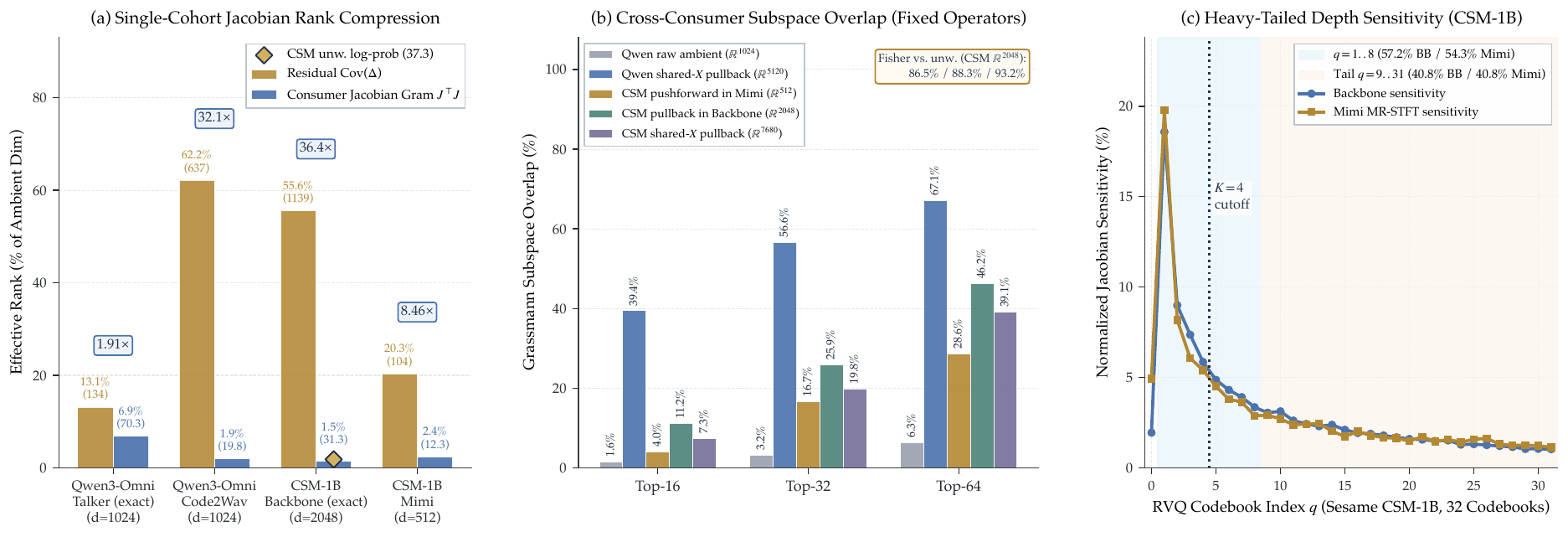}
  \caption{Cross-architecture consumer-Jacobian geometry analysis on Qwen3-Omni ($K{=}2$) and Sesame CSM-1B ($K{=}4$). (a)~Residual covariance vs.\ consumer Jacobian effective rank compression. (b)~Cross-consumer Grassmann subspace overlap in raw ambient and pullback spaces, with the exact Fisher vs.\ unweighted comparison. (c)~Per-codebook sensitivity tail on 32-cb CSM-1B.}
  \label{fig:geometry}
\end{figure}

We compare the centered residual covariance $\Sigma_\Delta^{(m)} = \mathrm{Cov}(y^{(m)}_t)$ of each frozen consumer $m \in \{\cA, \cW\}$ against its input--output sensitivity Gram matrix. On held-out cohorts of $n_{\mathrm{utt}}{=}12$ utterances for Qwen3-Omni and $n_{\mathrm{utt}}{=}16$ for CSM-1B, we estimate this Gram matrix with $M{=}12$ Hutchinson Rademacher vector-Jacobian probes per utterance:
\begin{itemize}[leftmargin=1.4em,itemsep=1pt,topsep=1pt]
  \item For backbone $\cA$ with next-token distributions $p_s = \mathrm{softmax}(\ell_s(s^{(\cA)}_{<s}))$ over vocabulary size $V$, we draw per-frame Rademacher vectors $r_s \in \{\pm 1\}^V$ and run reverse-mode differentiation on $\sum_s \log p_s^\top (\sqrt{p_s}\odot r_s)$ over the full sequence. This pass produces unbiased sequence-level probes $g_t = \sum_{s > t} (\partial \log p_s / \partial s^{(\cA)}_t)^\top (\sqrt{p_s}\odot r_s) \in \R^{d_\cA}$, whose sequence outer-product expectation equals the exact sequence-level KL Gauss--Newton Hessian $H_{\mathrm{KL}}(s^*)$ (Appendix~\ref{app:proofs}); we also compute unweighted log-probability probes $g_t^{\mathrm{unw}} = \sum_{s > t} (\partial \log p_s / \partial s^{(\cA)}_t)^\top r_s$ for comparison.
  \item For waveform decoder $\cW$, we draw $r \in \{\pm 1\}^{d_\phi}$ over the flattened differentiable multi-resolution log-magnitude STFT output $\phi(s^{(\cW)}_{1:T}) \in \R^{d_\phi}$ and compute per-frame vector-Jacobian products $g_t = (\partial \phi / \partial s^{(\cW)}_t)^\top r \in \R^{d_\cW}$. Because $\phi$ outputs log-magnitude STFT frames, this waveform VJP captures log-magnitude STFT squared-$L_2$ curvature at scale $\sim 10^5$, while exact MR-STFT combines normalized Frobenius spectral convergence with log-magnitude $L_1$.
\end{itemize}
Following Jacobian--spectral--Grassmann subspace diagnostics~\citep{liu2026moegeometry}, we measure effective dimensionality via the Roy--Vetterli spectral-entropy effective rank~\citep{roy2007erank}, $\erank(G) = \exp(-\sum_i p_i \ln p_i)$ with $p_i = \lambda_i(G) / \sum_j \lambda_j(G)$, and compare top-$r$ orthonormal eigenspaces $U, V \in \R^{d\times r}$ through normalized Grassmann overlap $\ov_r(U, V) = \frac{1}{r}\|U^\top V\|_F^2$ against random isotropic baseline $r/d$. Normalized per-codebook Jacobian sensitivity in Figure~\ref{fig:geometry}c is $\tilde{\alpha}_q^{(m)} = \alpha_q^{(m)} / \sum_{q'=0}^{Q-1}\alpha_{q'}^{(m)}$ with $\alpha_q^{(m)} = \sum_{u,m',t} |g_{u,m',t}^\top E^{(m)}_q[c_{u,t,q}]|$.

\begin{table}[htbp]
\centering
\caption{Consumer-Jacobian geometry analysis on Qwen3-Omni ($K{=}2$, $n_{\mathrm{utt}}{=}12$) and CSM-1B ($K{=}4$, $n_{\mathrm{utt}}{=}16$, $M{=}12$ Hutchinson probes). Panel~(a) reports top-32 spectral energy of the Jacobian Gram $G$ (\textbf{Jac.\ Top-32}) and residual-covariance $\Sigma_\Delta$ variance outside that subspace (\textbf{Resid.\ in Top-32$^\perp$}). Panel~(b) reports normalized Grassmann overlap (random baseline $r/d$ in parentheses).}
\label{tab:geometry}
\footnotesize
\setlength{\tabcolsep}{4pt}
\begin{tabular}{llrrrrr}
\toprule
\multicolumn{7}{l}{\textbf{(a) Effective Rank Compression and Residual Variance in Top-32 Jacobian Complement}} \\
Model & Consumer (Probe) & Cov.\ $\erank$ (\% dim) & Jac.\ $\erank$ (\% dim) & Comp. & Jac.\ Top-32 (\%) & Resid.\ in Top-32$^\perp$ (\%) \\
\midrule
Qwen3-Omni ($K{=}2$) & Talker ($\mathbb{R}^{1024}$, exact Fisher) & 134.49 (13.13) & 70.26 (6.86) & 1.91$\times$ & 72.6 & 90.1 \\
Qwen3-Omni ($K{=}2$) & Talker ($\mathbb{R}^{1024}$, unw.\ probe) & 134.49 (13.13) & 96.58 (9.43) & 1.39$\times$ & 66.3 & -- \\
Qwen3-Omni ($K{=}2$) & Code2Wav ($\mathbb{R}^{1024}$, MR-STFT) & 636.53 (62.16) & \textbf{19.80 (1.93)} & \textbf{32.15$\times$} & 90.7 & \textbf{94.1} \\
\midrule
CSM-1B ($K{=}4$) & Backbone ($\mathbb{R}^{2048}$, exact Fisher) & 1138.70 (55.60) & \textbf{31.28 (1.53)} & \textbf{36.40$\times$} & 87.7 & \textbf{98.4} \\
CSM-1B ($K{=}4$) & Backbone ($\mathbb{R}^{2048}$, unw.\ probe) & 1138.70 (55.60) & 37.32 (1.82) & 30.51$\times$ & 85.0 & 98.4 \\
CSM-1B ($K{=}4$) & Mimi ($\mathbb{R}^{512}$, MR-STFT) & 104.11 (20.33) & \textbf{12.30 (2.40)} & 8.46$\times$ & 91.5 & 81.8 \\
\bottomrule
\end{tabular}

\vspace{4pt}
\setlength{\tabcolsep}{4pt}
\begin{tabular}{llcccc}
\toprule
\multicolumn{6}{l}{\textbf{(b) Cross-Consumer Grassmann Subspace Overlap (\%, Random Baseline $r/d$ in Parentheses)}} \\
Model (Probe) & Comparison Space & Top-16 (\%) & Top-32 (\%) & Top-64 (\%) & Diagnostic \\
\midrule
Qwen3-Omni ($K{=}2$) & Raw ambient ($\mathbb{R}^{1024}$ vs.\ $\mathbb{R}^{1024}$) & 1.56 (1.56) & 3.23 (3.12) & 6.32 (6.25) & Unaligned tables \\
Qwen3-Omni ($K{=}2$) & Pullback in Talker ($\mathbb{R}^{1024}$) & 7.29 (1.56) & 17.59 (3.12) & 23.47 (6.25) & $R^2_{T\to C}=0.412$ \\
Qwen3-Omni ($K{=}2$) & Pullback in Code2Wav ($\mathbb{R}^{1024}$) & 32.27 (1.56) & 43.13 (3.12) & 52.93 (6.25) & $R^2_{C\to T}=0.888$ \\
Qwen3-Omni ($K{=}2$) & Pullback in shared $X$ ($\mathbb{R}^{5120}$) & 39.43 (0.31) & 56.61 (0.62) & 67.12 (1.25) & Coord.-invariant \\
\midrule
CSM-1B ($K{=}4$, unw.) & Pushforward in Mimi ($\mathbb{R}^{512}$) & 4.14 (3.12) & 16.22 (6.25) & 28.80 (12.50) & $R^2_{B\to M}=0.819$ \\
CSM-1B ($K{=}4$, unw.) & Pullback in shared $X$ ($\mathbb{R}^{7680}$) & 5.61 (0.21) & 20.76 (0.42) & 39.61 (0.83) & Coord.-invariant \\
CSM-1B ($K{=}4$) & Exact Fisher vs.\ unw.\ ($\mathbb{R}^{2048}$) & \textbf{86.50} (0.78) & \textbf{88.34} (1.56) & \textbf{93.22} (3.12) & High agreement \\
CSM-1B ($K{=}4$, exact Fisher) & Pushforward in Mimi ($\mathbb{R}^{512}$) & 4.03 (3.12) & 16.69 (6.25) & 28.64 (12.50) & $R^2_{B\to M}=0.819$ \\
CSM-1B ($K{=}4$, exact Fisher) & Pullback in Backbone ($\mathbb{R}^{2048}$) & 11.16 (0.78) & 25.85 (1.56) & 46.23 (3.12) & $R^2_{B\to M}=0.819$ \\
CSM-1B ($K{=}4$, exact Fisher) & Pullback in Mimi ($\mathbb{R}^{512}$, deg.) & 1.38 (3.12) & 4.02 (6.25) & 10.22 (12.50) & $R^2_{M\to B}=0.059$ \\
CSM-1B ($K{=}4$, exact Fisher) & Pullback in shared $X$ ($\mathbb{R}^{7680}$) & 7.34 (0.21) & 19.82 (0.42) & 39.08 (0.83) & Coord.-invariant \\
\bottomrule
\end{tabular}
\vspace{2pt}

{\scriptsize Note: \textbf{Jac.\ Top-32} and \textbf{Resid.\ in Top-32$^\perp$} in Panel~(a) evaluate two distinct matrices, $G$ and $\Sigma_\Delta$, and therefore do not sum to $100\%$. The dash (--) in Panel~(a) indicates that the secondary unweighted Qwen3-Omni Talker probe was not projected onto residual covariance.}
\end{table}

In all four consumers, sensitivity concentrates into a thin slice of the ambient embedding space (Table~\ref{tab:geometry}, Figure~\ref{fig:geometry}). Residual covariance $\Sigma_\Delta$ spans $13\%$--$62\%$ of ambient dimension ($\erank{=}104.11$--$1138.70$), yet the consumer Jacobian Grams occupy only $1.5\%$--$6.9\%$, with $\erank{=}12.30$--$70.26$. Between $81.8\%$ and $98.4\%$ of residual variance lies outside the top-32 sensitive directions, corresponding to $1.91\times$--$36.40\times$ effective-rank compression. On CSM-1B, exact probability-weighted Fisher probes agree closely with unweighted log-probability probes ($86.5\%$--$93.2\%$ top-16/32/64 overlap) and reduce effective rank further from $37.32$ to $31.28$. As Proposition~\ref{prop:mse}(b) formalizes next, the effective rank of a constrained linear map depends on the cross-operator $G^{1/2}\Sigma_{yx}\Sigma_x^{-1/2}$ rather than on $G$ alone. When a bridge adds a nonlinear bottleneck atop a full-rank frozen linear anchor (Section~\ref{sec:method}), the bottleneck width controls only the rank of the nonlinear correction beyond the linear conditional mean; accordingly, 3-speaker Qwen3-Omni operates reliably with a 16-dimensional nonlinear bottleneck despite $\erank(G){=}70.26$, while 331-speaker CSM-1B requires a 256-dimensional bottleneck.

The two consumers inside the same model also attend to different directions (Table~\ref{tab:geometry}b). Raw ambient overlap on Qwen3-Omni remains near random chance ($3.23\%$ for top-32), and coordinate-invariant pullback into shared context $X$ still leaves $33\%$--$61\%$ disjoint ($39.4\%$--$67.1\%$ overlap for top-16/32/64). Misalignment is wider on CSM-1B: overlap stays below $50\%$ in every basis, drops to $7.34\%$--$39.08\%$ for top-16/32/64 in shared $X$ ($19.82\%$ for top-32, leaving $61\%$--$93\%$ disjoint), and falls to $4.02\%$ when Backbone sensitivity is pulled into Mimi, because the reverse linear map $M \to B$ predicts Backbone embeddings poorly ($R^2_{M\to B}{=}0.059$ vs.\ $R^2_{B\to M}{=}0.819$). A single-space bridge mapped from one consumer into the other loses directions that the second consumer relies on.

\subsection{Formal Propositions}
Our formal analysis addresses two design questions, illustrated in Figure~\ref{fig:geom_intuition} with proofs in Appendix~\ref{app:proofs}. First (\textbf{architecture}): under finite capacity, how narrow can each bottleneck be, and why can the two consumers not share one embedding space? Local tangent-plane geometry answers both: Propositions~\ref{prop:mse}(a--b) show that low-rank consumer sensitivity permits narrow per-consumer bottlenecks (such as 16 dimensions on 3-speaker Qwen3-Omni), while Proposition~\ref{prop:pullback} shows that $33\%$--$93\%$ cross-consumer disjointness creates nullspace leakage under single-space transfer and requires independent heads ($\theta_\cA \perp \theta_\cW$); Proposition~\ref{prop:drift} complements this with closed-loop compounding bounds and monotonic across-$K$ open-loop floors. Second (\textbf{objective}): why do even full-rank $G$-weighted static quadratic surrogates fail at shallow depths? Proposition~\ref{prop:mse}(c) traces this gap to high conditional uncertainty, cross-frame Hessian coupling, and non-quadratic vocoder curvature separating true consumer risk from static $\frac{1}{2}\mathrm{Pooled}\,G$, which we test directly in Section~\ref{sec:theory_verify} (Table~\ref{tab:prop_verify}).

\begin{figure}[htbp]
  \centering
  \includegraphics[width=\textwidth]{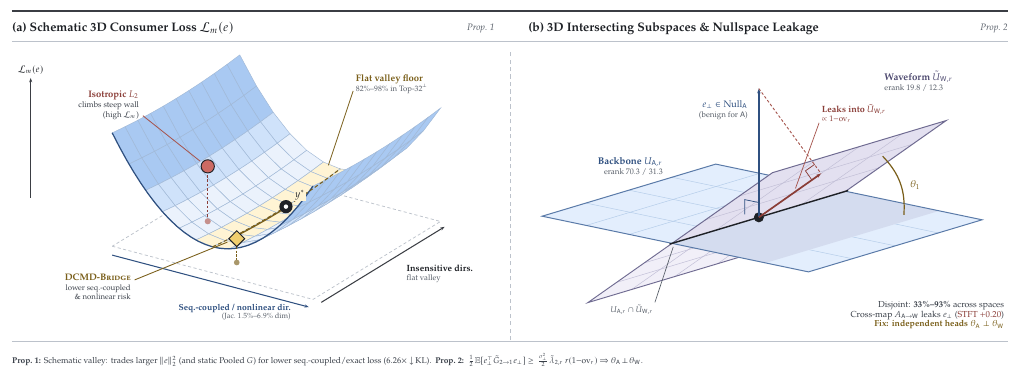}
  \caption{Geometric intuition for \method{}. (a)~Consumer sensitivity concentrates along a narrow manifold spanning $1.5\%$--$6.9\%$ of ambient dimension, while $82\%$--$98\%$ of residual variance lies outside the top-32 directions. End-to-end nonlinear distillation accepts larger ambient $\|e\|_2^2$ around the shrunk conditional mean to lower sequence-coupled and true consumer losses, cutting exact KL by $6.26\times$ on CSM-1B (Table~\ref{tab:prop_verify}). (b)~Pulled-back consumer subspaces remain $33\%$--$93\%$ disjoint in shared input space $X$ (and $54\%$--$89\%$ disjoint in CSM-1B backbone space, Table~\ref{tab:geometry}b), so an isotropic backbone nullspace error $e_\perp \in \mathrm{Null}_\cA$ with per-coordinate variance $\sigma_\perp^2$ and total nullspace energy $(d_\cA{-}r)\sigma_\perp^2$ leaks into $\tilde{U}_{\cW,r}$ under cross-space transfer $A_{\cA\to\cW}$ and motivates independent heads $\theta_\cA \perp \theta_\cW$.}
  \label{fig:geom_intuition}
\end{figure}

\begin{proposition}[Finite-Capacity and Regularized MSE Mismatch Under Low-Rank Consumer Jacobians]
\label{prop:mse}
Let $G \in \R^{d\times d}$ be a PSD consumer sensitivity Gram matrix with eigenvalues $\lambda_1 \ge \dots \ge \lambda_d \ge 0$, top-$r$ projector $P_r = \sum_{i=1}^r u_i u_i^\top$, and tail projector $P_r^\perp = I - P_r$. Define $\mathcal{R}_2(e) = \E[\norm{e}_2^2]$ and $\mathcal{R}_G(e) = \frac{1}{2}\E[e^\top G e]$ for error $e = \hat{y} - y$.
\begin{enumerate}[label=(\alph*),leftmargin=1.8em,itemsep=1pt,topsep=1pt]
  \item \textbf{Spectral risk sandwich:} Every predictor satisfies
  \begin{equation}
    \frac{\lambda_r}{2}\E[\norm{P_r e}_2^2] \;\le\; \mathcal{R}_G(e) \;\le\; \frac{\lambda_1}{2}\E[\norm{P_r e}_2^2] + \frac{\lambda_{r+1}}{2}\E[\norm{P_r^\perp e}_2^2].
    \label{eq:prop1_sandwich}
  \end{equation}
  When $\lambda_{r+1}/\lambda_1 \ll 1$, a consumer-aligned predictor can lower $\mathcal{R}_G$ while incurring larger nullspace error $\E[\norm{P_r^\perp e}_2^2]$ and higher total $\mathcal{R}_2$.
  \item \textbf{Regularized linear and low-rank mismatch:} For zero-mean features $x \in \R^p$ with $\Sigma_x = V\Diag(\sigma_j)V^\top \succ 0$ and $\Sigma_{yx} = \E[yx^\top]$, Tikhonov-regularized $G$-optimal regression applies anisotropic eigen-shrinkage $\frac{\lambda_i}{\lambda_i\sigma_j + \gamma}$ (zeroing $\ker(G)$), whereas isotropic Ridge applies uniform shrinkage $\frac{1}{\sigma_j + \gamma}$. Under $\mathrm{rank}(W) \le d_b$, isotropic MSE retains top-$d_b$ singular vectors of $\Sigma_{yx}\Sigma_x^{-1/2}$, whereas $G$-weighted reduced-rank regression targets $G^{1/2}\Sigma_{yx}\Sigma_x^{-1/2}$.
  \item \textbf{Beyond-tangent-plane caveat:} Although an unconstrained Bayes oracle $f^*(x) = \E[y\mid x]$ minimizes $\mathcal{R}_G$ for any $x$-independent PSD $G$, isotropic MSE can depart from consumer-optimal prediction through capacity allocation~(b), sequence-coupled cross-frame Hessians $H_{ts}$ ($t \neq s$), and non-quadratic consumer curvature where the conditional mean is generally not Bayes-optimal: $\E[\mathcal{L}(\E[y\mid x], y)] > \min_{f} \E[\mathcal{L}(f(x), y)]$.
\end{enumerate}
\end{proposition}

\begin{proposition}[Coordinate-Invariant Pullback and Linear Single-Space Non-Transferability]
\label{prop:pullback}
Consider two frozen consumers on $\R^{d_1}, \R^{d_2}$ with Gram matrices $G_1, G_2 \succeq 0$, optimal linear cross-space map $y_2 = A_{1\to 2}y_1 + \xi_{1\to 2}$, and transferred predictor $\hat{y}_2 = A_{1\to 2}\hat{y}_1$ with $\hat{y}_1 = y_1 + e_1$.
\begin{enumerate}[label=(\alph*),leftmargin=1.8em,itemsep=1pt,topsep=1pt]
  \item \textbf{Pullback risk decomposition:} Under the orthogonality condition $\E[\xi_{1\to 2}e_1^\top] = 0$,
  \begin{equation}
    \mathcal{R}_{G_2}(A_{1\to 2}\hat{y}_1) = \frac{1}{2}\E[\xi_{1\to 2}^\top G_2 \xi_{1\to 2}] + \frac{1}{2}\E[e_1^\top \tilde{G}_{2\to 1} e_1], \qquad \tilde{G}_{2\to 1} := A_{1\to 2}^\top G_2 A_{1\to 2}.
    \label{eq:prop2_decomp}
  \end{equation}
  \item \textbf{Nullspace-leakage lower bound:} Let $U_{1,r}$ and $\tilde{U}_{2,r}$ span the top-$r$ eigenspaces of $G_1$ and $\tilde{G}_{2\to 1}$, with $r$-th eigenvalue $\tilde{\lambda}_{2,r}$ of $\tilde{G}_{2\to 1}$. For any consumer-1 isotropic nullspace error with per-coordinate variance $\sigma_\perp^2$ (covariance $\E[e_1 e_1^\top] = \sigma_\perp^2 P_{1,r}^\perp$, total nullspace energy $(d_1{-}r)\sigma_\perp^2$),
  \begin{equation}
    \frac{1}{2}\E[e_1^\top \tilde{G}_{2\to 1} e_1] \;\ge\; \frac{\sigma_\perp^2}{2}\,\tilde{\lambda}_{2,r}\, r\,\big(1 - \ov_r(U_{1,r}, \tilde{U}_{2,r})\big).
    \label{eq:prop2_lb}
  \end{equation}
  \item \textbf{Coordinate invariance in shared context $X$:} Pulling both Gram matrices back through the linear readouts $B_m = \Sigma_{y_m x}\Sigma_x^{-1}$ yields $\bar{G}_m = B_m^\top G_m B_m \in \R^{p\times p}$, whose top-$r$ Grassmann overlap is invariant to independent orthogonal reparameterizations $(Q_1, Q_2) \in O(d_1)\times O(d_2)$.
\end{enumerate}
\end{proposition}

\begin{proposition}[Closed-Loop Exposure Compounding and Monotonic Open-Loop Across-$K$ Floors]
\label{prop:drift}\mbox{}
\begin{enumerate}[label=(\alph*),leftmargin=1.8em,itemsep=1pt,topsep=1pt]
  \item \textbf{Quadratic compounding:} Let $\tilde{c}_t := c_{t,0:K}$ denote the retained discrete prefix at frame $t$, and condition on discrete prefix histories $\tilde{c}_{1:t-1}$. Under a fixed-kernel approximation in which the bridged next-prefix kernel $\hat{p}_t(\cdot \mid \tilde{c}_{1:t-1}) := p(\cdot \mid \hat{s}^{(\cA)}_{1:t-1}(\tilde{c}_{1:t-1}))$ treats $\hat{s}^{(\cA)}_{1:t-1}$ as a deterministic function of $\tilde{c}_{1:t-1}$, if expected teacher-forced KL obeys $\E_{d^*_t}[\DKL(p^*_t \| \hat{p}_t)] \le \epsilon_{\mathrm{TF}}$ for all $t \le T$, then prefix total variation satisfies $\sum_{t=1}^T \mathrm{TV}(d^*_t, \hat{d}_t) \le \frac{T(T-1)}{2}\sqrt{\epsilon_{\mathrm{TF}}/2}$. When the bridge descriptor $x_t$ also consumes closed-loop continuous states $(h_t, z_{t,K})$ that deviate from teacher-forced states on the same discrete prefix with one-step discrepancy $\epsilon_{\mathrm{state}} := \max_t \E_{\tilde{c}_{1:t-1}\sim d^*_t}[\mathrm{TV}(\hat{p}^{\mathrm{CL}}_t, \hat{p}^{\mathrm{TF}}_t)]$, the bound becomes $\sum_{t=1}^T \mathrm{TV}(d^*_t, \hat{d}_t) \le \frac{T(T-1)}{2}\big(\sqrt{\epsilon_{\mathrm{TF}}/2} + \epsilon_{\mathrm{state}}\big)$. Under linearized hidden dynamics $\delta h_t = A_t \delta h_{t-1} + B_t e^{(\cA)}_{t-1}$ ($\delta h_0{=}0$) with $\norm{A_t}_2 \le \rho$,
  \begin{equation}
    \norm{\delta h_t}_2 \;\le\; \sum_{j=0}^{t-1} \rho^{t-1-j} \norm{B_{j+1} e^{(\cA)}_j}_2.
    \label{eq:prop3_lin}
  \end{equation}
  \item \textbf{Monotonicity across depth $K$:} For nested causal filtrations $\mathcal{F}_{t,K_1} \subseteq \mathcal{F}_{t,K_2}$ ($K_1 < K_2$) and any $G \succeq 0$, the Bayes-optimal quadratic risk $\mathcal{R}^*_{G}(K) = \min_{f \in \mathcal{F}_{t,K}} \E[\norm{G^{1/2}(f - s^{(m)}_t)}_2^2]$ satisfies
  \begin{equation}
    \mathcal{R}^*_{G}(K_1) - \mathcal{R}^*_{G}(K_2) = \E\!\left[\norm{G^{1/2}\big(\E[s^{(m)}_t \mid \mathcal{F}_{t,K_2}] - \E[s^{(m)}_t \mid \mathcal{F}_{t,K_1}]\big)}_2^2\right] \ge 0.
    \label{eq:prop3_mono}
  \end{equation}
\end{enumerate}
\end{proposition}

\paragraph{Scope of local geometry.}
Propositions~\ref{prop:mse}(a--b) and~\ref{prop:pullback} are local, open-loop results; Appendix~\ref{app:proofs} gives the full derivation of the $\epsilon_{\mathrm{state}}$ term in Proposition~\ref{prop:drift}(a) alongside the ideal-orthogonality ($\E[\xi_{1\to 2}e_1^\top]{=}0$) and finite-sample caveats of Propositions~\ref{prop:mse}(a--b) and~\ref{prop:pullback}. The continuous-state discrepancy $\epsilon_{\mathrm{state}}$ directly governs the closed-loop linear-anchor choice in Sections~\ref{sec:method}, \ref{sec:csm_results}, and~\ref{sec:ablations}, while Proposition~\ref{prop:drift}(b) governs open-loop Bayes risk rather than individual rollouts. Propositions~\ref{prop:mse}(a--b) and~\ref{prop:pullback} explain why narrow, independent heads suffice, but leave open why static $G$-weighted quadratic surrogates break down at shallow depths (Proposition~\ref{prop:mse}c); Section~\ref{sec:theory_verify} measures this gap on held-out utterances.

\subsection{Empirical Verification: Sequence-Coupled Risk vs.\ Static Proxies}
\label{sec:theory_verify}
To separate static tangent-plane accuracy from sequence-coupled and exact consumer losses, we evaluate held-out prediction errors $e_{u,t} = \hat{y}_{u,t} - y_{u,t}$ with $M{=}12$ per-utterance Hutchinson probes $g_{u,m,t}$ over $U$ utterances of length $T_u$ totaling $N{=}\sum_u T_u$ frames. With the uncentered empirical Gram $\bar{G} = \frac{1}{M N}\sum_{u,m,t} g_{u,m,t} g_{u,m,t}^\top$ and its top-32 eigenvector projector $P_{\mathrm{row},32} = \sum_{i=1}^{32} u_i u_i^\top$, we compute three quadratic diagnostics for Table~\ref{tab:prop_verify} and Appendix Table~\ref{tab:app_prop_verify}:
\begin{equation}
\begin{aligned}
  \tfrac{1}{2}\mathrm{Pooled}\,G &= \frac{1}{2N}\sum_{t=1}^{N} e_t^\top \bar{G} e_t,
  &\qquad
  \tfrac{1}{2}\mathrm{Local}\,G_t &= \frac{1}{2U}\sum_{u=1}^{U}\frac{1}{M T_u}\sum_{m=1}^{M}\sum_{t=1}^{T_u}(g_{u,m,t}^\top e_{u,t})^2, \\
  \tfrac{1}{2}\mathrm{Seq}\,G &= \frac{1}{2U}\sum_{u=1}^{U}\frac{1}{M T_u}\sum_{m=1}^{M}\!\Big(\sum_{t=1}^{T_u} g_{u,m,t}^\top e_{u,t}\Big)^{\!2}. &&
\end{aligned}
  \label{eq:quad_risks}
\end{equation}
All three diagnostics share the second-order Taylor scale $\frac{1}{2}e^\top H e$ around $s^*$, making cross-frame coherence visible between columns: on CSM-1B Backbone at $K{=}4$, for example, cross-frame coupling amplifies the end-to-end predictor's $\frac{1}{2}\mathrm{Local}\,G_t = 0.165$ to $\frac{1}{2}\mathrm{Seq}\,G = 0.223$. Table~\ref{tab:prop_verify} compares four predictor families: uniform table-mean fill (Mean-Emb), per-frame $L_2$ regression (Dual-Ridge and FrozenSkip MLP), linear cross-space projection between consumer heads, and end-to-end nonlinear predictors differentiated directly through each frozen consumer (\method{} and its +Perceptual waveform variant; Section~\ref{sec:method}).

On held-out utterances, Table~\ref{tab:prop_verify} separates static quadratic error from true consumer risk as predicted by Proposition~\ref{prop:mse}(c) (Appendix Figure~\ref{fig:theory_rank} and Appendix Tables~\ref{tab:app_prop_verify}--\ref{tab:app_across_k}). On all four consumers, the consumer-distilled predictors (\method{}) incur larger ambient $\norm{e}_2^2$, top-32 error $\norm{P_{\mathrm{row},32} e}_2^2$, and static $\frac{1}{2}\mathrm{Pooled}\,G$ than Dual-Ridge and frozen-skip $L_2$ MLPs. High conditional uncertainty explains why: at $K{=}4$, held-out linear $R^2$ drops to $0.021$ on CSM-1B Backbone, $0.085$ on Mimi, and $0.096$ on Qwen3-Omni Code2Wav, so $90\%$--$98\%$ of residual variance is conditionally unpredictable (Appendix Table~\ref{tab:app_across_k}). In this high-conditional-entropy regime, isotropic $L_2$ regression shrinks residual norms to $0.33$--$0.34\times$ of ground truth to hedge over plausible continuations, while nonlinear distillation restores $0.55$--$0.74\times$ (Appendix Table~\ref{tab:app_open_loop_diag}). Specifically, accepting higher static $\frac{1}{2}\mathrm{Pooled}\,G$ around the shrunk conditional mean lets consumer-distilled heads lower sequence-coupled risk $\frac{1}{2}\mathrm{Seq}\,G$ on three consumers (down $23.4\%$ on CSM-1B Mimi at $K{=}4$) and cut exact CSM-1B Backbone KL by $6.26\times$, from $1.1992$ to $0.1916$. On Qwen3-Omni Code2Wav, $\frac{1}{2}\mathrm{Seq}\,G$ even rises relative to Dual-Ridge while exact MR-STFT drops from $1.0872$ to $0.9673$, and on Qwen3-Omni Talker, non-quadratic softmax curvature under large step sizes likewise separates exact KL from local quadratic surrogates. Thus, minimizing a static $\frac{1}{2}\mathrm{Pooled}\,G$ objective alone (even under full $\bar{G}$ weighting) misses cross-frame Hessian coupling and non-quadratic softmax and vocoder curvature in this regime, motivating direct consumer distillation in Section~\ref{sec:method}.

Cross-space transfer measurements match the subspace-leakage penalty in Proposition~\ref{prop:pullback} (Table~\ref{tab:prop_verify}). On CSM-1B B$\to$M, the pairing with the lowest overlap, linearly mapping a Backbone-distilled head into Mimi degrades teacher-forced STFT to $1.4255$, worse than both Mean-Emb ($1.2253$) and Dual-Ridge ($1.0784$). In the other three pairings, a mapped head improves modestly over isotropic Dual-Ridge, yet dedicated \method{} heads achieve the lowest consumer loss on every target. Under strictly nested prefix evaluation over depth $K$, residual variance and exact KL/STFT also decrease monotonically on both architectures, aligning with Proposition~\ref{prop:drift}(b) (Appendix Table~\ref{tab:app_across_k}).

\begin{table}[htbp]
\centering
\caption{Held-out error-subspace decomposition at aggressive depths (Qwen3-Omni $K{=}2$, $n_{\mathrm{utt}}{=}12$; CSM-1B $K{=}4$, $n_{\mathrm{utt}}{=}16$, $M{=}12$ probes; companion depths in Appendix Table~\ref{tab:app_prop_verify}). Definitions of $\frac{1}{2}\mathrm{Pooled}\,G$, $\frac{1}{2}\mathrm{Local}\,G_t$, and $\frac{1}{2}\mathrm{Seq}\,G$ follow Eq.~(\ref{eq:quad_risks}) in Section~\ref{sec:theory}.}
\label{tab:prop_verify}
\footnotesize
\setlength{\tabcolsep}{4pt}
\begin{tabular}{lrrrrrr}
\toprule
Method & $\|e\|_2^2$ (L2) & $\|P_{\mathrm{row},32} e\|_2^2$ & $\frac{1}{2}\mathrm{Pooled}\,G$ & $\frac{1}{2}\mathrm{Local}\,G_t$ & $\frac{1}{2}\mathrm{Seq}\,G$ & Exact KL / STFT $\downarrow$ \\
\midrule
\multicolumn{7}{l}{\textbf{Qwen3-Omni (K2) --- Talker Consumer} (exact Fisher $\sqrt{p}r$; Exact = cb$_0$ KL $\downarrow$)} \\
Mean-Emb & 3.59 & 0.36 (9.9\%) & 0.306 & 0.205 & 0.244 & 0.8143 \\
Dual-Ridge / FrozenSkip MLP ($L_2$) & 1.87 & 0.14 (7.6\%) & 0.127 & 0.118 & 0.118 & 0.1942 \\
Cross-space C2W$\to$Talker & 2.86 & 0.17 (5.9\%) & 0.154 & 0.107 & 0.103 & 0.1850 \\
\textbf{\method{} (ours)} & 2.39 & 0.17 (6.9\%) & 0.155 & 0.115 & 0.110 & \textbf{0.1504} \\
\midrule
\multicolumn{7}{l}{\textbf{Qwen3-Omni (K2) --- Code2Wav Consumer} (MR-STFT Gram; Exact = MR-STFT $\downarrow$; Prop.\ 1c regime)} \\
Mean-Emb & 12639.6 & 746.7 (5.9\%) & 122798 & 88153 & 132540 & 1.5106 \\
Dual-Ridge / FrozenSkip MLP ($L_2$) & 10792.5 & 505.4 (4.7\%) & 85033 & 85038 & 49086 & 1.0872 \\
Cross-space Talker$\to$C2W & 11399.2 & 498.4 (4.4\%) & 84659 & 106448 & 50493 & 1.0485 \\
\textbf{\method{} (Base MR-STFT)} & 15484.3 & 536.2 (3.5\%) & 92535 & 86524 & 66527 & \textbf{0.9673} \\
\textbf{\method{} (+Perceptual)} & 14695.1 & 536.5 (3.6\%) & 90347 & 89402 & 63718 & \textbf{0.9694} \\
\midrule
\multicolumn{7}{l}{\textbf{Sesame CSM-1B (K4) --- Backbone Consumer} (exact Fisher $\sqrt{p}r$; Exact = cb$_0$ KL $\downarrow$)} \\
Mean-Emb & 566.30 & 8.91 (1.6\%) & 0.261 & 0.206 & 0.318 & 2.5822 \\
Dual-Ridge ($L_2$) & 549.61 & 7.25 (1.3\%) & 0.212 & 0.170 & 0.267 & 1.8672 \\
FrozenSkip MLP ($L_2$) & 557.99 & 6.38 (1.1\%) & 0.187 & 0.155 & 0.239 & 1.1992 \\
Cross-space Mimi$\to$BB & 566.11 & 7.18 (1.3\%) & 0.205 & 0.167 & 0.232 & 1.7177 \\
\textbf{\method{} (ours)} & 599.29 & 7.91 (1.3\%) & 0.248 & 0.165 & 0.223 & \textbf{0.1916} \\
\midrule
\multicolumn{7}{l}{\textbf{Sesame CSM-1B (K4) --- Mimi Consumer} (MR-STFT Gram; Exact = MR-STFT $\downarrow$)} \\
Mean-Emb & 1016.0 & 185.4 (18.2\%) & 329333 & 219644 & 488784 & 1.2253 \\
Dual-Ridge ($L_2$) & 736.4 & 135.8 (18.4\%) & 232929 & 130280 & 373599 & 1.0784 \\
FrozenSkip MLP ($L_2$) & 743.3 & 133.7 (18.0\%) & 220471 & 125198 & 337498 & 1.0427 \\
Cross-space BB$\to$Mimi & 1061.8 & 209.4 (19.7\%) & 332020 & 308300 & 494221 & 1.4255 \\
\textbf{\method{} (ours)} & 1170.0 & 140.5 (12.0\%) & 242031 & 124136 & 258603 & \textbf{0.9735} \\
\bottomrule
\end{tabular}
\end{table}

\section{Method: \texorpdfstring{\method{}}{DCMD-Bridge} and Full-Frame Static CUDA Graph Serving}
\label{sec:method}

\begin{figure}[htbp]
  \centering
  \includegraphics[width=\textwidth]{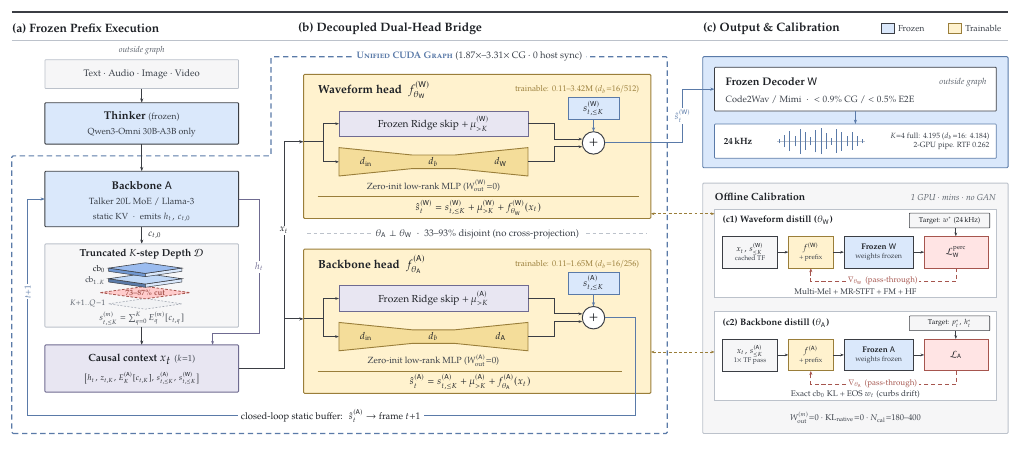}
  \caption{\method{} architecture and training pipeline. (a)~Frozen prefix execution runs the temporal backbone step, the truncated $K$-step RVQ depth loop cutting $73$--$87\%$ of steps, and stateless $k{=}1$ causal feature assembly $x_t$ inside one full-frame static CUDA graph, with the Thinker outside the graph. (b)~Two decoupled zero-initialized heads with optional frozen linear anchors ($\gamma_m \in \{0,1\}$) reconstruct $\hat{s}^{(\cW)}_t$ and closed-loop feedback $\hat{s}^{(\cA)}_t$ with zero host synchronization. (c)~Streaming waveform decoding runs outside the graph, while offline single-GPU calibration independently distills $\theta_\cW$~(c1) and $\theta_\cA$~(c2) through each frozen consumer without updating any pretrained weights.}
  \label{fig:arch_pipeline}
\end{figure}

\subsection{Stateless Dual-Consumer Bridge Architecture}
\method{} decouples truncated decoding into two independent stateless single-frame heads with $k{=}1$, $f^{(\cA)}_{\theta_\cA}: \R^{d_{\mathrm{in}}} \to \R^{d_\cA}$ and $f^{(\cW)}_{\theta_\cW}: \R^{d_{\mathrm{in}}} \to \R^{d_\cW}$, applied to the shared causal descriptor $x_t$ in Eq.~(\ref{eq:features}) without modifying any pretrained weights (Figure~\ref{fig:arch_pipeline}; Propositions~\ref{prop:mse} and~\ref{prop:pullback}):
\begin{equation}
  f^{(m)}_{\theta_m}(x_t) = \gamma_m \underbrace{\big(W^{(m)}_{\mathrm{ridge}}\, x_t + b^{(m)}_{\mathrm{ridge}}\big)}_{\text{optional frozen linear anchor}} + \alpha_m \, W^{(m)}_{\mathrm{out}}\, \psi^{(m)}_{\theta_m}\!\big(\mathrm{LN}(x_t)\big), \qquad \gamma_m \in \{0, 1\}.
  \label{eq:bridge_arch}
\end{equation}
\paragraph{Per-consumer linear anchor and zero-initialized bottleneck.}
When enabled ($\gamma_m{=}1$), each consumer's frozen linear anchor (Ridge skip) $(W^{(m)}_{\mathrm{ridge}}, b^{(m)}_{\mathrm{ridge}})$ is fit in closed form on the calibration split with validation-tuned $\ell_2$ penalty $\lambda_m \in \{10^1,\dots,10^6\}$ and kept frozen during distillation, since AdamW updates on the dense linear map degrade small-sample generalization. The default \textbf{SiLU/learnable-$\alpha$} bottleneck $\psi^{(m)}$ applies $\mathrm{Linear}(d_{\mathrm{in}}, d_b) \to \mathrm{LN} \to \mathrm{SiLU}$ followed by a single residual block $u \mapsto u + \mathrm{Drop}(\mathrm{SiLU}(\mathrm{LN}(\mathrm{Linear}(d_b, d_b)(u))))$, with $W^{(m)}_{\mathrm{out}} \in \R^{d_m \times d_b}$ initialized to zero and scaled by a learnable scalar $\alpha_m$ initialized to $y_{\mathrm{scale}}$ (starting epoch~0 from the frozen linear anchor when $\gamma_m{=}1$). Proposition~\ref{prop:drift}(a) motivates decoupling the binary anchor gates $\gamma_m \in \{0,1\}$ across consumers: because the waveform decoder $\cW$ runs open-loop without state feedback, retaining its frozen linear anchor ($\gamma_\cW{=}1$) stabilizes spectral reconstruction without compounding drift; in contrast, the autoregressive backbone $\cA$ operates in closed loop, where unnormalized linear extrapolation of $\delta h_t$ can amplify $\epsilon_{\mathrm{state}}$ on high-diversity corpora. This asymmetry motivates \textbf{Asym-Skip} ($\gamma{=}(0,1)$, omitting only the backbone anchor) alongside the symmetric baseline \textbf{Sym-Skip} ($\gamma{=}(1,1)$) and anchor-free \textbf{NoSkip} ($\gamma{=}(0,0)$). Dropping the backbone anchor at $\gamma_\cA{=}0$ removes one dense matrix multiply, so static graph latency never exceeds Sym-Skip; main benchmark tables report both the unified Sym-Skip reference and Asym-Skip, while Section~\ref{sec:ablations} evaluates all four $(\gamma_\cA, \gamma_\cW) \in \{0,1\}^2$ settings.

With an unconstrained Ridge intercept $b^{(m)}_{\mathrm{ridge}}$ under $\gamma_m{=}1$, swapping $\mu^{(m)}_{\mathrm{tab}}$ for $\mu^{(m)}_{\mathrm{emp}}$ leaves the linear anchor invariant up to floating-point rounding and affects only $y_{\mathrm{scale}}$ and trust-region normalization on the nonlinear branch (Appendix~\ref{app:protocols}). We adopt zero-data $\mu_{\mathrm{tab}}$ as the default centering offset and compare retrained $\mu_{\mathrm{emp}}$ variants in Section~\ref{sec:results}.

Most bridge parameters reside in the optional frozen linear anchors rather than the trainable bottlenecks, adding negligible memory overhead ($0.02$--$0.03$\,GiB on Qwen3-Omni and $0.00$\,GiB on CSM-1B; Table~\ref{tab:systems}). Trainable weights span $0.11\mathrm{M}$--$5.07\mathrm{M}$ across compact and wide bottlenecks; Appendix Table~\ref{tab:app_protocols_verified} itemizes full per-head counts.

\subsection{Consumer-Specific Nonlinear Manifold Distillation}
Instead of forming $G$ explicitly, we differentiate directly through each frozen consumer along its \emph{consumer manifold}, namely its low-rank Jacobian sensitivity subspace and nonlinear loss geometry. Gradients from the consumer loss follow local Fisher or Gauss--Newton sensitivity directions and capture both cross-frame sequence coupling and non-quadratic vocoder curvature (Proposition~\ref{prop:mse}c). We run the frozen full-depth model once to collect $N_{\mathrm{cal}}$ offline teacher-forced trajectories $(h^*_{1:T}, c_{1:T}, z^*_{1:T,K})$ and calibrate completely independent heads ($\theta_\cA \perp \theta_\cW$) rather than a shared MLP trunk with two linear outputs. Beyond eliminating cross-consumer subspace interference (Proposition~\ref{prop:pullback}), $\theta_\cA$ backpropagates through full-sequence 20-layer MoE or 16-layer Llama passes ($6$--$10$ epochs) while $\theta_\cW$ backpropagates through cropped $24$\,kHz vocoder windows ($12$--$20$ epochs), so decoupled heads calibrate sequentially on one GPU without co-residing backbone and vocoder activation graphs (Appendix~\ref{app:protocols}, Appendix Table~\ref{tab:app_protocols_verified}).

\paragraph{Autoregressive backbone head ($\theta_\cA$).}
From the cached native states $(h^*_t, z^*_{t,K})$, we assemble $x_t$ and run frozen $\cA$ in a single parallel teacher-forced pass over the bridged inputs $\hat{s}^{(\cA)}_{1:T}$ (Appendix~\ref{app:protocols} reports the BF16 parallel-vs.-sequential equivalence check). Full-sequence parallel passes through frozen $\cA$'s self-attention capture cross-frame Hessian coupling to lower $\frac{1}{2}\mathrm{Seq}\,G$, while evaluating $x_t$ on cached teacher-forced states $(h^*_t, z^*_{t,K})$ never subjects $\theta_\cA$ to inference-time hidden perturbations $\delta h_t$ ($\epsilon_{\mathrm{state}}$ in Proposition~\ref{prop:drift}a). Omitting the unnormalized backbone linear anchor ($\gamma_\cA{=}0$, Asym-Skip) therefore curbs closed-loop drift when $\delta h_t$ arises at inference (Section~\ref{sec:ablations}). We minimize
\begin{equation}
  \mathcal{L}_{\cA}(\theta_\cA) = \frac{1}{\sum_t w_t}\sum_{t=1}^{T} w_t\,\DKL\!\Big(p^*_t(\cdot) \;\big\|\; p_t(\cdot \mid \hat{s}^{(\cA)}_{<t})\Big)
  + \beta_{\mathrm{hid}}\,\mathcal{L}_{\mathrm{hid}}
  + \beta_{\mathrm{trust}}\,\frac{\E[\norm{\alpha_\cA W^{(\cA)}_{\mathrm{out}}\psi^{(\cA)}_t}_2^2]}{y_{\mathrm{scale}}^2 + \varepsilon},
  \label{eq:loss_a}
\end{equation}
where $w_t$ upweights the EOS frame by $2.0\times$ on Qwen3-Omni and $2.5\times$ on CSM-1B, $\mathcal{L}_{\mathrm{hid}}$ is variance-normalized hidden-state MSE with $\beta_{\mathrm{hid}}{=}0.25$, and $\beta_{\mathrm{trust}} \in \{0.02, 0.03\}$ regularizes the nonlinear step. This hidden-state term connects Eq.~(\ref{eq:loss_a}) to Proposition~\ref{prop:drift}(a): the drift bound governs the joint retained prefix $\tilde{c}_t = c_{t,0:K}$, while the KL term constrains only $c_{t,0}$. Because depth decoder $\mathcal{D}(h_t, c_{t,0})$ generates $c_{t,1:K}$ conditioned on $h_t$, unrolling $\mathcal{D}$ across every frame of a calibration sequence to compute exact KL on $c_{t,1:K}$ would multiply memory and runtime; matching $\hat{h}_t$ to $h^*_t$ via variance-normalized $\mathcal{L}_{\mathrm{hid}}$ bounds $\mathcal{D}$'s input drift and conditional drift in $c_{t,1:K}$ at zero depth-unroll cost.

\paragraph{Waveform decoder head ($\theta_\cW$).}
Differentiating through the frozen Code2Wav causal ConvNet decoder under basic 4-scale multi-resolution STFT (\textbf{Base MR-STFT}) already saturates near-native acoustic quality at our primary operating depths ($K{=}4$ on Qwen3-Omni; $K{=}8, 4$ on CSM-1B). To provide targeted acoustic refinement under extreme truncation ($K{\le}2$; Section~\ref{sec:ablations}), we augment this loss with a deterministic \textbf{+Perceptual} objective combining 4-scale Slaney-normalized log-Mel, 4-scale MR-STFT, internal feature matching over the pre-transformer, upsampler, and ConvNet decoder blocks, and $\ge 4$\,kHz spectral-energy balance:
\begin{equation}
  \mathcal{L}_{\cW}^{\mathrm{perc}}(\theta_\cW) =
  1.0\,\mathcal{L}_{\mathrm{mel}}
  + 0.5\,\mathcal{L}_{\mathrm{stft}}
  + 0.35\,\mathcal{L}_{\mathrm{pre}}
  + 0.20\,\mathcal{L}_{\mathrm{up}}
  + 0.45\,\mathcal{L}_{\mathrm{dec}}
  + 0.15\,\mathcal{L}_{\mathrm{hf}}.
  \label{eq:loss_w}
\end{equation}
Every spectral and feature-matching term in Eq.~(\ref{eq:loss_w}) is defined formally in Appendix~\ref{app:protocols}. On CSM-1B, we apply the analogous objective through frozen Mimi's 8-layer transformer and SEANet decoder, where transformer and SEANet feature matching $0.35\,\mathcal{L}_{\mathrm{tr}} + 0.45\,\mathcal{L}_{\mathrm{fm}}$ replace the three ConvNet blocks.

\subsection{Full-Frame Static CUDA Graph Execution}
\begin{figure}[htbp]
  \centering
  \includegraphics[width=\textwidth]{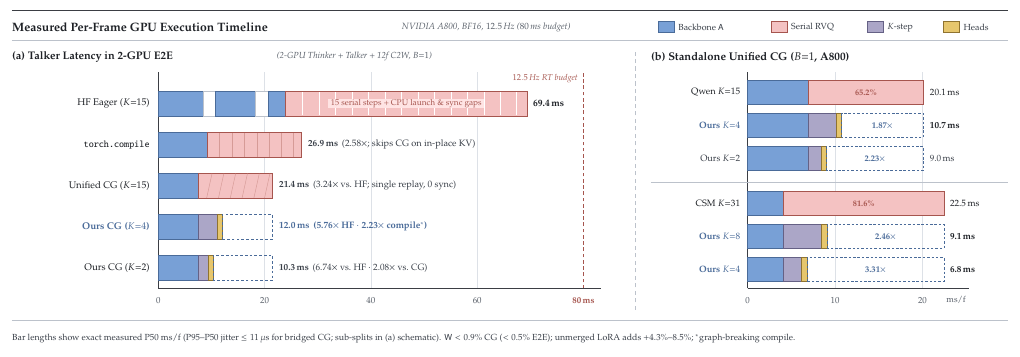}
  \caption{Measured per-frame GPU execution timeline on an NVIDIA A800 in BF16 ($B{=}1$, $80$\,ms frame budget, unfused HF PyTorch kernels). (a)~Talker+MTP per-frame latency inside the 2-GPU multimodal harness on Qwen3-Omni (Table~\ref{tab:mm_e2e_timing}): full-frame static CUDA graph capture (Unified CG) removes HF eager launch/sync gaps ($69.4 \to 21.4$\,ms/f) and avoids \texttt{torch.compile} static-KV graph breaks ($26.9$\,ms/f). \method{} lowers frame time further to $12.0$\,ms/f for $K{=}4$ ($1.78\times$ vs.\ CG, $5.76\times$ vs.\ HF eager) and $10.3$\,ms/f for $K{=}2$. (b)~Standalone Unified CG breakdown on Qwen3-Omni and CSM-1B (Tables~\ref{tab:profiling} and~\ref{tab:systems}), with $1.87\times$--$3.31\times$ speedups and waveform synthesis $\mathsf{W}$ below $0.9\%$ of standalone Talker CG time.}
  \label{fig:cuda_timeline}
\end{figure}

Since both heads are stateless $k{=}1$ feed-forward modules with no dynamic control flow, an entire speech frame compiles into one static CUDA graph per truncation depth $K$ (Algorithm~\ref{alg:dcmd}, Figure~\ref{fig:cuda_timeline}). Each replay of the captured frame graph executes all five stages on device without returning to the host: a temporal backbone step over a pre-allocated static KV cache, $\mathrm{cb}_0$ sampling, $K$ unrolled depth-decoder steps with fixed-shape \texttt{F.embedding} lookups, descriptor assembly $x_t$, and dual-head injection. Keeping all five stages in one static graph removes Python kernel-launch and mid-frame synchronization overhead and avoids the in-place static-KV graph breaks seen under \texttt{torch.compile(reduce-overhead)} in Section~\ref{sec:systems_mm}.

\begin{algorithm}[htbp]
\caption{\method{} Offline Calibration and Full-Frame Static CUDA Graph Inference}
\label{alg:dcmd}
\small
\begin{algorithmic}[1]
\Require Frozen backbone $\cA$, depth decoder $\mathcal{D}$, waveform decoder $\cW$, embedding tables $\{E^{(\cA)}_q, E^{(\cW)}_q\}_{q=0}^{Q-1}$, depth $K \in \{0,\dots,Q{-}1\}$, calibration trajectories $\mathcal{C}$, linear-anchor gates $\gamma_\cA, \gamma_\cW \in \{0,1\}$.
\Statex \textbf{Phase 1: Offline Calibration (Single GPU, All Pretrained Weights Frozen)}
\State Compute centering offsets $\mu^{(m)}_{>K}$ (uniform table mean $\mu_{\mathrm{tab}}$ or calibration $\mu_{\mathrm{emp}}$) for $m \in \{\cA,\cW\}$.
\State Extract $(x_t, y^{(\cA)}_t, y^{(\cW)}_t)$ via Eqs.~(\ref{eq:trunc_decomp})--(\ref{eq:features}) on $\mathcal{C}$.
\State For each consumer with $\gamma_m{=}1$, fit closed-form Ridge $(W^{(m)}_{\mathrm{ridge}}, b^{(m)}_{\mathrm{ridge}})$ via validation $\lambda_m$ grid and freeze anchor weights.
\State Zero-init $W^{(m)}_{\mathrm{out}}$; train $\theta_\cA$ via Eq.~(\ref{eq:loss_a}) through frozen $\cA$ and $\theta_\cW$ via Eq.~(\ref{eq:loss_w}) through frozen $\cW$.
\Statex \textbf{Phase 2: Streaming Inference (Captured Inside One Full-Frame Static CUDA Graph per Frame $t$)}
\For{$t = 1, 2, \dots, T_{\max}$}
  \State $(h_t, p_t) \gets \cA.\text{step}(\hat{s}^{(\cA)}_{t-1};\, \text{static KV cache})$; sample $c_{t,0} \sim p_t$.
  \State Run $K$ unrolled steps of $\mathcal{D}(h_t, c_{t,0}) \to (c_{t,1:K}, z_{t,K})$.
  \State Lookup prefix sums $s^{(m)}_{t,\le K} = \sum_{q=0}^K E^{(m)}_q[c_{t,q}]$ via static \texttt{F.embedding}; assemble $x_t$.
  \State Compute $\hat{s}^{(m)}_t \gets s^{(m)}_{t,\le K} + \mu^{(m)}_{>K} + f^{(m)}_{\theta_m}(x_t)$ for $m \in \{\cA, \cW\}$.
  \State Emit $\hat{s}^{(\cW)}_t$ to chunked waveform decoder $\cW$; copy $\hat{s}^{(\cA)}_t$ to next-frame input buffer.
  \State Check EOS flag outside the inner depth loop; \textbf{break} if $c_{t,0} = \mathrm{EOS}$.
\EndFor
\end{algorithmic}
\end{algorithm}

\section{Experiments}
\label{sec:results}

\subsection{Experimental Setup}
\label{sec:setup}

\paragraph{Models and hardware.}
Unless noted otherwise, all benchmarks evaluate stateless single-frame ($k{=}1$) bridges with trained checkpoints. All calibration and PyTorch CUDA graph runs execute in BF16 on dedicated, idle NVIDIA A800 80GB PCIe GPUs using PyTorch 2.8 with FlashAttention-2 and HuggingFace Transformers. Production fused-kernel benchmarks run on the same hardware in vLLM-Omni 0.32.0 with \texttt{TritonExperts} FusedMoE and FlashAttention-2. We evaluate two frozen $24$\,kHz speech architectures. Qwen3-Omni-30B-A3B \texttt{Instruct}~\citep{xu2025qwen3omni} combines a 48-layer MoE Thinker, a 20-layer MoE Talker with $d_\cA{=}1024$, a 15-step MTP depth decoder with $d_{\mathcal{D}}{=}1024$, and the Code2Wav causal ConvNet with $d_\cW{=}1024$. Sesame CSM-1B~\citep{sesame2025csm1b} pairs a 16-layer dense Llama-3 backbone with $d_\cA{=}2048$, a 31-step depth decoder with $d_{\mathcal{D}}{=}1024$, and a frozen Mimi decoder with $d_\cW{=}512$. Throughout the text and tables, we abbreviate Code2Wav-Only as C2W-Only and use DCMD as compact figure-legend shorthand for \method{}.

\paragraph{Calibration and evaluation splits.}
On Qwen3-Omni, we calibrate on 180 bilingual prompts from \texttt{Seed-TTS-Eval}~\citep{anastassiou2024seedtts}, partitioned into 162 fit and 18 validation utterances across the three built-in voices \texttt{ethan}, \texttt{aiden}, and \texttt{chelsie} for $11{,}588$ frames or $15.5$\,min of audio. Our evaluation separates two distinct forms of zero-shot transfer. \emph{Zero-shot modality transfer} on Qwen3-Omni tests whether text-only calibration on those three built-in voices carries over to unseen audio, image, and video queries, while \emph{zero-shot unseen-speaker generalization} is tested separately via cross-gender leave-one-speaker-out (LOSO) transfer on Qwen3-Omni and on 31 disjoint speakers on CSM-1B. Main bilingual evaluation uses a disjoint held-out set of $N{=}210$ prompts with 105 EN and 105 ZH utterances and 70 per speaker stratified by duration. All arms decode under official stochastic Talker settings with $\tau{=}0.9$, $\mathrm{top\text{-}}k{=}50$, $\mathrm{rep}{=}1.05$, paired item seeds $42{+}i$, and a $240$-frame cap, and core arms are replicated over three paired seeds $\{42, 142, 242\}$ for $630$ rollouts per arm (Table~\ref{tab:qwen_3seed_squim}). Secondary baseline and ablation sweeps use a held-out $N{=}60$ greedy diagnostic split without a repetition penalty.

End-to-end multimodal quality is evaluated on $N{=}36$ disjoint queries, $12$ per modality, to assess cross-modal transfer. The suite pairs 12 held-out audio prompts from \texttt{Seed-TTS-Eval}, 12 real photographs from the authentic subset of \texttt{CASIA2}~\citep{dong2013casia} spanning 8 scene categories, and 12 real videos with native audio from \texttt{CMU-MOSI}~\citep{zadeh2016mosi}, \texttt{MELD}~\citep{poria2019meld}, and \texttt{MER2025}~\citep{lian2025mer2025}. Every arm decodes under official settings with a 400-frame, $32$\,s cap from the same cached reply text generated by the frozen 2-GPU BF16 Thinker, which serves as the Whisper reference transcript; multimodal ERR measures how faithfully the Talker renders that reply rather than VQA accuracy.

On CSM-1B, we draw all $1{,}088$ rows from the three English parquet shards of \texttt{Seed-TTS-Eval} and partition them strictly by speaker identity and transcript into $N_{\mathrm{tr}}{=}400$ fit and $30$ validation utterances from 331 speakers for $17{,}994$ frames or $24.0$\,min. Zero-shot unseen-speaker evaluation runs on 31 disjoint speakers over three paired stochastic seeds $\{42, 142, 242\}$ with $\tau{=}0.9$, $\mathrm{top\text{-}}k{=}50$, and a $200$-frame cap for $120$ rollouts per arm. Calibration-scale ablations use $N{=}42$ greedy utterances from those same 31 speakers under a $160$-frame cap.

To evaluate expressive prosody beyond neutral read speech, we add a zero-shot bilingual suite of $N{=}60$ Qwen3-Omni utterances spanning six emotional and prosodic categories (10 each: anger/urgency, contrastive emphasis, conversational paralinguistics, joy/exclamation, question/surprise, and sadness/hesitation). On CSM-1B, a paired stress suite evaluates $N{=}48$ real 3-turn cross-speaker conversations (8 per category), testing zero-shot transfer from single-turn calibration to 3-turn continuation (Appendix~\ref{app:protocols}).

\paragraph{Metrics and statistical testing.}
Acoustic quality is scored by UTMOS22 (UTMOS)~\citep{saeki2022utmos} and independently cross-checked by TorchAudio-SQUIM~\citep{kumar2023squim}, which supplies reference-free WB-PESQ, STOI, and SI-SDR alongside SQUIM-MOS scored against a non-matching same-speaker reference. Both neural MOS predictors operate on $16$\,kHz resampled speech ($8$\,kHz Nyquist: UTMOS22 via $16$\,kHz self-supervised speech features and TorchAudio-SQUIM via $16$\,kHz resampling), so neither can resolve $8$--$12$\,kHz metallic artifacts or upper-band brightening in $24$\,kHz audio. We therefore pair UTMOS22 and SQUIM with the native $24$\,kHz full-band $>4$\,kHz energy ratio \textbf{HF (med)} (normalized so native equals $1.0$) and open-loop \textbf{LSD} as a complementary multi-band battery. Speaker cosine similarity uses WavLM-base-plus-sv~\citep{chen2022wavlm}: on Qwen3-Omni, \textbf{SIM-O} compares against native full-depth output, while on CSM-1B, \textbf{SIM-P} compares against the audio prompt and \textbf{SIM-N} compares against native $K{=}31$. Intelligibility is measured with Whisper-large-v3-turbo~\citep{radford2023whisper} as English word error rate (EN WER), Chinese character error rate (ZH CER), and their bilingual macro mean (\textbf{AVG ERR}) under greedy decoding and standard text normalization, together with frame-length ratio (\textbf{Len.\ R}) and end-of-sequence (\textbf{EOS}) completion rate. For expressive and multi-turn evaluation, we add acoustic prosody metrics from \texttt{librosa.pyin} (aligned log-$F_0$ correlation and dynamic-range ratio \textbf{F0\,stdR}) and frame-level RMS energy dynamic-range ratio \textbf{RMS\,stdR}, paired with neural emotion fidelity from \texttt{audeering/wav2vec2-large-robust-12-ft-emotion-msp-dim} (1024-d representation cosine similarity \textbf{EmoCos} and 3D arousal/dominance/valence Pearson correlations $r_A / r_D / r_V$). Pairwise deltas and $95\%$ confidence intervals come from $2{,}000$ item-level paired bootstrap resamples (complete interval archive in Appendix Tables~\ref{tab:bootstrap_cis} and~\ref{tab:bootstrap_cis_batchd}). Primary benchmark tables use official stochastic decoding with default stateless $k{=}1$ checkpoints; secondary stress tests and controlled ablations use unpenalized greedy decoding, with secondary checkpoint details consolidated in Appendix~\ref{app:negatives}. Appendix~\ref{app:protocols} and Table~\ref{tab:app_protocols_verified} list complete software versions, split deduplication, normalization rules, and training hyperparameters.

\subsection{Qwen3-Omni-30B-A3B: Main Bilingual Results and Hard Baselines}
\label{sec:qwen_results}

\begin{figure}[htbp]
  \centering
  \includegraphics[width=\textwidth]{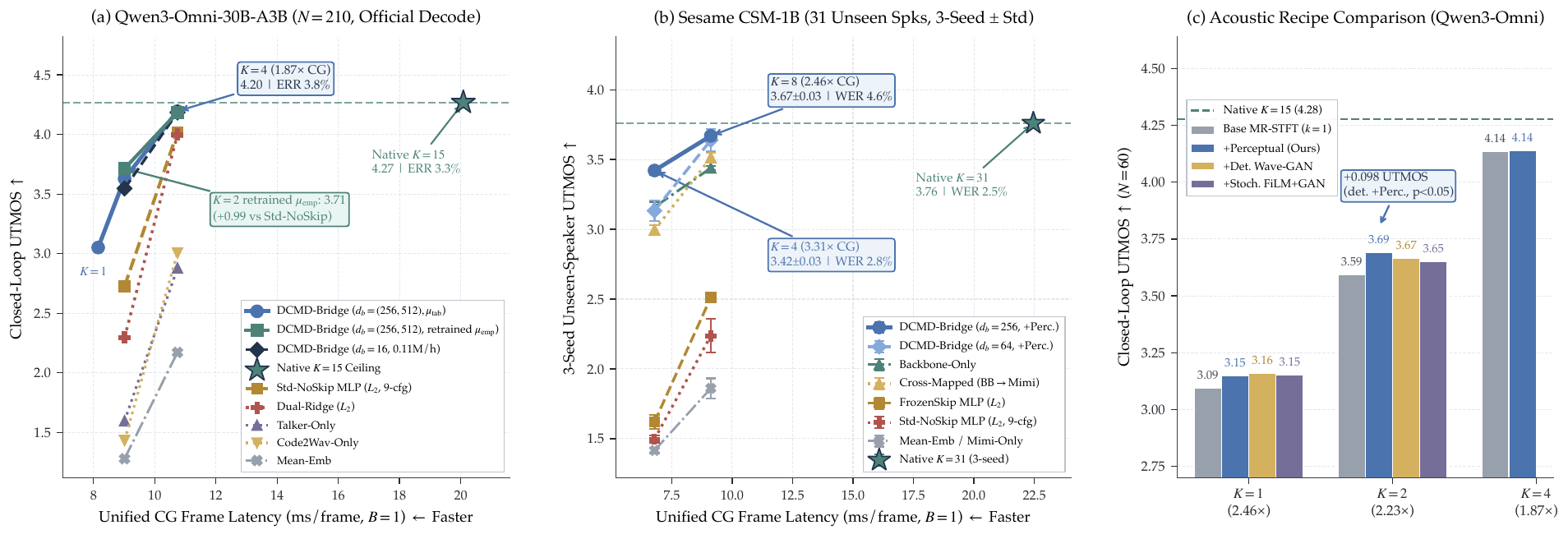}
  \caption{Cross-architecture speed--quality trade-offs and acoustic recipe comparison. (a)~Qwen3-Omni bilingual held-out trade-off across $K$. (b)~Sesame CSM-1B unseen-speaker trade-off at $K{=}8$ and $K{=}4$. (c)~Deterministic +Perceptual ($d_b{=}512$, 20\,ep, $\mathrm{lr}{=}6{\times}10^{-4}$, SiLU/learnable-$\alpha$) vs.\ Base MR-STFT ($d_b{=}256$, 12\,ep, Pre-LN GELU/fixed-$\alpha$) and matched adversarial/stochastic waveform-decoder variants ($N{=}60$, stateless $k{=}1$); Table~\ref{tab:ablation_2x2_acoustic} decouples each factor.}
  \label{fig:pareto}
\end{figure}

Table~\ref{tab:qwen_main} and Figure~\ref{fig:pareto}a summarize the main held-out bilingual benchmark on Qwen3-Omni ($N{=}210$). At $K{=}4$ (11 of 15 MTP steps omitted), standalone CUDA graphs run $1.87\times$ faster with near-native automated speech quality. Under official stochastic decoding, \method{} with $d_b{=}(256,512)$ and $\mu_{\mathrm{tab}}$ scores $4.20$ vs.\ $4.27$ native UTMOS and $3.80\%$ vs.\ $3.33\%$ AVG ERR (a non-significant gap), with $100.0\%$ EOS and $0.98$ SIM-O. Table~\ref{tab:qwen_main} reports the single-seed full bilingual and spectral breakdown alongside 2-GPU in-harness speedups from Table~\ref{tab:mm_e2e_timing}, while Table~\ref{tab:qwen_3seed_squim} provides the 3-seed replication and independent TorchAudio-SQUIM evaluation. Linear Dual-Ridge trims nominal ERR slightly to $3.28\%$, but pays a $0.20$-point UTMOS penalty. Compact $d_b{=}16$ uses only $0.11\mathrm{M}$ trainable weights per head yet matches full capacity ($4.184$ vs.\ $4.195$ UTMOS): a low-rank nonlinear correction atop the frozen linear anchor suffices on this 3-speaker corpus.

Deeper truncation to $K{=}2$ ($87\%$ depth reduction, $2.23\times$ standalone CUDA graph speedup) breaks single-consumer bridges in opposite directions (Table~\ref{tab:qwen_main}). Talker-Only distillation preserves rollout termination at $100.0\%$ EOS yet leaves the waveform decoder uncalibrated ($1.597$ UTMOS, $14.87\%$ ERR). Code2Wav-Only optimization instead lets the autoregressive feedback loop drift off-manifold so outputs stretch to $2.311\times$ native length ($78.6\%$ EOS, $39.41\%$ ERR). With both consumer-specific heads active, \method{} prevents both failure modes and recovers $+2.033$ UTMOS over Talker-Only to score $3.629$ with $\mu_{\mathrm{tab}}$ and $100.0\%$ EOS.

As Section~\ref{sec:method} predicts, zero-data $\mu_{\mathrm{tab}}$ and retrained $\mu_{\mathrm{emp}}$ centering match at $K{=}4$ ($4.195$ vs.\ $4.186$ UTMOS; $\Delta{=}-0.009$, n.s.). At $K{=}2$, the nonlinear bottleneck carries more residual load, and $\mu_{\mathrm{emp}}$ adds $+0.085$ UTMOS ($3.629 \to 3.714$).

Even with $93\%$ of depth removed at $K{=}1$, \method{} retains $3.051$ UTMOS, $99.5\%$ EOS, and $8.66\%$ ERR. In speaker and duration breakdowns (Appendix Table~\ref{tab:app_qwen_breakdown}), the higher-pitched female voice \texttt{chelsie} suffers most at $K{=}2$ and drops to $3.399$ UTMOS below male voices \texttt{ethan} ($3.825$) and \texttt{aiden} ($3.919$), because upper-formant harmonics rely heavily on fine RVQ layers. On long utterances ($n{=}67$), cumulative exposure drift over extended rollouts lifts \method{} $K{=}4$ ERR to $5.03\%$, compared with $3.82\%$ native and $4.03\%$ for Std-NoSkip MLP ($L_2$).

\begin{table}[htbp]
\centering
\caption{Closed-loop bilingual evaluation on Qwen3-Omni-30B-A3B ($N{=}210$ held-out \texttt{Seed-TTS-Eval}, official stochastic decoding $\tau{=}0.9$, $\mathrm{top\text{-}}k{=}50$, $\mathrm{rep}{=}1.05$). Group headers list standalone Talker CG (Table~\ref{tab:systems}) and 2-GPU in-harness Talker speedups (Table~\ref{tab:mm_e2e_timing}); full-capacity +Perceptual uses $d_b{=}(256,512)$. Default \method{} rows use symmetric linear anchors ($\gamma{=}(1,1)$), while $\gamma{=}(0,1)$ (Asym-Skip, Table~\ref{tab:noskip_asymmetric}) removes the backbone skip. Best per depth group in bold.}
\label{tab:qwen_main}
\footnotesize
\setlength{\tabcolsep}{3.4pt}
\begin{tabular}{lcccccccc}
\toprule
Method & UTMOS $\uparrow$ & SIM-O $\uparrow$ & EN WER (\%) $\downarrow$ & ZH CER (\%) $\downarrow$ & AVG ERR (\%) $\downarrow$ & HF (med) & Len.\ R & EOS (\%) \\
\midrule
Native $K{=}15$ (Unified CG, official decode) & 4.269 & 1.0000 & 3.81 & 2.86 & 3.33 & 1.000 & 1.000 & 100.0 \\
\midrule
\multicolumn{9}{l}{\textit{Depth $K{=}4$ (1.87$\times$ standalone CG;\; 1.78$\times$ Talker-in-E2E CG / 5.76$\times$ HF;\; 73\% depth dropped)}} \\
Mean-Emb (table mean $\mu_{\mathrm{tab}}$) & 2.171 & 0.8024 & 9.71 & 14.33 & 12.02 & 1.208 & 1.318 & 97.1 \\
C2W-Only ($d_b{=}512$, +Perc., single consumer) & 3.006 & 0.9035 & 6.29 & 6.96 & 6.63 & 1.256 & 1.318 & 97.1 \\
Talker-Only ($d_b{=}256$, single consumer) & 2.878 & 0.9144 & 4.90 & 7.00 & 5.95 & 1.092 & 1.010 & 100.0 \\
Dual-Ridge ($L_2$, linear) & 3.998 & 0.9701 & 3.28 & 3.29 & \textbf{3.28} & 1.153 & 1.005 & 100.0 \\
Std-NoSkip MLP ($L_2$, 9-cfg, target-std.) & 4.019 & 0.9726 & 3.74 & 3.55 & 3.65 & 1.278 & 0.998 & 100.0 \\
\method{} ($d_b{=}16$, 0.11M/h, +Perc.) & 4.184 & 0.9769 & 3.93 & 3.83 & 3.88 & 1.040 & 1.026 & 100.0 \\
\method{} ($d_b{=}(256,512)$, $\mu_{\mathrm{tab}}$, +Perc.) & 4.195 & \textbf{0.9785} & 3.75 & 3.86 & 3.80 & 1.152 & 1.010 & 100.0 \\
\method{} ($d_b{=}(256,512)$, $\mu_{\mathrm{emp}}$, +Perc.) & 4.186 & 0.9766 & 3.94 & 3.20 & 3.57 & 1.058 & 1.027 & 99.5 \\
\textbf{\method{} ($d_b{=}(256,512)$, $\gamma{=}(0,1)$ Asym-Skip)} & \textbf{4.197} & 0.9765 & 4.02 & 3.20 & 3.61 & 1.190 & 1.009 & 100.0 \\
\midrule
\multicolumn{9}{l}{\textit{Depth $K{=}2$ (2.23$\times$ standalone CG;\; 2.08$\times$ Talker-in-E2E CG / 6.74$\times$ HF;\; 87\% depth dropped)}} \\
Mean-Emb (table mean $\mu_{\mathrm{tab}}$) & 1.280 & 0.6472 & 69.09 & 124.90 & 96.99 & 1.209 & 2.311 & 78.6 \\
C2W-Only ($d_b{=}512$, +Perc., single consumer) & 1.434 & 0.7960 & 38.99 & 39.83 & 39.41 & 1.148 & 2.311 & 78.6 \\
Talker-Only ($d_b{=}256$, single consumer) & 1.597 & 0.7462 & 7.75 & 22.00 & 14.87 & 1.395 & 1.005 & 100.0 \\
Dual-Ridge ($L_2$, linear) & 2.296 & 0.9397 & 4.56 & 5.63 & 5.09 & 1.867 & 1.005 & 100.0 \\
Std-NoSkip MLP ($L_2$, 9-cfg, target-std.) & 2.726 & 0.9511 & 4.37 & 4.37 & 4.37 & 1.732 & 0.992 & 100.0 \\
\method{} ($d_b{=}16$, 0.11M/h, +Perc.) & 3.547 & 0.9678 & 3.80 & 3.76 & 3.78 & 1.362 & 1.040 & 99.5 \\
\method{} ($d_b{=}(256,512)$, $\mu_{\mathrm{tab}}$, +Perc.) & 3.629 & 0.9726 & 3.92 & 3.03 & \textbf{3.47} & 1.316 & 1.005 & 100.0 \\
\method{} ($d_b{=}(256,512)$, $\mu_{\mathrm{emp}}$, +Perc.) & 3.714 & \textbf{0.9734} & 3.68 & 3.92 & 3.80 & 1.335 & 1.008 & 100.0 \\
\textbf{\method{} ($d_b{=}(256,512)$, $\gamma{=}(0,1)$ Asym-Skip)} & \textbf{3.726} & 0.9713 & 2.90 & 4.68 & 3.79 & 1.110 & 1.004 & 100.0 \\
\midrule
\multicolumn{9}{l}{\textit{Depth $K{=}1$ (2.46$\times$ standalone CG;\; 2.27$\times$ Talker-in-E2E CG / 7.36$\times$ HF;\; 93\% depth dropped)}} \\
\method{} ($d_b{=}(256,512)$, $\mu_{\mathrm{tab}}$, +Perc.) & 3.051 & 0.9600 & 12.08 & 5.24 & 8.66 & 1.376 & 1.050 & 99.5 \\
\bottomrule
\end{tabular}
\end{table}

\begin{figure}[htbp]
  \centering
  \includegraphics[width=\textwidth]{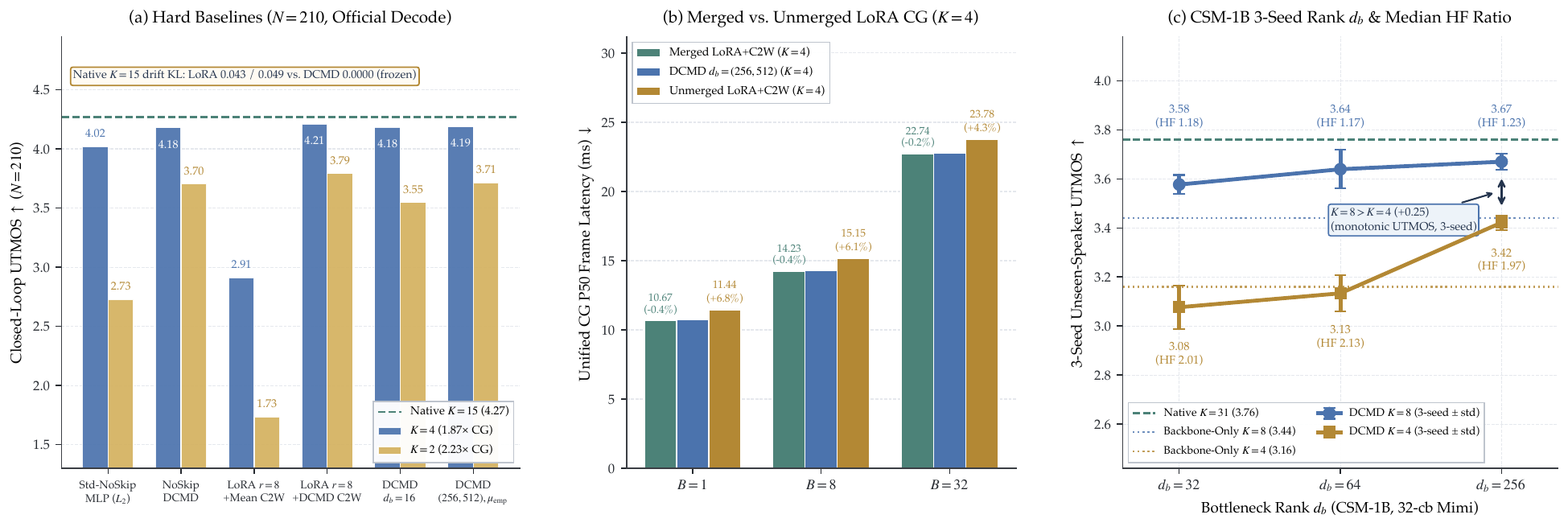}
  \caption{Hard-baseline comparisons on Qwen3-Omni and bottleneck rank scaling on Sesame CSM-1B. (a)~\method{} and target-standardized NoSkip \method{} against Std-NoSkip MLP ($L_2$) and LoRA baselines ($N{=}210$, official decoding). (b)~Direct 3-pass Unified CG latency of full \method{} $d_b{=}(256,512)$ vs.\ \emph{merged} and \emph{unmerged} LoRA-Talker + DCMD-C2W across $B \in \{1, 8, 32\}$ ($\texttt{max\_seq}{=}384$). (c)~3-seed unseen-speaker UTMOS and median $>4$\,kHz energy ratio across bottleneck rank $d_b \in \{32, 64, 256\}$ on CSM-1B.}
  \label{fig:hard_baselines}
\end{figure}

\paragraph{Hard baselines: target-standardized NoSkip MLP ($L_2$) and LoRA-Talker.}
Tuned over a 9-configuration $(\mathrm{lr}\times\mathrm{wd})$ grid, target-standardized Euclidean regression avoids optimization collapse on $N{=}210$ official decoding (Table~\ref{tab:qwen_lora_noskip}, Figure~\ref{fig:hard_baselines}). With $1.65\mathrm{M}$ parameters per head, Std-NoSkip MLP ($L_2$) scores $4.019$ UTMOS for $K{=}4$ and $2.726$ for $K{=}2$. \method{} leads by $+0.176$ UTMOS for $K{=}4$ and $+0.903$ for $K{=}2$ (widening to $+0.988$ with $\mu_{\mathrm{emp}}$), and compact $d_b{=}16$ still retains $+0.166$ and $+0.821$ margins. Even without either frozen linear anchor, target-standardized NoSkip \method{} stays $+0.160$ above Std-NoSkip MLP ($L_2$) for $K{=}4$ ($4.179$ UTMOS) and $+0.979$ above it for $K{=}2$ ($3.705$ UTMOS).

We also benchmark backbone fine-tuning by attaching rank-8 LoRA adapters to the $q/k/v/o$ projections across all 20 Talker layers ($1.39\mathrm{M}$ trainable weights, or $12.7\times$ a single $d_b{=}16$ head excluding frozen skips). First, this comparison reinforces the need for decoupled consumer heads. Standalone LoRA-Talker with Mean-Emb Code2Wav falls to $2.913$ UTMOS for $K{=}4$ and $1.733$ for $K{=}2$, because adapting the autoregressive backbone cannot compensate for the separate waveform decoder. Backbone LoRA becomes competitive only when paired with our decoupled Code2Wav head (labeled LoRA-Talker + DCMD-C2W, Table~\ref{tab:qwen_lora_noskip}). With that waveform bridge attached, LoRA matches full-capacity \method{} for $K{=}4$ ($4.210$ vs.\ $4.195$ UTMOS; $\Delta{=}+0.013$ over three seeds, n.s., Table~\ref{tab:qwen_3seed_squim}) and retains only a $+0.076$ UTMOS edge over empirical centering for $K{=}2$ ($3.791$ vs.\ $3.714$ UTMOS, $+0.068$ over three seeds).

Second, \method{} preserves strict plug-and-play serving under frozen-weight and multi-tier deployment constraints (Table~\ref{tab:qwen_lora_noskip}c--d, Figure~\ref{fig:hard_baselines}b). Active LoRA weights left enabled on native $K{=}15$ introduce a mild logit-level distribution shift of $0.0427$--$0.0489$ validation KL, though closed-loop native quality stays intact on $N{=}60$ greedy ($4.305$ UTMOS and $1.34\%$ ERR for the $K{=}4$-tuned adapter). In single-tier deployments where mutating pretrained weights is acceptable, \emph{merged} LoRA-Talker + DCMD-C2W saves only $0.042$--$0.065$\,ms ($0.22\%$--$0.53\%$) over full \method{}. However, multi-tier serving that runs native $K{=}15$ alongside truncated tiers, or strictly immutable read-only deployments, prohibits weight merging. Operators must then duplicate the full backbone or run 80 unmerged adapter modules of roughly $160$ unfused GEMMs, which adds $+0.72$--$0.99$\,ms ($+4.33\%$--$7.98\%$) P50 overhead for $B \in \{1, 8, 32\}$. Because every pretrained weight remains untouched, \method{} toggles between native $K{=}15$ and truncated tiers with zero weight mutation and zero native logit shift.

Three unified stateless $k{=}1$ diagnostic stress tests probe single-space controls, cross-gender zero-shot LOSO transfer, and full $K{=}0$ depth removal (Appendix Table~\ref{tab:qwen_baselines_loso}). Single-space controls comprising RMS-Matched, a post-hoc Norm-Matched control inspired by GIR~\citep{schmidttraub2026gir}, and Single-space C2W inspired by \citet{liu2024codecresynthesis} collapse under both $N{=}60$ greedy decoding ($30.13\%$--$119.00\%$ ERR for $K{=}4$; $62.37\%$--$88.54\%$ for $K{=}2$) and $N{=}210$ official decoding ($1.94$--$2.82$ UTMOS for $K{=}4$; $1.31$--$1.37$ UTMOS and $56\%$--$170\%$ ERR for $K{=}2$), even though Norm-Matched restores the open-loop residual norm ratio to $0.95$--$0.96$ (Appendix Table~\ref{tab:app_open_loop_diag}). In cross-gender zero-shot LOSO transfer from male voices \texttt{ethan}+\texttt{aiden} to unseen female voice \texttt{chelsie} ($N{=}20$, official decoding, stateless $k{=}1$), Sym-Skip attains $3.923$ UTMOS ($1.11\%$ ERR) for $K{=}4$ and $3.090$ for $K{=}2$ (vs.\ $3.731$ and $2.070$ for FrozenSkip MLP $L_2$), while Asym-Skip advances further to $4.038$ UTMOS ($3.702$ WB-PESQ) for $K{=}4$ and $3.238$ UTMOS ($2.966$ WB-PESQ, a significant $+0.239$ WB-PESQ gain over Sym-Skip) for $K{=}2$, with $100.0\%$ EOS across both depths. Under extreme $K{=}0$ truncation with all 15 MTP steps removed ($N{=}60$, official decoding, stateless $k{=}1$), Sym-Skip ($2.594$ UTMOS, $3.14\%$ ERR) exceeds FrozenSkip MLP ($L_2$) ($1.253$, $29.59\%$ ERR) by $+1.341$ UTMOS, and Asym-Skip ($2.545$, $3.11\%$ ERR, $100.0\%$ EOS) statistically matches Sym-Skip (Appendix Table~\ref{tab:bootstrap_cis_batchd}).

\begin{table}[htbp]
\centering
\caption{Hard-baseline comparison on Qwen3-Omni-30B-A3B ($N{=}210$ official decoding). Panels~(a--b) compare target-standardized Std-NoSkip MLP ($L_2$), NoSkip \method{}, and LoRA-Talker ($r{=}8$, $1.39\mathrm{M}$ trainable); (c) reports native $K{=}15$ drift ($N{=}60$ greedy); (d) reports batched Unified CG P50 latency (3 passes $\times$ 120 replays, $\texttt{max\_seq}{=}384$).}
\label{tab:qwen_lora_noskip}
\footnotesize
\setlength{\tabcolsep}{3.4pt}
\begin{tabular}{lcccccc}
\toprule
Method & Trainable & Nat.-$K{=}15$ KL$^\ddagger$ & UTMOS $\uparrow$ & SIM-O $\uparrow$ & AVG ERR (\%) $\downarrow$ & Len.\ R \\
\midrule
Native $K{=}15$ (clean frozen backbone) & 0 & 0.0000 & 4.269 & 1.0000 & 3.33 & 1.000 \\
\midrule
\multicolumn{7}{l}{\textit{(a) Depth $K{=}4$ Hard-Baseline Comparison ($N{=}210$ official decoding)}} \\
Std-NoSkip MLP ($L_2$, 9-cfg, target-std.) & 1.65M/h (0 skip) & 0.0000 & 4.019 & 0.9726 & 3.65 & 0.998 \\
NoSkip \method{} (target-std., 0 skip) & 1.65M/3.42M (0 skip) & 0.0000 & 4.179 & 0.9759 & 3.54 & 1.009 \\
LoRA-Talker ($r{=}8$, 20L $q/k/v/o$) + Mean-Emb C2W & 1.39M & 0.0427 & 2.913 & 0.9109 & 5.38 & 0.993 \\
LoRA-Talker ($r{=}8$) + Perceptual DCMD-C2W & 1.39M+3.42M$^*$ & 0.0427 & \textbf{4.210} & \textbf{0.9788} & \textbf{3.04} & 0.993 \\
\method{} ($d_b{=}16$, +Perceptual, ours) & \textbf{0.11M/h}$^\dagger$ & \textbf{0.0000} & 4.184 & 0.9769 & 3.88 & 1.026 \\
\method{} ($d_b{=}(256,512)$, +Perc., $\mu_{\mathrm{tab}}$) & 1.65M/3.42M$^\dagger$ & 0.0000 & 4.195 & 0.9785 & 3.80 & 1.010 \\
\method{} ($d_b{=}(256,512)$, +Perc., $\mu_{\mathrm{emp}}$) & 1.65M/3.42M$^\dagger$ & 0.0000 & 4.186 & 0.9766 & 3.57 & 1.027 \\
\midrule
\multicolumn{7}{l}{\textit{(b) Depth $K{=}2$ Hard-Baseline Comparison ($N{=}210$ official decoding)}} \\
Std-NoSkip MLP ($L_2$, 9-cfg, target-std.) & 1.65M/h (0 skip) & 0.0000 & 2.726 & 0.9511 & 4.37 & 0.992 \\
NoSkip \method{} (target-std., 0 skip) & 1.65M/3.42M (0 skip) & 0.0000 & 3.705 & 0.9731 & 3.63 & 1.004 \\
LoRA-Talker ($r{=}8$, 20L $q/k/v/o$) + Mean-Emb C2W & 1.39M & 0.0489 & 1.733 & 0.7473 & 14.47 & 1.002 \\
LoRA-Talker ($r{=}8$) + Perceptual DCMD-C2W & 1.39M+3.42M$^*$ & 0.0489 & \textbf{3.791} & \textbf{0.9748} & 3.63 & 1.002 \\
\method{} ($d_b{=}16$, +Perceptual, ours) & \textbf{0.11M/h}$^\dagger$ & \textbf{0.0000} & 3.547 & 0.9678 & 3.78 & 1.040 \\
\method{} ($d_b{=}(256,512)$, +Perc., $\mu_{\mathrm{tab}}$) & 1.65M/3.42M$^\dagger$ & 0.0000 & 3.629 & 0.9726 & \textbf{3.47} & 1.005 \\
\method{} ($d_b{=}(256,512)$, +Perc., $\mu_{\mathrm{emp}}$) & 1.65M/3.42M$^\dagger$ & 0.0000 & 3.714 & 0.9734 & 3.80 & 1.008 \\
\midrule
\multicolumn{7}{l}{\textit{(c) Multi-Mode Native $K{=}15$ Drift ($N{=}60$ greedy, active weights left enabled)}} \\
Frozen backbone + \method{} (bypassed at $K{=}15$) & \textbf{0 active} & \textbf{0.0000} & 4.278 & \textbf{1.0000} & 2.51 & -- \\
Active LoRA-Talker ($K{=}4$-tuned) on Native $K{=}15$ & 1.39M & 0.0427 & \textbf{4.305} & 0.9793 & \textbf{1.34} & 0.987 \\
Active LoRA-Talker ($K{=}2$-tuned) on Native $K{=}15$ & 1.39M & 0.0489 & 4.264 & 0.9765 & 3.81 & 1.029 \\
\bottomrule
\end{tabular}

\vspace{4pt}
\setlength{\tabcolsep}{3.4pt}
\begin{tabular}{lcccccc}
\toprule
\multicolumn{7}{l}{\textbf{(d) Unified CUDA Graph P50 Latency (ms/frame, $\texttt{max\_seq}{=}384$, 3-pass mean): \method{} vs.\ Merged \& Unmerged LoRA}} \\
Batch & $K{=}4$ DCMD & $K{=}4$ Merged ($\Delta\%$) & $K{=}4$ Unmerged ($\Delta\%$) & $K{=}2$ DCMD & $K{=}2$ Merged ($\Delta\%$) & $K{=}2$ Unmerged ($\Delta\%$) \\
\midrule
$B{=}1$ & 10.712 & 10.670 ($-0.39\%$) & 11.443 ($+6.82\%$) & 8.994 & 8.946 ($-0.53\%$) & 9.712 ($+7.98\%$) \\
$B{=}8$ & 14.285 & 14.228 ($-0.40\%$) & 15.153 ($+6.08\%$) & 12.209 & 12.158 ($-0.42\%$) & 13.065 ($+7.01\%$) \\
$B{=}32$ & 22.789 & 22.739 ($-0.22\%$) & 23.776 ($+4.33\%$) & 20.519 & 20.454 ($-0.32\%$) & 21.476 ($+4.66\%$) \\
\bottomrule
\end{tabular}
\vspace{2pt}

{\scriptsize $^\dagger$Trainable weights only; each \method{} head also carries a frozen Ridge skip ($5.24\mathrm{M}$/head; $10.49\mathrm{M}$ total, $+0.02$--$0.03$\,GiB VRAM in Table~\ref{tab:systems}). $^*$Pairs $1.39\mathrm{M}$ Talker LoRA weights with the $d_b{=}512$ perceptual C2W head ($3.42\mathrm{M}$ trainable $+ 5.24\mathrm{M}$ skip). $^\ddagger$Native-$K{=}15$ val KL with adapters active ($0$ when \method{} is bypassed); per-batch compact/LoRA timing details appear in Appendix~\ref{app:protocols}.}
\end{table}

\subsection{Zero-Shot Multimodal Speech Evaluation}
\label{sec:multimodal}

\begin{figure}[htbp]
  \centering
  \includegraphics[width=\textwidth]{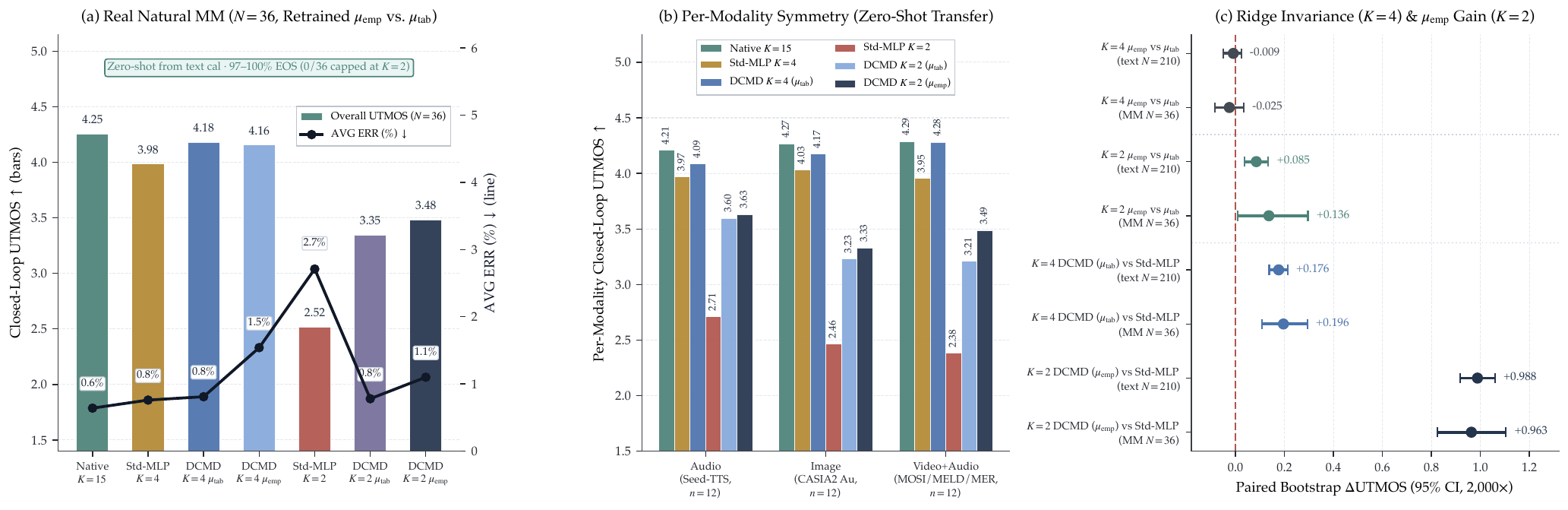}
  \caption{End-to-end multimodal speech evaluation on Qwen3-Omni-30B-A3B ($N{=}36$ real audio, image, and video queries, $n{=}12$/modality; official Talker decoding against shared cached Thinker reply text). Zero-shot \method{} $K{=}4$ ($\mu_{\mathrm{tab}}$) tracks native $K{=}15$ across all three modalities and outperforms Std-NoSkip MLP ($L_2$, labeled Std-MLP) at both $K{=}4$ and $K{=}2$. Panel~(c) compares $K{=}4$ $\mu_{\mathrm{tab}}$ against $K{=}2$ retrained $\mu_{\mathrm{emp}}$.}
  \label{fig:mm_n36}
\end{figure}

Does a bridge calibrated solely on text prompts generalize to live audio, image, and video queries? Table~\ref{tab:mm_n36} and Figure~\ref{fig:mm_n36} test zero-shot modality transfer across 36 real queries ($n{=}12$ per modality) on Qwen3-Omni's three built-in voices without multimodal calibration data. Every arm decodes under official Talker settings with a 400-frame budget at $100.0\%$ native EOS and uses the identical cached Thinker replies as the Whisper reference. Pure greedy decoding at 400 frames triggers trailing silence loops on $11/36$ items even for native $K{=}15$; official sampling removes those loops and brings native AVG ERR to $0.64\%$.

Zero-shot \method{} for $K{=}4$ with $d_b{=}(256,512)$ and $\mu_{\mathrm{tab}}$ tracks native quality across all three modalities: it achieves $4.180$ UTMOS, $0.9843$ SIM-O, $0.81\%$ AVG ERR, and $100.0\%$ EOS overall, spanning $4.09$--$4.28$ UTMOS with $0.8\%$ ERR per modality. It outperforms Std-NoSkip MLP ($L_2$) by a significant $+0.196$ UTMOS, and compact $d_b{=}16$ attains $4.170$ UTMOS and $0.99\%$ ERR. Optional 3-epoch adaptation fine-tunes from the frozen-skip $\mu_{\mathrm{tab}}$ checkpoint on 12 disjoint clean-EOS multimodal clips mixed with 60 text clips (Table~\ref{tab:mm_n36}). This update raises $K{=}4$ to $4.196$ UTMOS and $0.43\%$ ERR without text forgetting on a disjoint $N{=}30$ text split, where all paired $95\%$ CIs cross zero.

Mean centering follows the same depth-dependent pattern as bilingual text (Table~\ref{tab:mm_n36}). Retrained $\mu_{\mathrm{emp}}$ and $\mu_{\mathrm{tab}}$ stay statistically indistinguishable for $K{=}4$, while for $K{=}2$, $\mu_{\mathrm{emp}}$ raises UTMOS by $+0.136$ to $3.482$, $+0.963$ above Std-NoSkip MLP. Zero-shot cross-modal transfer does not require linear anchors: NoSkip \method{} preserves $100.0\%$ EOS, matches Sym-Skip for $K{=}4$, and improves $K{=}2$ to $3.58$ UTMOS with $0.54\%$ AVG ERR. Zero-shot Asym-Skip likewise maintains $100.0\%$ EOS at both depths: for $K{=}4$, it achieves $4.184$ UTMOS and $3.877$ WB-PESQ, statistically tied with Sym-Skip and NoSkip \method{} on UTMOS while raising WB-PESQ by a significant $+0.045$ over NoSkip \method{}. For $K{=}2$, it scores $3.545$ UTMOS and $3.141$ WB-PESQ, significantly ahead of Sym-Skip ($\mu_{\mathrm{tab}}$) by $+0.199$ UTMOS and $+0.177$ WB-PESQ (Appendix Table~\ref{tab:bootstrap_cis_batchd}). Independent TorchAudio-SQUIM evaluation reports WB-PESQ gains over Std-NoSkip MLP ($L_2$) of $+0.117$ for $K{=}4$ and $+0.866$ for $K{=}2$ under Sym-Skip, and $+0.166$ and $+0.963$ under Asym-Skip.

\begin{table}[htbp]
\centering
\caption{End-to-end multimodal speech quality on Qwen3-Omni-30B-A3B ($N{=}36$: 12 audio, 12 authentic \texttt{CASIA2} photographs, 12 real videos with native audio; official decoding, 400-frame cap). All arms decode shared cached 2-GPU BF16 Thinker replies as the Whisper reference; \method{} entries compare $\mu_{\mathrm{tab}}$, retrained $\mu_{\mathrm{emp}}$, NoSkip, and Asym-Skip ($\gamma{=}(0,1)$) variants ($d_b{=}(256,512)$).}
\label{tab:mm_n36}
\footnotesize
\setlength{\tabcolsep}{3.5pt}
\begin{tabular}{lccccccc}
\toprule
\multicolumn{8}{l}{\textbf{(a) Overall Multimodal Metrics ($N{=}36$, Official Decoding, 400-Frame Budget)}} \\
Method & UTMOS $\uparrow$ & SIM-O $\uparrow$ & EN WER (\%) $\downarrow$ & ZH CER (\%) $\downarrow$ & AVG ERR (\%) $\downarrow$ & Len.\ R & EOS (\%) \\
\midrule
Native $K{=}15$ (Unified CG, official decode) & 4.254 & 1.0000 & 0.84 & 0.44 & 0.64 & 1.000 & 100.0 \\
\midrule
\multicolumn{8}{l}{\textit{Depth $K{=}4$ (zero-shot from text-only calibration)}} \\
Std-NoSkip MLP ($L_2$, 9-cfg, target-std.) & 3.985 & 0.9807 & 1.24 & 0.28 & \textbf{0.76} & 0.991 & 100.0 \\
\method{} ($d_b{=}16$, 0.11M/h, $\mu_{\mathrm{tab}}$) & 4.170 & \textbf{0.9851} & 1.24 & 0.73 & 0.99 & 0.974 & 100.0 \\
\method{} ($d_b{=}(256,512)$, table mean $\mu_{\mathrm{tab}}$) & 4.180 & 0.9843 & 1.52 & 0.09 & 0.81 & 0.998 & 100.0 \\
\method{} ($d_b{=}(256,512)$, retrained $\mu_{\mathrm{emp}}$) & 4.156 & 0.9832 & 2.46 & 0.62 & 1.54 & 1.037 & 97.2 \\
\textbf{NoSkip \method{} (0 skip)} & \textbf{4.196} & 0.9846 & 0.76 & 0.80 & 0.78 & 0.990 & 100.0 \\
Asym-Skip \method{} ($\gamma{=}(0,1)$, zero-shot) & 4.184 & 0.9848 & 0.76 & 0.94 & 0.85 & 0.990 & 100.0 \\
\midrule
\multicolumn{8}{l}{\textit{Depth $K{=}2$ (zero-shot from text-only calibration)}} \\
Std-NoSkip MLP ($L_2$, 9-cfg, target-std.) & 2.519 & 0.9573 & 4.35 & 1.06 & 2.71 & 1.031 & 100.0 \\
\method{} ($d_b{=}16$, 0.11M/h, $\mu_{\mathrm{tab}}$) & 3.323 & 0.9791 & 0.21 & 0.62 & \textbf{0.42} & 1.000 & 100.0 \\
\method{} ($d_b{=}(256,512)$, table mean $\mu_{\mathrm{tab}}$) & 3.346 & 0.9771 & 0.94 & 0.63 & 0.78 & 1.008 & 100.0 \\
\method{} ($d_b{=}(256,512)$, retrained $\mu_{\mathrm{emp}}$) & 3.482 & 0.9801 & 1.55 & 0.65 & 1.10 & 1.002 & 100.0 \\
\textbf{NoSkip \method{} (0 skip)} & \textbf{3.580} & \textbf{0.9819} & 0.15 & 0.94 & 0.54 & 1.009 & 100.0 \\
Asym-Skip \method{} ($\gamma{=}(0,1)$, zero-shot) & 3.545 & 0.9796 & 0.55 & 0.54 & 0.54 & 1.009 & 100.0 \\
\midrule
\multicolumn{8}{l}{\textit{Optional lightweight MM adaptation (+12 disjoint clean-EOS MM clips, from frozen-skip $\mu_{\mathrm{tab}}$ checkpoint)}} \\
\method{} $K{=}4$ (+12 clean-EOS MM cal) & 4.196 & 0.9847 & 0.56 & 0.30 & 0.43 & 1.013 & 100.0 \\
\method{} $K{=}2$ (+12 clean-EOS MM cal) & 3.365 & 0.9800 & 1.39 & 0.54 & 0.97 & 1.012 & 100.0 \\
\bottomrule
\end{tabular}

\vspace{4pt}
\setlength{\tabcolsep}{2.3pt}
\begin{tabular}{lccccccccc}
\toprule
\multicolumn{10}{l}{\textbf{(b) Per-Modality Breakdown (UTMOS $\uparrow$ / AVG ERR \% $\downarrow$)}} \\
Modality & Nat.\ $K{=}15$ & Std $K{=}4$ & $K{=}4$ $\mu_{\mathrm{tab}}$ & $K{=}4$ $\mu_{\mathrm{emp}}$ & $K{=}4$ Asym & Std $K{=}2$ & $K{=}2$ $\mu_{\mathrm{tab}}$ & $K{=}2$ $\mu_{\mathrm{emp}}$ & $K{=}2$ Asym \\
\midrule
Audio (Seed-TTS, $n{=}12$) & 4.21 / 0.8 & 3.97 / 0.8 & 4.09 / 0.8 & 4.15 / 3.1 & 4.18 / 1.3 & 2.71 / 6.4 & 3.60 / 1.6 & 3.63 / 1.4 & 3.70 / 1.1 \\
Image (CASIA2 authentic, $n{=}12$) & 4.27 / 0.8 & 4.03 / 1.0 & 4.17 / 0.8 & 4.14 / 1.0 & 4.23 / 0.7 & 2.46 / 0.9 & 3.23 / 0.3 & 3.33 / 1.4 & 3.39 / 0.5 \\
Video+Audio (MOSI/MELD/MER, $n{=}12$) & 4.29 / 0.3 & 3.95 / 0.4 & 4.28 / 0.8 & 4.17 / 0.6 & 4.14 / 0.6 & 2.38 / 0.8 & 3.21 / 0.5 & 3.49 / 0.6 & 3.55 / 0.0 \\
\bottomrule
\end{tabular}
\end{table}

\subsection{Cross-Architecture Unseen-Speaker Evaluation on Sesame CSM-1B}
\label{sec:csm_results}

To test whether dual-consumer distillation transfers across backbone families and unseen speakers, we evaluate the 32-codebook dense Sesame CSM-1B model on 31 disjoint speakers over three paired stochastic seeds ($N{=}40{\times}3 = 120$ rollouts per arm; Table~\ref{tab:csm_main}, Figure~\ref{fig:pareto}b). With $K{=}8$ steps (one quarter of the depth loop), Sym-Skip ($d_b{=}256$) accelerates the captured graph by $2.46\times$ and scores $3.670$ UTMOS, $4.57\%$ WER, and $97.5\%$ EOS, compared with $3.760$ UTMOS and $2.50\%$ WER for native $K{=}31$. Further truncation to $K{=}4$ ($87\%$ of depth steps omitted) increases speedup to $3.31\times$ with $3.421$ UTMOS, $2.81\%$ WER, and $99.2\%$ EOS, while speaker similarity stays above $0.94$ SIM-P and $0.95$ SIM-N at both depths.

\method{} with $d_b{=}256$ outperforms every baseline at both depths (Table~\ref{tab:csm_main}), with all 3-seed paired $95\%$ bootstrap CIs excluding zero. Target-standardized Std-NoSkip MLP ($L_2$) cuts Backbone validation MSE by nearly $30\%$ and halves Mimi MSE at both depths, yet closed-loop WER collapses to $34.91\%$ for $K{=}8$ and $91.61\%$ for $K{=}4$. Relative to Std-NoSkip MLP ($L_2$), \method{} gains $+1.432$ UTMOS for $K{=}8$ and $+1.925$ for $K{=}4$. It also leads FrozenSkip MLP ($L_2$) by $+1.159$ and $+1.801$ UTMOS, and beats single-consumer Backbone-Only and Cross-mapped BB$\to$Mimi heads by $+0.156$ to $+0.426$ UTMOS.

Higher speaker diversity demands wider bottlenecks (Tables~\ref{tab:qwen_main} and~\ref{tab:csm_main}). On 3-speaker Qwen3-Omni, $d_b{=}16$ suffices, but the 331-speaker CSM-1B corpus requires wider capacity. At $K{=}4$, widening the bottleneck from $d_b{=}64$ to $d_b{=}256$ improves UTMOS by $+0.288$ ($3.133 \to 3.421$), cuts WER from $6.54\%$ to $2.81\%$, and lifts EOS from $90.8\%$ to $99.2\%$. Wider capacity also restores strict \emph{UTMOS} monotonicity with depth so $K{=}8$ stays ahead of $K{=}4$ by $+0.248$ UTMOS.

Sym-Skip ($\gamma{=}(1,1)$) with $d_b{=}256$ still exhibits two localized artifacts on CSM-1B (Table~\ref{tab:csm_main}). First, $3/120$ non-EOS length runaways at $K{=}8$ (vs.\ $1/120$ at $K{=}4$) cause a nominal WER inversion ($4.57\%$ vs.\ $2.81\%$); on EOS-terminated utterances, mean WER is $2.98\%$ vs.\ $2.51\%$, and the overall $+1.76$\,pp difference is non-significant (Appendix Table~\ref{tab:bootstrap_cis}). Second, $K{=}4$ elevates $>4$\,kHz energy: the median HF ratio climbs to $1.97$ compared with $1.23$ at $K{=}8$ and $1.10$ for native $K{=}31$. On the spectral side, TorchAudio-SQUIM cross-checks these rollouts (Table~\ref{tab:qwen_3seed_squim}b, Figure~\ref{fig:vllm_validation}c): it reproduces the same method ordering and detects the acoustic drop from $K{=}8$ down to $K{=}4$, with Sym-Skip scoring $2.928$ WB-PESQ and $18.37$\,dB SI-SDR for $K{=}8$ vs.\ $1.942$ and $3.96$\,dB for Std-NoSkip MLP ($L_2$), while $K{=}4$ drops by $-0.395$ PESQ and $-4.28$\,dB SI-SDR even as $16$\,kHz SQUIM-MOS stays flat at $4.270$. Asym-Skip ($\gamma{=}(0,1)$), which drops only the backbone linear anchor, eliminates all runaways ($100.0\%$ EOS), lowers the $K{=}4$ HF ratio from $1.97$ to $1.22$, and raises UTMOS to $3.74$ at $K{=}8$ and $3.52$ at $K{=}4$ with $2.25\%$ and $1.72\%$ WER. Independent 3-seed TorchAudio-SQUIM scoring (Table~\ref{tab:qwen_3seed_squim}b) shows that Asym-Skip for $K{=}8$ attains $3.055$ WB-PESQ and $4.359$ SQUIM-MOS, statistically indistinguishable from native $K{=}31$ ($\Delta\mathrm{PESQ}{=}-0.039$, n.s.) and significantly ahead of Sym-Skip by $+0.128$ WB-PESQ (Appendix Table~\ref{tab:bootstrap_cis_batchd}). Section~\ref{sec:ablations} isolates the closed-loop drift mechanism via a full $2{\times}2$ skip sweep (Table~\ref{tab:noskip_asymmetric}b).

\begin{table}[htbp]
\centering
\caption{Unseen-speaker closed-loop evaluation on Sesame CSM-1B (31 disjoint speakers, 3 paired stochastic seeds $\{42,142,242\}$, $N{=}40{\times}3$ rollouts/arm; mean $\pm$ std across seeds). \textbf{HF (med)} is the 3-seed mean of per-utterance median $>4$\,kHz energy ratio relative to the greedy native $K{=}31$ reference. Default \method{} rows use symmetric linear anchors ($\gamma{=}(1,1)$), while $\gamma{=}(0,1)$ (Asym-Skip, Table~\ref{tab:noskip_asymmetric}) removes the backbone skip. Best per depth group in bold.}
\label{tab:csm_main}
\footnotesize
\setlength{\tabcolsep}{3.5pt}
\begin{tabular}{lcccccc}
\toprule
Method & UTMOS $\uparrow$ & SIM-P $\uparrow$ & SIM-N $\uparrow$ & EN WER (\%) $\downarrow$ & EOS (\%) & HF (med) \\
\midrule
Native $K{=}31$ (3-seed stoch.) & 3.760$\pm$0.009 & 0.9473$\pm$0.003 & 0.9589$\pm$0.001 & 2.50$\pm$0.79 & 100.0 & 1.10 \\
\midrule
\multicolumn{7}{l}{\textit{Depth $K{=}8$ (2.46$\times$ Unified CG speedup; matched 25.8\% depth, 3 seeds $\times N{=}40$)}} \\
Mean-Emb & 1.860$\pm$0.072 & 0.7955$\pm$0.009 & 0.7777$\pm$0.014 & 86.04$\pm$29.21 & 82.5 & 0.54 \\
Mimi-Only ($d_b{=}256$, single space) & 1.882$\pm$0.064 & 0.8031$\pm$0.012 & 0.7887$\pm$0.013 & 59.21$\pm$0.42 & 82.5 & 0.69 \\
Dual-Ridge ($L_2$) & 2.316$\pm$0.092 & 0.8524$\pm$0.003 & 0.8448$\pm$0.003 & 38.65$\pm$5.23 & 86.7 & 0.66 \\
FrozenSkip MLP ($L_2$) & 2.511$\pm$0.023 & 0.8827$\pm$0.006 & 0.8853$\pm$0.005 & 24.12$\pm$0.66 & 87.5 & 0.89 \\
Std-NoSkip MLP ($L_2$, 9-cfg) & 2.237$\pm$0.120 & 0.8641$\pm$0.011 & 0.8599$\pm$0.017 & 34.91$\pm$5.64 & 84.2 & 0.78 \\
Cross-mapped (BB$\to$Mimi, $d_b{=}256$) & 3.513$\pm$0.037 & 0.9431$\pm$0.001 & 0.9492$\pm$0.003 & 4.79$\pm$0.65 & 97.5 & 1.09 \\
Backbone-Only ($d_b{=}256$, single consumer) & 3.439$\pm$0.015 & 0.9366$\pm$0.002 & 0.9399$\pm$0.001 & 5.48$\pm$1.01 & 97.5 & 1.11 \\
\method{} ($d_b{=}32$, +Perceptual) & 3.576$\pm$0.039 & 0.9318$\pm$0.009 & 0.9443$\pm$0.010 & 4.77$\pm$0.77 & 97.5 & 1.18 \\
\method{} ($d_b{=}64$, +Perceptual) & 3.639$\pm$0.079 & 0.9459$\pm$0.003 & 0.9516$\pm$0.005 & 3.96$\pm$2.95 & 97.5 & 1.17 \\
\method{} ($d_b{=}256$, +Perceptual, $\gamma{=}(1,1)$) & 3.670$\pm$0.032 & \textbf{0.9462$\pm$0.001} & \textbf{0.9548$\pm$0.003} & 4.57$\pm$0.67 & 97.5 & 1.23 \\
\textbf{\method{} ($d_b{=}256$, $\gamma{=}(0,1)$ Asym-Skip)} & \textbf{3.739$\pm$0.043} & 0.9450$\pm$0.002 & 0.9506$\pm$0.002 & \textbf{2.25$\pm$0.61} & 100.0 & 1.09 \\
\midrule
\multicolumn{7}{l}{\textit{Depth $K{=}4$ (3.31$\times$ Unified CG speedup; 87\% depth dropped, 3 seeds $\times N{=}40$)}} \\
Mean-Emb & 1.415$\pm$0.020 & 0.6361$\pm$0.021 & 0.6238$\pm$0.019 & 96.42$\pm$1.01 & 71.7 & 0.17 \\
Mimi-Only ($d_b{=}256$, single space) & 1.413$\pm$0.023 & 0.6497$\pm$0.028 & 0.6359$\pm$0.024 & 109.12$\pm$7.73 & 71.7 & 0.25 \\
Dual-Ridge ($L_2$) & 1.637$\pm$0.045 & 0.7204$\pm$0.029 & 0.7011$\pm$0.025 & 110.52$\pm$13.97 & 68.3 & 0.25 \\
FrozenSkip MLP ($L_2$) & 1.620$\pm$0.052 & 0.7479$\pm$0.010 & 0.7429$\pm$0.014 & 72.67$\pm$3.48 & 65.8 & 0.15 \\
Std-NoSkip MLP ($L_2$, 9-cfg) & 1.496$\pm$0.026 & 0.7260$\pm$0.018 & 0.7142$\pm$0.015 & 91.61$\pm$16.64 & 62.5 & 0.14 \\
Cross-mapped (BB$\to$Mimi, $d_b{=}256$) & 2.995$\pm$0.036 & 0.9376$\pm$0.003 & 0.9422$\pm$0.003 & 3.94$\pm$0.54 & 99.2 & 1.68 \\
Backbone-Only ($d_b{=}256$, single consumer) & 3.160$\pm$0.033 & 0.9230$\pm$0.004 & 0.9282$\pm$0.002 & 6.83$\pm$1.87 & 99.2 & 1.60 \\
\method{} ($d_b{=}32$, +Perceptual) & 3.076$\pm$0.088 & 0.9186$\pm$0.002 & 0.9249$\pm$0.003 & 5.57$\pm$2.27 & 95.0 & 2.01 \\
\method{} ($d_b{=}64$, +Perceptual) & 3.133$\pm$0.074 & 0.9262$\pm$0.018 & 0.9275$\pm$0.018 & 6.54$\pm$2.25 & 90.8 & 2.13 \\
\method{} ($d_b{=}256$, +Perceptual, $\gamma{=}(1,1)$) & 3.421$\pm$0.029 & 0.9449$\pm$0.003 & \textbf{0.9524$\pm$0.002} & 2.81$\pm$0.80 & 99.2 & 1.97 \\
\textbf{\method{} ($d_b{=}256$, $\gamma{=}(0,1)$ Asym-Skip)} & \textbf{3.515$\pm$0.051} & \textbf{0.9476$\pm$0.004} & 0.9505$\pm$0.004 & \textbf{1.72$\pm$0.40} & 100.0 & 1.22 \\
\bottomrule
\end{tabular}
\end{table}

\subsection{Expressive Prosody and Multi-Turn Conversational Stress Tests}
\label{sec:prosody}

Beyond neutral read speech, two zero-shot stress suites probe prosodic modulation on Qwen3-Omni ($N{=}60$ bilingual expressive prompts) and multi-turn stability on CSM-1B ($N{=}48$ real 3-turn cross-speaker conversations; Table~\ref{tab:expressive_prosody}). On the Qwen3-Omni expressive suite, neutral-calibrated bridges preserve both prosodic dynamic range and emotional expressivity across all six emotion and emphasis categories: Asym-Skip retains near-unity pitch and energy modulation (\textbf{F0\,stdR} $1.016$ for $K{=}4$ and $0.965$ for $K{=}2$; \textbf{RMS\,stdR} $1.034$ and $1.002$), neural emotion similarity stays at $0.90$--$0.91$ \textbf{EmoCos} for $K{=}4$, and Sym-Skip tracks native arousal, dominance, and valence ($r_A, r_D, r_V = 0.86$--$0.88$). Under deeper $K{=}2$ truncation, Asym-Skip obtains $3.550$ UTMOS and $0.882$ \textbf{EmoCos}, significantly ahead of Sym-Skip ($\mu_{\mathrm{tab}}$ by $+0.292$ UTMOS; $\mu_{\mathrm{emp}}$ by $+0.126$) and Std-NoSkip MLP ($L_2$) by $+1.145$ UTMOS and $+0.066$ \textbf{EmoCos} (Appendix Table~\ref{tab:bootstrap_cis_batchd}).

On CSM-1B, zero-shot transfer from single-turn calibration to $N{=}48$ real 3-turn cross-speaker conversations reveals a sharp divergence between Sym-Skip and Asym-Skip (Table~\ref{tab:expressive_prosody}). Under 3-turn conditioning, Std-NoSkip MLP ($L_2$) breaks down ($49.24\%$ WER for $K{=}8$ and $86.43\%$ for $K{=}4$, with near-zero pitch correlation $r{=}-0.002$ and $0.245$ \textbf{EmoCos} for $K{=}4$). Sym-Skip also suffers multi-turn length drift ($81.2\%$ EOS, $15.55\%$ WER for $K{=}8$) as multi-turn context pushes backbone hidden states beyond the single-turn linear anchor. Asym-Skip omits the backbone linear anchor and restores $95.8\%$ EOS and $5.75\%$ WER for $K{=}8$; it scores $3.087$ UTMOS, $3.066$ WB-PESQ, and $0.740$ \textbf{EmoCos}, with UTMOS and WB-PESQ statistically indistinguishable from native $K{=}31$ ($\Delta{=}-0.174$ and $-0.024$, n.s.) while significantly leading Sym-Skip by $+0.327$ UTMOS, $+0.415$ WB-PESQ, and $-9.79$\,pp WER (Appendix Table~\ref{tab:bootstrap_cis_batchd}). Even for $K{=}4$, Asym-Skip maintains $95.8\%$ EOS, $6.00\%$ WER, and $0.722$ \textbf{EmoCos} ($r_A / r_D / r_V = 0.70 / 0.67 / 0.69$).

\begin{table}[htbp]
\centering
\caption{Zero-shot expressive prosody and emotion-preservation evaluation under extreme depth truncation. \textbf{Panel (a)} evaluates Qwen3-Omni-30B-A3B on $N{=}60$ bilingual prompts spanning 6 emotion/prosody categories (ERR = bilingual AVG ERR); \textbf{Panel (b)} evaluates Sesame CSM-1B zero-shot transfer from 1-turn calibration to real 3-turn cross-speaker conversations ($N{=}48$; ERR = EN WER). Prosody metrics compare frame-aligned \texttt{pyin} $\log F_0$ Pearson $r$, mean contour dispersion ratios ($F_0$\,stdR, RMS\,stdR; ideal $=1.00$), and \texttt{wav2vec2-emotion} pooled cosine similarity (EmoCos) and Arousal/Dominance/Valence correlations ($r_A/r_D/r_V$) against native rollouts. Best non-native per depth group in bold.}
\label{tab:expressive_prosody}
\scriptsize
\setlength{\tabcolsep}{2.2pt}
\begin{tabular}{lccccccccc}
\toprule
Method & UTMOS $\uparrow$ & ERR (\%) $\downarrow$ & EOS (\%) & PESQ $\uparrow$ & $\log F_0$ $r$ $\uparrow$ & $F_0$ stdR & RMS stdR & EmoCos $\uparrow$ & $r_A/r_D/r_V$ $\uparrow$ \\
\midrule
\multicolumn{10}{l}{\textbf{(a) Qwen3-Omni-30B-A3B Zero-Shot Expressive Bilingual Speech} ($N{=}60$, 6 emotion/prosody categories)} \\
Native $K{=}15$ & 4.276 & 1.01 & 100.0 & 3.974 & 1.000 & 1.000 & 1.000 & 1.0000 & 1.00/1.00/1.00 \\
\cmidrule(lr){1-10}
$K{=}4$ Std-NoSkip MLP ($L_2$) & 3.874 & \textbf{1.75} & 100.0 & 3.654 & \textbf{0.810} & 1.007 & 1.023 & 0.8983 & 0.87/0.87/0.75 \\
\textbf{$K{=}4$ Sym-Skip \method{}} & \textbf{4.174} & 2.35 & 100.0 & \textbf{3.845} & 0.800 & 1.153 & 1.050 & \textbf{0.9107} & 0.86/0.87/0.88 \\
$K{=}4$ Asym-Skip \method{} & 4.117 & 2.60 & 100.0 & 3.787 & 0.765 & 1.016 & 1.034 & 0.8993 & 0.86/0.86/0.75 \\
\cmidrule(lr){1-10}
$K{=}2$ Std-NoSkip MLP ($L_2$) & 2.405 & 2.32 & 100.0 & 2.214 & 0.717 & 1.065 & 0.958 & 0.8160 & 0.72/0.75/0.66 \\
$K{=}2$ Sym-Skip \method{} ($\mu_{\mathrm{tab}}$) & 3.258 & \textbf{1.23} & 100.0 & 2.983 & 0.716 & 1.069 & 1.001 & 0.8847 & 0.84/0.84/0.84 \\
$K{=}2$ Sym-Skip \method{} ($\mu_{\mathrm{emp}}$) & 3.425 & 1.30 & 100.0 & 3.156 & 0.747 & 1.092 & 1.021 & \textbf{0.8860} & 0.88/0.88/0.73 \\
\textbf{$K{=}2$ Asym-Skip \method{}} & \textbf{3.550} & 2.14 & 100.0 & \textbf{3.269} & \textbf{0.749} & 0.965 & 1.002 & 0.8816 & 0.80/0.81/0.75 \\
\midrule
\multicolumn{10}{l}{\textbf{(b) Sesame CSM-1B Zero-Shot Real 3-Turn Cross-Speaker Conversations} ($N{=}48$, 1-turn $\to$ 3-turn)} \\
Native $K{=}31$ & 3.261 & 10.37 & 91.7 & 3.090 & 1.000 & 1.000 & 1.000 & 1.0000 & 1.00/1.00/1.00 \\
\cmidrule(lr){1-10}
$K{=}8$ Std-NoSkip MLP ($L_2$) & 1.621 & 49.24 & 54.2 & 1.608 & 0.064 & 2.275 & 1.345 & 0.4409 & 0.39/0.49/0.36 \\
$K{=}8$ Sym-Skip \method{} & 2.761 & 15.55 & 81.2 & 2.651 & 0.303 & 1.983 & 1.131 & 0.6970 & 0.79/0.81/0.57 \\
\textbf{$K{=}8$ Asym-Skip \method{}} & \textbf{3.087} & \textbf{5.75} & \textbf{95.8} & \textbf{3.066} & \textbf{0.348} & 1.164 & 1.251 & \textbf{0.7399} & 0.76/0.77/0.41 \\
\cmidrule(lr){1-10}
$K{=}4$ Std-NoSkip MLP ($L_2$) & 1.440 & 86.43 & 43.8 & 1.315 & $-0.002$ & 1.733 & 0.691 & 0.2453 & 0.01/0.03/0.18 \\
$K{=}4$ Sym-Skip \method{} & 2.364 & 21.09 & 81.2 & 2.151 & 0.284 & 1.531 & 1.065 & 0.6675 & 0.67/0.65/0.44 \\
\textbf{$K{=}4$ Asym-Skip \method{}} & \textbf{2.555} & \textbf{6.00} & \textbf{95.8} & \textbf{2.235} & \textbf{0.353} & 1.398 & 1.226 & \textbf{0.7216} & 0.70/0.67/0.69 \\
\bottomrule
\end{tabular}
\end{table}

\subsection{Systems Scaling, Fused vLLM-Omni Serving, and Streaming Latency}
\label{sec:systems_mm}

\begin{figure}[t]
  \centering
  \includegraphics[width=\textwidth]{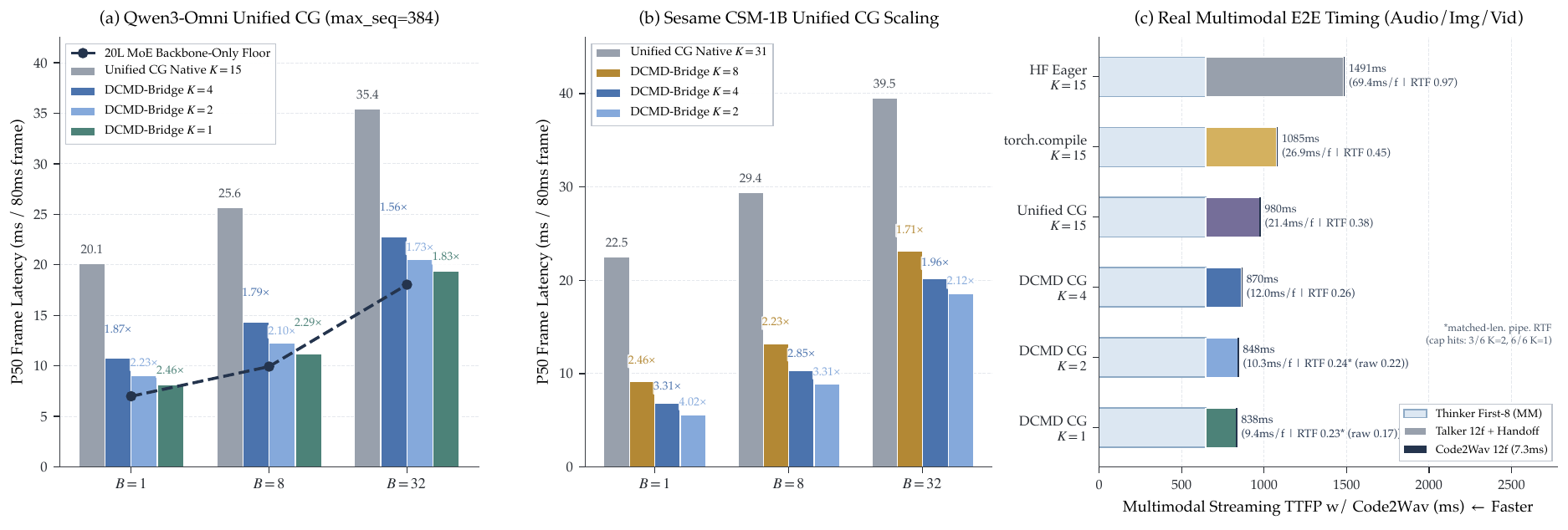}
  \caption{Dedicated-GPU Unified CG scaling and end-to-end multimodal latency. (a)~Standalone per-frame P50 latency across $B \in \{1, 8, 32\}$ on Qwen3-Omni ($\texttt{max\_seq}{=}384$). (b)~Standalone per-frame P50 latency on Sesame CSM-1B. (c)~End-to-end multimodal streaming TTFP (12-frame Code2Wav chunk) and frame latency vs.\ HuggingFace eager and \texttt{torch.compile} on Qwen3-Omni-30B-A3B.}
  \label{fig:systems}
\end{figure}

\paragraph{Dedicated-GPU static CUDA graph scaling.}
Across batch sizes $B \in \{1, 8, 32\}$ on a dedicated A800 GPU, captured frame graphs turn depth truncation into steady latency reductions on both models (Table~\ref{tab:systems}, Figure~\ref{fig:systems}). On standalone Qwen3-Omni with $\texttt{max\_seq}{=}384$, $K{=}4$ lowers $B{=}1$ Talker frame latency from $20.09$ to $10.74$\,ms ($1.87\times$ over native CG and $6.6\times$ over HF eager), drops 16-frame time-to-first-packet (TTFP) from $384.2$ to $218.0$\,ms, and cuts standalone Talker RTF from $0.257$ to $0.140$. Deeper truncation to $K{=}2$ lowers frame time to $9.01$\,ms for a $2.23\times$ speedup and $0.119$ Talker RTF (Table~\ref{tab:mm_e2e_timing} reports full 48-layer Thinker end-to-end RTF on two GPUs). Peak VRAM rises by only $0.02$--$0.03$\,GiB ($8.07 \to 8.09$--$8.10$\,GiB), and P95--P50 jitter stays $\le 11\,\mu\mathrm{s}$ across all bridged graphs ($4.1$--$7.4\,\mu\mathrm{s}$ on Qwen3-Omni and $4.8$--$10.3\,\mu\mathrm{s}$ on CSM-1B).

Single-GPU 32-codebook CSM-1B achieves even larger gains: $B{=}1$ frame latency falls from $22.46$ to $9.12$\,ms for $K{=}8$ ($2.46\times$ speedup, $0.115$ vs.\ $0.282$ native E2E RTF) and down to $6.79$\,ms for $K{=}4$ ($3.31\times$ speedup and $0.086$ E2E RTF) within the same $4.62$\,GiB VRAM. At $B{=}32$, speedups remain $1.71\times$--$1.96\times$ on CSM-1B and $1.56\times$--$1.73\times$ on Qwen3-Omni for $K \in \{4, 2\}$ (Table~\ref{tab:systems}). Here $\texttt{max\_seq}{=}384$ covers both 100-frame steady-state timing and the 240-frame cap of $N{=}210$. The 400-frame multimodal quality evaluation uses dynamic allocation outside this standalone harness.

\begin{table}[htbp]
\centering
\caption{Dedicated-GPU full-frame static CUDA graph (Unified CG) scaling on one A800 (BF16; $\texttt{max\_seq}{=}384$ on Qwen3-Omni). Speedups are relative to native CG; TTFP reports without/with waveform chunk ($16$f$=1.28$\,s on Qwen3-Omni, $10$f$=0.80$\,s on CSM-1B); RTF reports 100-frame standalone Talker (Qwen3-Omni$^\dagger$) or Backbone / E2E (CSM-1B).}
\label{tab:systems}
\small
\setlength{\tabcolsep}{3.5pt}
\begin{tabular}{lcccccc}
\toprule
Configuration & $B{=}1$ (ms) & $B{=}8$ (ms) & $B{=}32$ (ms) & TTFP no/w/ dec (ms) & RTF (T / E2E) & VRAM (GiB) \\
\midrule
\multicolumn{7}{l}{\textbf{Qwen3-Omni-30B-A3B Talker + Code2Wav} (16-cb, $\texttt{max\_seq}{=}384$; HF eager $B{=}1$: 71.0\,ms/f)} \\
20L MoE backbone only & 6.991 (floor) & 9.932 & 18.037 & -- & -- & -- \\
Unified CG Native $K{=}15$ & 20.086 (1.00$\times$) & 25.639 (1.00$\times$) & 35.414 (1.00$\times$) & 376.4 / 384.2 & 0.257$^\dagger$ & 8.07 \\
\textbf{\method{} $K{=}4$ ($d_b{=}(256,512)$, rec.)} & 10.743 (1.87$\times$) & 14.313 (1.79$\times$) & 22.774 (1.56$\times$) & 210.2 / 218.0 & 0.140$^\dagger$ & 8.10 \\
\method{} $K{=}4$ ($d_b{=}16$, compact) & 10.728 (1.87$\times$) & 14.290 (1.79$\times$) & 22.754 (1.56$\times$) & 210.3 / 218.0 & 0.140$^\dagger$ & 8.09 \\
\textbf{\method{} $K{=}2$ ($d_b{=}(256,512)$)} & 9.014 (2.23$\times$) & 12.222 (2.10$\times$) & 20.503 (1.73$\times$) & 179.5 / 187.3 & 0.119$^\dagger$ & 8.10 \\
\method{} $K{=}1$ ($d_b{=}(256,512)$) & 8.152 (2.46$\times$) & 11.182 (2.29$\times$) & 19.383 (1.83$\times$) & 164.4 / 172.2 & 0.108$^\dagger$ & 8.10 \\
\method{} $K{=}0$ ($k{=}1$, $d_b{=}256$) & 7.123 (2.82$\times$) & 10.078 (2.54$\times$) & 18.132 (1.95$\times$) & 146.3 / 154.0 & 0.096$^\dagger$ & 8.08 \\
\midrule
\multicolumn{7}{l}{\textbf{Sesame CSM-1B + Mimi} (32-cb; HF eager $B{=}1$: 82.48\,ms/f)} \\
Unified CG Native $K{=}31$ & 22.458 (1.00$\times$) & 29.389 (1.00$\times$) & 39.478 (1.00$\times$) & 231.1 / 235.4 & 0.281 / 0.282 & 4.62 \\
\textbf{\method{} $K{=}8$ (recommended)} & 9.116 (2.46$\times$) & 13.195 (2.23$\times$) & 23.118 (1.71$\times$) & 97.2 / 101.5 & 0.115 / 0.115 & 4.62 \\
\textbf{\method{} $K{=}4$ (high-speed)} & 6.789 (3.31$\times$) & 10.326 (2.85$\times$) & 20.125 (1.96$\times$) & 73.7 / 78.0 & 0.085 / 0.086 & 4.62 \\
\method{} $K{=}2$ & 5.590 (4.02$\times$) & 8.892 (3.31$\times$) & 18.585 (2.12$\times$) & 62.1 / 66.4 & 0.071 / 0.071 & 4.62 \\
\bottomrule
\end{tabular}
\vspace{2pt}

{\scriptsize $B{=}1$ P95--P50 jitter is $\le 11\,\mu\mathrm{s}$ across all bridged graphs ($4.1$--$7.4\,\mu\mathrm{s}$ on Qwen3-Omni; $4.8$--$10.3\,\mu\mathrm{s}$ on CSM-1B; native $K{=}15$: $31.7\,\mu\mathrm{s}$). $^\dagger$Unscaled 2-GPU 48L Thinker E2E RTF for Qwen3-Omni is measured in Table~\ref{tab:mm_e2e_timing}; 12-frame chunk-parity TTFP numbers are in Appendix~\ref{app:protocols}. Timings use unfused HuggingFace PyTorch kernels (cf.\ fused vLLM-Omni in Section~\ref{sec:systems_mm}).}
\end{table}

\paragraph{Production fused-kernel serving on vLLM-Omni 0.32.0.}
Inside vLLM-Omni 0.32.0~\citep{vllmomni2026} under MRv2 \texttt{FULL} CUDA graphs, we benchmark the BF16 Qwen3-Omni-30B-A3B Stage-1 Talker with \method{} on one A800 GPU (Table~\ref{tab:vllm_omni}, Figure~\ref{fig:vllm_validation}a). We evaluate both official MRv2 code-predictor profiles: the \emph{Re-prefill profile} and the \emph{Incremental-KV profile}, which adds incremental CP KV-cache, short-KV, and fused top-$k$/top-$p$ Gumbel sampling (Table~\ref{tab:vllm_omni} lists the official vLLM-Omni config names). Fused MoE kernels cut $B{=}1$ 20-layer backbone-plus-head latency by $5.2\times$ ($7.01 \to 1.35$\,ms). As a result, the serial 15-step MTP loop expands from $65.2\%$ of frame time in unfused HF CG to $82.9\%$--$88.6\%$ under the Re-prefill profile and $75.4\%$--$79.5\%$ under the Incremental-KV profile across $B \in \{1, 8, 32\}$.

Because the backbone shrinks faster than the serial MTP chain, \method{} yields larger relative speedups under fused serving. At $K{=}4$, $B{=}1$ Stage-1 Talker latency drops to $3.32$\,ms per frame under Re-prefill ($2.43\times$--$2.78\times$ across $B \in \{1, 8, 32\}$; $18.47 \to 6.65$\,ms for $B{=}32$) and $2.95$\,ms under Incremental-KV ($2.13\times$--$2.24\times$); aggressive truncation for $K{=}2$ pushes those gains up to $4.13\times$ and $2.94\times$ (Table~\ref{tab:vllm_omni}). Full \texttt{OmniRunner} E2E steps and doubled context length ($\mathrm{ctx}{=}384$) preserve nearly identical gains.

\begin{table}[htbp]
\centering
\caption{Production fused-kernel benchmark on vLLM-Omni 0.32.0 (\texttt{vllm 0.32.0+cu129}, \texttt{TritonExperts} FusedMoE, FlashAttention-2, MRv2 \texttt{FULL} CUDA Graphs) for the BF16 Qwen3-Omni-30B-A3B Stage-1 Talker with \method{} on one NVIDIA A800 GPU (3 capture passes $\times$ 120 replays; $\mathrm{ctx}{=}192$ primary, $\mathrm{ctx}{=}384$ sensitivity). Panels (a) and (b) evaluate the official vLLM-Omni config presets \texttt{default\_mrv2} and \texttt{h200\_opt\_mrv2}, respectively; both presets are benchmarked on one NVIDIA A800 GPU, not H200.}
\label{tab:vllm_omni}
\footnotesize
\setlength{\tabcolsep}{3.6pt}
\begin{tabular}{lcccc}
\toprule
Configuration & $B{=}1$ (ms / $\times$) & $B{=}8$ (ms / $\times$) & $B{=}32$ (ms / $\times$) & MTP+Bridge ($B{=}1/32$, ms) \\
\midrule
\multicolumn{5}{l}{\textbf{(a) Re-prefill profile} (Native $K{=}15$ MTP share: 83.2\% / 82.9\% / 88.6\%)} \\
20L Fused-MoE Backbone + Head (floor) & 1.348 (16.7\%) & 1.762 (17.0\%) & 2.075 (11.2\%) & -- \\
Native $K{=}15$ (15-step MTP) & 8.066 (1.00$\times$) & 10.352 (1.00$\times$) & 18.471 (1.00$\times$) & 6.71 / 16.36 \\
\textbf{\method{} $K{=}4$ ($d_b{=}(256,512)$, rec.)} & \textbf{3.318 (2.43$\times$)} & \textbf{4.241 (2.44$\times$)} & \textbf{6.654 (2.78$\times$)} & 1.96 / 4.54 \\
\method{} $K{=}4$ ($d_b{=}16$, compact) & 3.302 (2.44$\times$) & 4.224 (2.45$\times$) & 6.639 (2.78$\times$) & 1.95 / 4.53 \\
\textbf{\method{} $K{=}2$ ($d_b{=}(256,512)$)} & \textbf{2.406 (3.35$\times$)} & \textbf{3.089 (3.35$\times$)} & \textbf{4.469 (4.13$\times$)} & 1.06 / 2.36 \\
\method{} $K{=}1$ ($d_b{=}(256,512)$) & 1.948 (4.14$\times$) & 2.513 (4.12$\times$) & 3.376 (5.47$\times$) & 0.60 / 1.27 \\
\method{} $K{=}0$ ($d_b{=}256$, bridge only) & 1.490 (5.41$\times$) & 1.948 (5.31$\times$) & 2.249 (8.21$\times$) & 0.13 / 0.16 \\
\textit{OmniRunner E2E step ($K{=}15 \to K{=}4$ / $K{=}2$)} & 8.40$\to$3.65 (2.30$\times$) & 10.72$\to$4.59 (2.33$\times$) & 18.88$\to$7.05 (2.68$\times$) & $K{=}2$: 3.07/3.88$\times$ \\
\textit{Long context ($\mathrm{ctx}{=}384$, $K{=}4$ / $K{=}2$)} & 3.315 (2.43$\times$) & 4.265 (2.43$\times$) & 6.794 (2.74$\times$) & $K{=}2$: 3.35/4.04$\times$ \\
\midrule
\multicolumn{5}{l}{\textbf{(b) Incremental-KV profile} (Native $K{=}15$ MTP share: 79.5\% / 78.6\% / 75.4\%)} \\
20L Fused-MoE Backbone + Head (floor) & 1.345 (20.4\%) & 1.757 (21.4\%) & 2.089 (24.5\%) & -- \\
Native $K{=}15$ (15-step MTP) & 6.579 (1.00$\times$) & 8.217 (1.00$\times$) & 8.529 (1.00$\times$) & 5.23 / 6.43 \\
\textbf{\method{} $K{=}4$ ($d_b{=}(256,512)$, rec.)} & \textbf{2.950 (2.23$\times$)} & \textbf{3.663 (2.24$\times$)} & \textbf{4.012 (2.13$\times$)} & 1.60 / 1.92 \\
\method{} $K{=}4$ ($d_b{=}16$, compact) & 2.936 (2.24$\times$) & 3.644 (2.25$\times$) & 4.000 (2.13$\times$) & 1.59 / 1.91 \\
\textbf{\method{} $K{=}2$ ($d_b{=}(256,512)$)} & \textbf{2.244 (2.93$\times$)} & \textbf{2.798 (2.94$\times$)} & \textbf{3.154 (2.70$\times$)} & 0.90 / 1.06 \\
\method{} $K{=}1$ ($d_b{=}(256,512)$) & 1.889 (3.48$\times$) & 2.363 (3.48$\times$) & 2.724 (3.13$\times$) & 0.55 / 0.63 \\
\method{} $K{=}0$ ($d_b{=}256$, bridge only) & 1.488 (4.42$\times$) & 1.944 (4.23$\times$) & 2.264 (3.77$\times$) & 0.13 / 0.16 \\
\textit{OmniRunner E2E step ($K{=}15 \to K{=}4$ / $K{=}2$)} & 6.91$\to$3.28 (2.11$\times$) & 8.57$\to$4.01 (2.14$\times$) & 8.93$\to$4.41 (2.03$\times$) & $K{=}2$: 2.69/2.52$\times$ \\
\textit{Long context ($\mathrm{ctx}{=}384$, $K{=}4$ / $K{=}2$)} & 2.951 (2.23$\times$) & 3.681 (2.24$\times$) & 4.168 (2.08$\times$) & $K{=}2$: 2.93/2.63$\times$ \\
\bottomrule
\end{tabular}
\vspace{2pt}

{\scriptsize Strict $K{=}15$ hook parity check yields $0$ code mismatches and $0.0$ max projection difference.}
\end{table}

\paragraph{Paired same-session Asym-Skip latency and memory footprint.}
Asym-Skip omits the frozen backbone linear anchor and removes $5.25\mathrm{M}$ bridge parameters ($-33.8\%$, $-10.02$\,MiB in BF16) on Qwen3-Omni and $15.75\mathrm{M}$ ($-64.5\%$, $-60.07$\,MiB in FP32) on CSM-1B. In paired same-session benchmarks on one A800 GPU (kept separate from the dedicated-GPU timings in Tables~\ref{tab:systems} and~\ref{tab:vllm_omni}), Asym-Skip runs faster than Sym-Skip in all $12/12$ vLLM-Omni 0.32.0 cells across both Re-prefill and Incremental-KV profiles for $B \in \{1, 8, 32\}$ and $K \in \{4, 2\}$. It cuts $B{=}32$ peak VRAM by $10.0$\,MiB while delivering $2.20\times$--$2.23\times$ ($K{=}4$) and $2.71\times$--$2.80\times$ ($K{=}2$) speedups under Incremental-KV and up to $4.01\times$ under Re-prefill ($B{=}32$, $K{=}2$). On standalone PyTorch Unified CG, Asym-Skip matches Sym-Skip within $0.07$\,ms on Qwen3-Omni (faster in $4/6$ cells) and cuts CSM-1B frame latency by $0.14$--$0.28$\,ms across $B \in \{1, 8\}$.

\paragraph{End-to-end multimodal streaming latency.}
Inside the 2-GPU BF16 30B-A3B Thinker--Talker--Code2Wav pipeline, Unified CG + \method{} at $K{=}4$ lowers Talker latency to $12.04$\,ms/frame and speeds up end-to-end streaming on audio, image, and video+audio queries (Table~\ref{tab:mm_e2e_timing}). We split the 48-layer Thinker across two A800 GPUs using $31.45$ and $29.21$\,GiB with a dynamic CG cache of $\max(\text{prefill}) + 256$ and a 12-frame, $0.96$\,s streaming Code2Wav chunk taking $7.3$\,ms (compared with the 16-frame standalone chunk of Table~\ref{tab:systems}), and time six EN/ZH queries under a 180-frame cap. The \texttt{torch.compile(reduce-overhead)} baseline spends $75.4$\,s in warmup, breaks CUDA graph capture on in-place static KV updates, and stalls at $26.89$\,ms/frame. Unified CG + \method{} at $K{=}4$ runs $1.78\times$ faster than CG $K{=}15$, $5.76\times$ faster than HF eager ($69.38$\,ms), and $2.23\times$ faster than \texttt{torch.compile}. Because 48-layer Thinker prefill and first-packet text decoding impose an Amdahl floor on initial latency, end-to-end TTFP with Code2Wav improves by a modest $1.13\times$ ($980.2 \to 870.0$\,ms, $1.71\times$ over HF) even as Talker frames speed up $1.78\times$. Steady-state streaming amortizes this fixed startup cost as utterance length grows and lowers serial RTF from $0.493$ to $0.373$ ($1.32\times$) and pipelined RTF from $0.378$ to $0.262$ ($1.44\times$ over CG and $3.69\times$ over HF).

Under the unpenalized greedy timing harness for $K{\le}2$, free-running rollouts hit the 180-frame cap on $3/6$ queries for $K{=}2$ (mean $122.7$ frames, in contrast to $100.0\%$ EOS under official sampling in Section~\ref{sec:multimodal}) and on $6/6$ for $K{=}1$, where mean length climbs to $180.0$ vs.\ $96.3$ native and artificially dilutes fixed Thinker latency in raw RTF. To separate decoding speed from rollout length, Table~\ref{tab:mm_e2e_timing} pairs raw RTF with matched-length RTF evaluated at native CG $K{=}15$ frame counts. Under matched length, $K{=}4$ stays unchanged at $0.376$ serial and $0.261$ pipelined, $K{=}2$ shifts to $0.354$ and $0.240$, and $K{=}1$ shifts to $0.343$ and $0.231$ compared with raw $0.227$ and $0.168$.

\begin{table}[htbp]
\centering
\caption{Dedicated-GPU end-to-end multimodal latency on Qwen3-Omni-30B-A3B (unfused BF16 HF PyTorch kernels, 48L Thinker across 2 GPUs, 12-frame Code2Wav chunk, 6 audio/image/video queries, 180-frame cap). \textbf{Talker Spd.} is the in-harness Talker+MTP per-frame ratio; \textbf{Matched-Len.\ RTF} normalizes variable rollout lengths to native CG $K{=}15$ frame counts.}
\label{tab:mm_e2e_timing}
\footnotesize
\setlength{\tabcolsep}{3.5pt}
\begin{tabular}{lcccccc}
\toprule
Backend & Talker (ms/f) & Talker Spd.\ (HF / CG) & TTFP no/w/ C2W (ms) & Mean fr. & Raw RTF (ser / pipe) & Matched-Len.\ RTF$^\dagger$ \\
\midrule
HF Eager $K{=}15$ & 69.38 & 1.00$\times$ / 0.31$\times$ & 1483.2 / 1490.6 & 108.7 & 1.073 / 0.966 & 1.083 / 0.968 \\
\texttt{torch.compile} $K{=}15^*$ & 26.89 & 2.58$\times$ / 0.80$\times$ & 1077.5 / 1084.8 & 96.2 & 0.563 / 0.450 & 0.562 / 0.448 \\
Unified CG $K{=}15$ & 21.43 & 3.24$\times$ / 1.00$\times$ & 972.9 / 980.2 & 96.3 & 0.493 / 0.378 & 0.493 / 0.378 \\
\textbf{Unified CG + \method{} $K{=}4$} & \textbf{12.04} & 5.76$\times$ / 1.78$\times$ & 862.8 / 870.0 & 99.3 & 0.373 / 0.262 & \textbf{0.376 / 0.261} \\
\textbf{Unified CG + \method{} $K{=}2$} & \textbf{10.30} & 6.74$\times$ / 2.08$\times$ & 840.8 / 848.1 & 122.7$^\ddagger$ & 0.318 / 0.225 & 0.354 / 0.240 \\
Unified CG + \method{} $K{=}1$ & 9.42 & 7.36$\times$ / 2.27$\times$ & 830.9 / 838.2 & 180.0$^\ddagger$ & 0.227 / 0.168 & 0.343 / 0.231 \\
\bottomrule
\end{tabular}
\vspace{2pt}

{\scriptsize $^*$Under \texttt{reduce-overhead}, \texttt{torch.compile} takes $75.4$\,s warmup and skips CUDA Graphs on in-place KV writes. $^\dagger$Matched-Len.\ RTF evaluates $\mathrm{RTF}_{\mathrm{ser}}$ and $\mathrm{RTF}_{\mathrm{pipe}}$ with $t_{\mathrm{talk}} = t_{\mathrm{prefill}} + N^{\mathrm{nat}}_f \cdot (\mathrm{ms/f})$ and $T_{\mathrm{aud}} = 80 N^{\mathrm{nat}}_f$ at native CG $K{=}15$ lengths (mean $96.3$ frames; full equations and per-query counts in Appendix~\ref{app:protocols}). $^\ddagger$Free-running greedy cap hits: $3/6$ at $K{=}2$, $6/6$ at $K{=}1$.}
\end{table}

\subsection{Mechanism Ablations and Robustness}
\label{sec:ablations}

\begin{figure}[htbp]
  \centering
  \includegraphics[width=\textwidth]{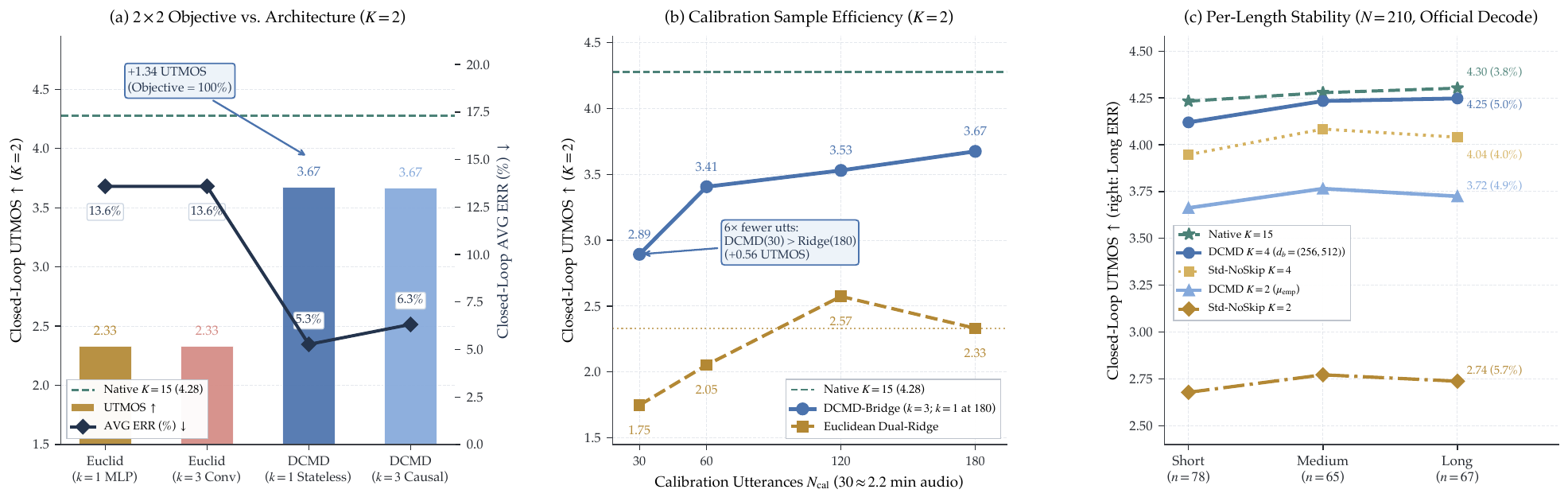}
  \caption{Controlled ablations on Qwen3-Omni. (a)~$2{\times}2$ objective vs.\ temporal context comparison within the frozen-skip family at $K{=}2$. (b)~Calibration sample efficiency across $N_{\mathrm{cal}} \in \{30,\dots,180\}$ (sub-sampled \method{} uses $k{=}3$; see Table~\ref{tab:ablation_2x2_acoustic}). (c)~Duration-stratified UTMOS across short, medium, and long held-out utterances ($N{=}210$), with long-bucket AVG ERR annotated at right.}
  \label{fig:ablation}
\end{figure}

\begin{figure}[htbp]
  \centering
  \includegraphics[width=\textwidth]{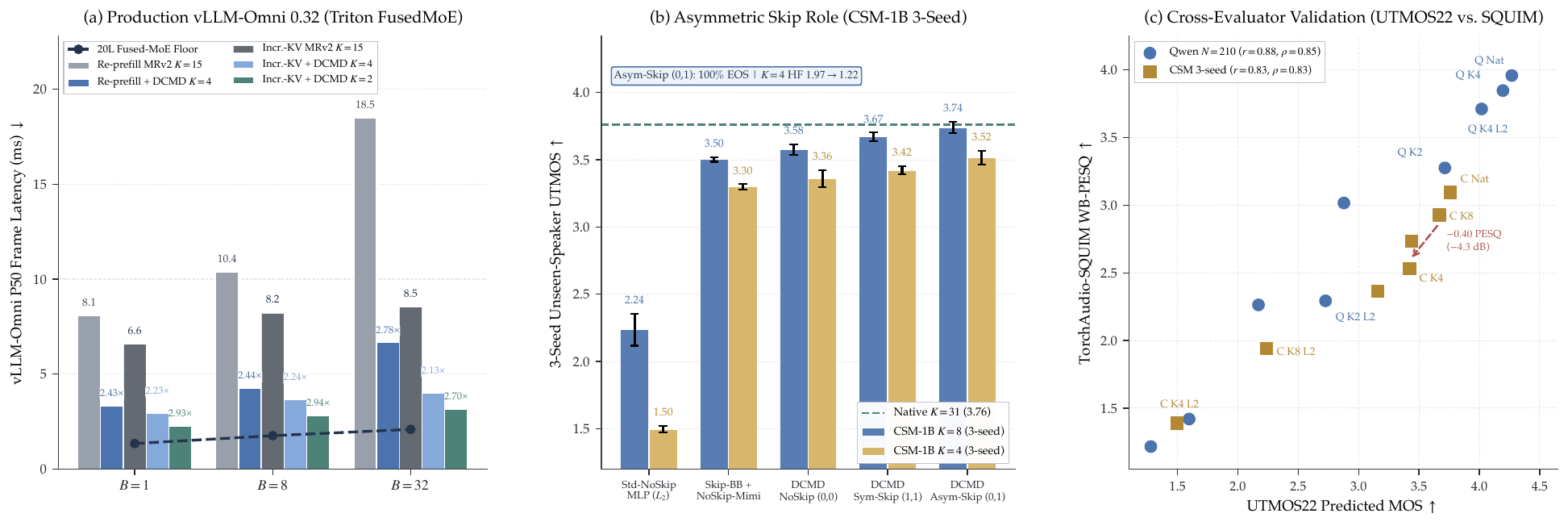}
  \caption{Production fused-engine serving, asymmetric skip ablation, and independent cross-evaluator validation. (a)~P50 frame latency on vLLM-Omni 0.32.0 with \texttt{TritonExperts} FusedMoE, FlashAttention-2, and MRv2 FULL CG across $B \in \{1, 8, 32\}$ for the Re-prefill and Incremental-KV profiles (Table~\ref{tab:vllm_omni}); backbone fusion raises \method{} speedups to $2.13\times$--$2.78\times$ for $K{=}4$ and $2.70\times$--$4.13\times$ for $K{=}2$. (b)~Cross-consumer skip ablation on 3-seed CSM-1B (Table~\ref{tab:noskip_asymmetric}): dropping Mimi's frozen skip hurts UTMOS, while Asym-Skip (0,1) improves over Sym-Skip (1,1) to reach $100\%$ EOS, lower the $K{=}4$ HF ratio ($1.97 \to 1.22$), and lift UTMOS to $3.74/3.52$. (c)~Item-level UTMOS22 vs.\ independent TorchAudio-SQUIM WB-PESQ ($r{=}0.88/0.83$, Table~\ref{tab:qwen_3seed_squim}); SQUIM agrees with the UTMOS22 ordering across both architectures and detects the acoustic drop at CSM-1B $K{=}4$ ($-0.40$ PESQ / $-4.3$\,dB SI-SDR vs.\ $K{=}8$).}
  \label{fig:vllm_validation}
\end{figure}

We next isolate the individual contributions of distillation objective, temporal context, calibration size, waveform loss, and skip connections across both architectures (Tables~\ref{tab:ablation_2x2_acoustic}, \ref{tab:noskip_asymmetric}, and~\ref{tab:qwen_3seed_squim}; Figures~\ref{fig:ablation} and~\ref{fig:vllm_validation}).

\paragraph{Objective, temporal context, and calibration size.}
Within the frozen-skip family at $K{=}2$, a $2{\times}2$ objective-by-context sweep over 6 $(\mathrm{lr}\times\mathrm{wd})$ configurations shows that both $k{=}1$ and $k{=}3$ Euclidean residual heads collapse to the Ridge anchor ($2.332$ UTMOS, $13.59\%$ ERR), unlike the converged target-standardized no-skip $L_2$ MLPs (Table~\ref{tab:qwen_main}). Consumer-manifold distillation drives the $k{=}1$ gain of $+1.343$ UTMOS and $-8.32$\,pp ERR. A $k{=}3$ causal convolution offers no benefit ($\Delta{=}-0.008$, n.s., Table~\ref{tab:ablation_2x2_acoustic}).

Calibration on 3-speaker Qwen3-Omni requires little audio. With 30 utterances (roughly $2.2$\,min of speech), \method{} reaches $2.893$ UTMOS for $K{=}2$, already ahead of Dual-Ridge trained on $6\times$ more data ($2.332$ UTMOS for $N_{\mathrm{cal}}{=}180$; Table~\ref{tab:ablation_2x2_acoustic}, Figure~\ref{fig:ablation}b). On 31 unseen CSM-1B speakers ($N{=}42$ greedy split, Appendix Table~\ref{tab:csm_scaling}), scaling calibration from $N_{\mathrm{tr}}{=}74$ to $400$ lowers $K{=}4$ WER from $28.22\%$ to $12.51\%$ for $d_b{=}64$ and to $6.87\%$ for $d_b{=}256$. Single-run greedy decoding exhibits higher variance than 3-seed stochastic sampling and even inverts UTMOS order at $d_b{=}256$ so $K{=}4$ exceeds $K{=}8$.

\paragraph{Waveform loss and decoupling sweep.}
At the primary operating points, basic multi-resolution STFT distillation through the frozen vocoder already saturates speech quality: on Qwen3-Omni $K{=}4$, Base MR-STFT and +Perceptual agree within $0.002$ UTMOS ($4.202$ vs.\ $4.200$), and on CSM-1B Mimi ($K{=}8, 4$) they stay within $0.006$ UTMOS ($3.660 \to 3.664$ and $3.483 \to 3.489$; Appendix Table~\ref{tab:csm_scaling}). Backpropagation through the frozen waveform decoder, rather than loss-weight tuning, therefore drives the primary gain. Under extreme truncation ($K{\le}2$ on Qwen3-Omni), the full +Perceptual configuration of Eq.~(\ref{eq:loss_w}) ($d_b{=}512$, 20\,ep) yields $+0.098$ UTMOS over the baseline Base MR-STFT ($d_b{=}256$, 12\,ep) configuration ($3.594 \to 3.692$, ERR unchanged at $5.56\%$) and lifts $K{=}1$ from $3.094$ to $3.148$ (Table~\ref{tab:ablation_2x2_acoustic}). With the shared Talker head fixed, the 4-factor decoupling sweep in the bottom panel of Table~\ref{tab:ablation_2x2_acoustic} compares our default SiLU/learnable-$\alpha$ block (Section~\ref{sec:method}) against a Pre-LN GELU/fixed-$\alpha$ residual block with $\mathrm{Drop}(\mathrm{GELU}(\mathrm{Linear}(d_{\mathrm{in}}, d_b)(\mathrm{LN}(x_t))))$ and fixed scalar $y_{\mathrm{scale}}$. This sweep separates the $K{=}2$ improvement into independent contributions from the SiLU/learnable-$\alpha$ residual block (up to $+0.039$ UTMOS on $N{=}210$) and the +Perceptual objective (up to $+0.058$), while widening to $512$/20\,ep adds no UTMOS gain and elevates the median HF ratio from $1.280$ to $1.497$.\footnote{Main benchmark tables retain the $d_b{=}(256,512)$ checkpoints for cross-table parity across systems, vLLM-Omni, and multimodal suites; new calibrations can use $d_b{=}256$ for 12 epochs to match UTMOS without the $1.280 \to 1.497$ HF rise.} Neither a multi-scale STFT Wave-GAN nor conditional FiLM noise + GAN improves over deterministic training at $K{=}2$ ($3.666$ and $3.651$ vs.\ $3.692$), and both elevate high-frequency energy.

\paragraph{Skip connections and consumer asymmetry.}
Without either frozen linear anchor, target-standardized NoSkip \method{} retains over $93\%$ of \method{}'s lead over Std-NoSkip MLP ($L_2$) on both architectures, with gains up to $+0.98$ UTMOS on Qwen3-Omni and $+1.87$ on CSM-1B (Table~\ref{tab:noskip_asymmetric}, Figure~\ref{fig:vllm_validation}b). A $2{\times}2$ sweep over $(\gamma_\cA, \gamma_\cW) \in \{0,1\}^2$ isolates a sharp asymmetry between the closed-loop backbone and open-loop vocoder, matching Proposition~\ref{prop:drift}(a). Because offline teacher-forced calibration fits the unnormalized dense linear anchor $W^{(\cA)}_{\mathrm{ridge}} x_t$ solely on unperturbed native states $h^*_t$, closed-loop state perturbations $\delta h_t$ ($\epsilon_{\mathrm{state}}$ in Section~\ref{sec:theory}) extrapolate linearly without saturation when $\gamma_\cA{=}1$. Amplified hidden-state drift then feeds into the shared causal descriptor $x_t$ in Eq.~(\ref{eq:features}) and perturbs both subsequent backbone steps and Mimi's dense linear readout $W^{(\cW)}_{\mathrm{ridge}} x_t$, even with Mimi's own weights fixed. With $\gamma_\cA{=}0$, all backbone corrections pass through $\mathrm{LN}(x_t)$ and smooth SiLU gating, which damps $\delta h_t$ scale drift before it propagates through $x_t$. On CSM-1B, $\gamma_\cA{=}0$ drops $15.73\mathrm{M}$ of $19.66\mathrm{M}$ frozen anchor weights ($80\%$ fewer) and resolves both the non-EOS runaways and the $K{=}4$ spectral brightening identified in Section~\ref{sec:csm_results}. The open-loop waveform decoder receives no closed-loop feedback and still benefits from its frozen linear anchor ($\gamma_\cW{=}1$): removing Mimi's skip costs $-0.167$ UTMOS for $K{=}8$ and $-0.123$ for $K{=}4$ on CSM-1B, and keeping Code2Wav's skip adds $+0.016$ on Qwen3-Omni $K{=}4$ (all significant under paired bootstrap, Appendix Table~\ref{tab:bootstrap_cis}). Across both architectures, Asym-Skip ($\gamma{=}(0,1)$, NoSkip-BB + Skip-Mimi and NoSkip-Talker + Skip-C2W) attains our strongest overall quality (Tables~\ref{tab:qwen_main}, \ref{tab:csm_main}, and~\ref{tab:noskip_asymmetric}).

\paragraph{Multi-seed stability, rank sensitivity, and independent TorchAudio-SQUIM evaluation.}
Across three paired seeds $\{42, 142, 242\}$ on Qwen3-Omni $N{=}210$, every core arm stays within $\mathrm{std} \le 0.027$ UTMOS (Table~\ref{tab:qwen_3seed_squim}a). At $K{=}4$, \method{} with $\mu_{\mathrm{tab}}$ scores $4.199{\pm}0.007$ UTMOS and matches LoRA-Talker + DCMD-C2W ($4.213{\pm}0.002$; $\Delta{=}+0.013$, $95\%$ CI $[-0.002, +0.027]$). For $K{=}4$, Asym-Skip ($4.185{\pm}0.010$ UTMOS, $3.39\%$ ERR, $3.851$ WB-PESQ) statistically matches both Sym-Skip ($\mu_{\mathrm{tab}}$) and Sym-Skip ($\mu_{\mathrm{emp}}$). At $K{=}2$, $\mu_{\mathrm{emp}}$ leads $\mu_{\mathrm{tab}}$ by $+0.040$, NoSkip \method{} scores $3.710{\pm}0.004$, and Asym-Skip attains $3.719{\pm}0.015$ UTMOS with $3.284$ WB-PESQ, significantly ahead of Sym-Skip $\mu_{\mathrm{tab}}$ ($+0.073$ UTMOS) and $\mu_{\mathrm{emp}}$ ($+0.032$ UTMOS; Appendix Table~\ref{tab:bootstrap_cis_batchd}). Across $16{,}176$ evaluated waveforms, reference-free TorchAudio-SQUIM~\citep{kumar2023squim} tracks UTMOS22 closely across all three cohorts (Pearson $r{=}0.73$--$0.88$; Table~\ref{tab:qwen_3seed_squim}a--b, Figure~\ref{fig:vllm_validation}c); it reproduces the same method ordering on WB-PESQ, STOI, and SI-SDR and detects the acoustic drop of CSM-1B $K{=}4$ below $K{=}8$.

In a bottleneck width sweep over $d_b \in \{16,\dots,512\}$ on Qwen3-Omni, the smallest rank $d_b{=}16$ attains the lowest validation KL ($0.1109$), validation STFT ($0.9159$), and closed-loop ERR ($4.61\%$). In the same sweep, $d_b{=}256$ maintains consistent 3-seed quality at $3.664{\pm}0.078$ for $K{=}2$ and $4.075{\pm}0.036$ for $K{=}4$ (Appendix Table~\ref{tab:rank_seed}; see Appendix~\ref{app:negatives} for secondary $N{=}60$ variant notes).

\begin{table}[htbp]
\centering
\caption{Controlled ablations on Qwen3-Omni ($N{=}60$ held-out greedy decoding, no repetition penalty; plus $N{=}210$ official decoding in the bottom panel): $2{\times}2$ objective vs.\ temporal context ($K{=}2$, $d_b{=}256$, Base MR-STFT), calibration sample efficiency, stateless $k{=}1$ acoustic loss variants, and 4-factor +Perceptual decoupling.}
\label{tab:ablation_2x2_acoustic}
\footnotesize
\setlength{\tabcolsep}{4.3pt}
\begin{tabular}{llcccc}
\toprule
Study & Variant & UTMOS $\uparrow$ & SIM-O $\uparrow$ & AVG ERR (\%) $\downarrow$ & HF Ratio \\
\midrule
\multirow{4}{*}{\shortstack[l]{2$\times$2 Factor\\($K{=}2$, $d_b{=}256$)}}
 & FrozenSkip MLP ($L_2$, $k{=}1$, best of 6) & 2.332 & 0.9169 & 13.59 & -- \\
 & FrozenSkip Conv ($L_2$, $k{=}3$, best of 6) & 2.332 & 0.9169 & 13.59 & -- \\
 & \textbf{\method{} ($k{=}1$ stateless MLP)} & \textbf{3.675} & \textbf{0.9652} & \textbf{5.27} & -- \\
 & \method{} ($k{=}3$ CausalConv1d) & 3.666 & 0.9643 & 6.32 & -- \\
\midrule
\multirow{6}{*}{\shortstack[l]{Sample Efficiency\\($K{=}2$, Base)$^\S$}}
 & Dual-Ridge ($N_{\mathrm{cal}}{=}30/60/120/180$) & 1.75 / 2.05 / 2.57 / 2.33 & 0.9169$^\dagger$ & 13.59$^\dagger$ & -- \\
 & \method{} ($N_{\mathrm{cal}}{=}30$, $\approx 2.2$\,min audio) & 2.893 & 0.9179 & 14.20 & -- \\
 & \method{} ($N_{\mathrm{cal}}{=}60$) & 3.406 & 0.9428 & 11.23 & -- \\
 & \method{} ($N_{\mathrm{cal}}{=}120$) & 3.530 & 0.9510 & 8.35 & -- \\
 & \textbf{\method{} ($N_{\mathrm{cal}}{=}180$, $k{=}1$ / $k{=}3$)} & \textbf{3.675} / 3.666 & \textbf{0.9652} & \textbf{5.27} & -- \\
 & Native $K{=}15$ reference & 4.278 & 1.0000 & 2.51 & 1.000 \\
\midrule
\multirow{8}{*}{\shortstack[l]{Acoustic Recipe\\Variants\\($k{=}1$, Talker $d_b{=}256$)}}
 & $K{=}2$ Base ($d_b{=}256$, 12\,ep): MR-STFT + pre/up FM & 3.594 & 0.9700 & 5.56 & 1.283 \\
 & \textbf{$K{=}2$ +Perceptual ($d_b{=}512$, 20\,ep)} & \textbf{3.692} & 0.9688 & 5.56 & 1.356 \\
 & $K{=}2$ +Deterministic Wave-GAN & 3.666 & 0.9704 & 5.59 & 1.434 \\
 & $K{=}2$ +Stochastic FiLM Noise + GAN & 3.651 & 0.9705 & 6.05 & 1.299 \\
 & $K{=}1$ Base $\to$ +Perceptual & 3.094 $\to$ 3.148 & 0.9539$^\ddagger$ & 8.20$^\ddagger$ & 1.465$^\ddagger$ \\
 & $K{=}1$ +Deterministic Wave-GAN & \textbf{3.158} & 0.9545 & 8.39 & 1.583 \\
 & $K{=}1$ +Stochastic FiLM Noise + GAN & 3.152 & 0.9549 & 8.19 & 1.501 \\
 & $K{=}4$ Base $\to$ +Perceptual & 4.136 $\to$ \textbf{4.138} & 0.9650$^\ddagger$ & 7.06$^\ddagger$ & 1.324$^\ddagger$ \\
\midrule
\multirow{6}{*}{\shortstack[l]{4-Factor +Perc.\\Decoupling$^\P$\\($N{=}60$ / $N{=}210$)}}
 & $K{=}2$ GELU/fixed-$\alpha$ (256, 12\,ep): Base $\to$ +Perc. & 3.601$\to$3.646 / 3.640$\to$3.698 & 0.9718 & 3.73 & 1.24$\to$1.33 \\
 & \textbf{$K{=}2$ SiLU/learnable-$\alpha$ (256, 12\,ep): Base $\to$ +Perc.} & 3.665$\to$\textbf{3.700} / 3.679$\to$\textbf{3.705} & 0.9718 & 3.62 & 1.21$\to$1.28 \\
 & $K{=}2$ SiLU/learnable-$\alpha$ (512, 20\,ep): Base $\to$ +Perc. & 3.656$\to$3.693 / 3.688$\to$3.695 & 0.9724 & 3.78 & 1.30$\to$1.50 \\
 & $K{=}1$ GELU/fixed-$\alpha$ (256, 12\,ep): Base $\to$ +Perc. & 3.056$\to$3.115 / -- & 0.9540 & 8.31 & 1.18$\to$1.37 \\
 & $K{=}4$ GELU/fixed-$\alpha$ (256, 12\,ep): Base $\to$ +Perc. & 4.137$\to$4.122 / 4.202$\to$4.200 & 0.9772 & 4.00 & \textbf{0.99}$\to$1.09 \\
 & \multicolumn{5}{l}{\textit{Attribution at $K{=}2$}: Block upgrade $+0.055$--$0.064$ ($N{=}60$) / $+0.039$ ($N{=}210$); pure +Perc.\ $+0.035$--$0.045$ / $+0.026$--$0.058$; 512/20ep $\Delta{\approx}-0.01$.} \\
\bottomrule
\end{tabular}
\vspace{2pt}

{\scriptsize $^\dagger$Dual-Ridge SIM-O/ERR at $N_{\mathrm{cal}}{=}180$ (sub-sampled metrics and $N_{\mathrm{cal}}{=}120{\to}180$ $\lambda_c$ dip in Appendix~\ref{app:negatives}). $^\ddagger$+Perceptual endpoint (Base endpoints in Appendix~\ref{app:negatives}). $^\S$Sub-sampled \method{} ($N_{\mathrm{cal}}{\le}120$) uses $k{=}3$ CausalConv1d. $^\P$Fixed frozen Talker isolating loss, residual block (GELU/fixed-$\alpha$ vs.\ SiLU/learnable-$\alpha$), and width/epochs ($256$/12\,ep vs.\ $512$/20\,ep); UTMOS is $N{=}60$/$N{=}210$, SIM-O/ERR/HF from $N{=}210$ ($N{=}60$ at $K{=}1$).}
\end{table}

\begin{table}[htbp]
\centering
\caption{Cross-architecture frozen Ridge skip ablation over skip indicators $\gamma{=}(\gamma_{\cA},\gamma_{\cW})\in\{0,1\}^2$, comparing symmetric Sym-Skip ($\gamma{=}(1,1)$), target-standardized NoSkip ($\gamma{=}(0,0)$), and asymmetric single-skip pairings including Asym-Skip ($\gamma{=}(0,1)$) on Qwen3-Omni ($N{=}210$ and MM $N{=}36$, official decoding) and Sesame CSM-1B (31 unseen speakers, 3 seeds $\times N{=}40$).}
\label{tab:noskip_asymmetric}
\footnotesize
\setlength{\tabcolsep}{4.0pt}
\begin{tabular}{lccccc}
\toprule
Architecture / Variant & UTMOS $\uparrow$ & SIM-O / P $\uparrow$ & ERR / WER (\%) $\downarrow$ & EOS (\%) & HF (med) \\
\midrule
\multicolumn{6}{l}{\textbf{(a) Qwen3-Omni-30B-A3B} ($N{=}210$ official decoding; $d_b{=}(256,512)$)} \\
$K{=}4$ Std-NoSkip MLP ($L_2$, 0 skip) & 4.019 & 0.9726 & 3.65 & 100.0 & 1.28 \\
$K{=}4$ NoSkip \method{} ($\gamma{=}(0,0)$) & 4.179 & 0.9759 & 3.54 & 100.0 & 1.10 \\
$K{=}4$ Skip-Talker + NoSkip-C2W ($\gamma{=}(1,0)$) & 4.179 & 0.9783 & 3.75 & 100.0 & 1.03 \\
$K{=}4$ Sym-Skip \method{} ($\mu_{\mathrm{tab}}$, $\gamma{=}(1,1)$) & 4.195 & 0.9785 & 3.80 & 100.0 & 1.15 \\
\textbf{$K{=}4$ NoSkip-Talker + Skip-C2W ($\gamma{=}(0,1)$, Asym-Skip)} & \textbf{4.197} & 0.9765 & 3.61 & 100.0 & 1.19 \\
\cmidrule(lr){1-6}
$K{=}2$ Std-NoSkip MLP ($L_2$, 0 skip) & 2.726 & 0.9511 & 4.37 & 100.0 & 1.73 \\
$K{=}2$ Skip-Talker + NoSkip-C2W ($\gamma{=}(1,0)$) & 3.634 & 0.9739 & 3.32 & 100.0 & 1.36 \\
$K{=}2$ Sym-Skip \method{} ($\gamma{=}(1,1)$; $\mu_{\mathrm{tab}}$/$\mu_{\mathrm{emp}}$: 3.629/3.714) & 3.714 & 0.9734 & 3.80 & 100.0 & 1.33 \\
$K{=}2$ NoSkip \method{} ($\gamma{=}(0,0)$; MM $N{=}36$: 3.580, 0.54\% ERR) & 3.705 & 0.9731 & 3.63 & 100.0 & 1.20 \\
\textbf{$K{=}2$ NoSkip-Talker + Skip-C2W ($\gamma{=}(0,1)$, Asym-Skip)} & \textbf{3.726} & 0.9713 & 3.79 & 100.0 & 1.11 \\
\midrule
\multicolumn{6}{l}{\textbf{(b) Sesame CSM-1B} (31 unseen speakers, 3-seed $N{=}40{\times}3$; $d_b{=}256$)} \\
$K{=}8$ Std-NoSkip MLP ($L_2$, 0 skip) & 2.237$\pm$0.120 & 0.8641 & 34.91$\pm$5.64 & 84.2 & 0.78 \\
$K{=}8$ Skip-BB + NoSkip-Mimi ($\gamma{=}(1,0)$) & 3.502$\pm$0.017 & 0.9402 & 4.71$\pm$0.34 & 97.5 & 1.12 \\
$K{=}8$ NoSkip \method{} ($\gamma{=}(0,0)$) & 3.576$\pm$0.040 & 0.9406 & 2.84$\pm$0.53 & 100.0 & 1.14 \\
$K{=}8$ Sym-Skip \method{} ($\gamma{=}(1,1)$) & 3.670$\pm$0.032 & 0.9462 & 4.57$\pm$0.67 & 97.5 & 1.23 \\
\textbf{$K{=}8$ NoSkip-BB + Skip-Mimi ($\gamma{=}(0,1)$, Asym-Skip)} & \textbf{3.739$\pm$0.043} & 0.9450 & 2.25$\pm$0.61 & 100.0 & 1.09 \\
\cmidrule(lr){1-6}
$K{=}4$ Std-NoSkip MLP ($L_2$, 0 skip) & 1.496$\pm$0.026 & 0.7260 & 91.61$\pm$16.64 & 62.5 & 0.14 \\
$K{=}4$ Skip-BB + NoSkip-Mimi ($\gamma{=}(1,0)$) & 3.299$\pm$0.019 & 0.9384 & 3.60$\pm$0.59 & 99.2 & 1.75 \\
$K{=}4$ NoSkip \method{} ($\gamma{=}(0,0)$) & 3.361$\pm$0.063 & 0.9378 & 2.34$\pm$0.53 & 100.0 & 1.32 \\
$K{=}4$ Sym-Skip \method{} ($\gamma{=}(1,1)$) & 3.421$\pm$0.029 & 0.9449 & 2.81$\pm$0.80 & 99.2 & 1.97 \\
\textbf{$K{=}4$ NoSkip-BB + Skip-Mimi ($\gamma{=}(0,1)$, Asym-Skip)} & \textbf{3.515$\pm$0.051} & 0.9476 & 1.72$\pm$0.40 & 100.0 & 1.22 \\
\bottomrule
\end{tabular}
\end{table}

\begin{table}[htbp]
\centering
\caption{Three-seed Qwen3-Omni replication ($N{=}210 \times 3$ paired seeds $\{42,142,242\}$) and independent TorchAudio-SQUIM~\citep{kumar2023squim} evaluation (reference-free WB-PESQ, STOI, SI-SDR, and same-speaker non-matching SQUIM-MOS; correlation cohorts $n{=}4{,}620$ on Qwen3-Omni and $n{=}2{,}040$ on CSM-1B), including Asym-Skip ($\gamma{=}(0,1)$) in both panels (CSM-1B UTMOS/WER/EOS from Table~\ref{tab:noskip_asymmetric}).}
\label{tab:qwen_3seed_squim}
\footnotesize
\setlength{\tabcolsep}{3.0pt}
\begin{tabular}{lccccccc}
\toprule
Method (3-seed mean $\pm$ std) & UTMOS $\uparrow$ & ERR (\%) $\downarrow$ & EOS (\%) & WB-PESQ $\uparrow$ & STOI $\uparrow$ & SI-SDR $\uparrow$ & SQ-MOS $\uparrow$ \\
\midrule
\multicolumn{8}{l}{\textbf{(a) Qwen3-Omni-30B-A3B} ($N{=}210 \times 3$ seeds: $\{42, 142, 242\}$, official decoding)} \\
Native $K{=}15$ & 4.265$\pm$0.003 & 3.30$\pm$0.13 & 100.0 & 3.978$\pm$0.014 & 0.9976 & 27.56 & 4.664 \\
$K{=}4$ Std-NoSkip MLP ($L_2$) & 4.026$\pm$0.005 & 3.53$\pm$0.08 & 100.0 & 3.702$\pm$0.007 & 0.9948 & 24.54 & 4.626 \\
$K{=}4$ NoSkip \method{} (0 skip) & 4.172$\pm$0.007 & 3.40$\pm$0.26 & 100.0 & 3.831$\pm$0.016 & 0.9961 & 25.58 & 4.626 \\
$K{=}4$ \method{} ($d_b{=}16$) & 4.191$\pm$0.007 & 3.68$\pm$0.16 & 100.0 & 3.831$\pm$0.009 & 0.9960 & 25.58 & 4.613 \\
\textbf{$K{=}4$ \method{} ($d_b{=}(256,512)$, $\mu_{\mathrm{tab}}$)} & \textbf{4.199$\pm$0.007} & 3.71$\pm$0.37 & 100.0 & \textbf{3.861$\pm$0.014} & 0.9965 & 25.94 & 4.647 \\
$K{=}4$ \method{} ($d_b{=}(256,512)$, $\mu_{\mathrm{emp}}$) & 4.188$\pm$0.001 & 3.68$\pm$0.38 & 99.8 & 3.847$\pm$0.009 & 0.9957 & 25.75 & 4.617 \\
$K{=}4$ Asym-Skip \method{} ($\gamma{=}(0,1)$) & 4.185$\pm$0.010 & 3.39$\pm$0.38 & 100.0 & 3.851$\pm$0.011 & 0.9964 & 25.91 & 4.614 \\
$K{=}4$ LoRA-Talker + DCMD-C2W & 4.213$\pm$0.002 & 3.02$\pm$0.13 & 100.0 & 3.879$\pm$0.004 & 0.9966 & 26.23 & 4.622 \\
\cmidrule(lr){1-8}
$K{=}2$ Std-NoSkip MLP ($L_2$) & 2.740$\pm$0.010 & 4.43$\pm$0.26 & 100.0 & 2.343$\pm$0.036 & 0.9529 & 11.70 & 4.550 \\
$K{=}2$ \method{} ($d_b{=}16$) & 3.563$\pm$0.012 & 3.87$\pm$0.28 & 99.7 & 3.075$\pm$0.028 & 0.9818 & 16.37 & 4.556 \\
$K{=}2$ \method{} ($d_b{=}(256,512)$, $\mu_{\mathrm{tab}}$) & 3.646$\pm$0.012 & 3.56$\pm$0.09 & 100.0 & 3.198$\pm$0.012 & 0.9858 & 17.39 & 4.557 \\
$K{=}2$ \method{} ($d_b{=}(256,512)$, $\mu_{\mathrm{emp}}$) & 3.686$\pm$0.025 & 4.18$\pm$0.52 & 100.0 & 3.271$\pm$0.004 & 0.9874 & 17.90 & 4.613 \\
$K{=}2$ NoSkip \method{} (0 skip) & 3.710$\pm$0.004 & 4.07$\pm$0.39 & 100.0 & \textbf{3.320$\pm$0.011} & 0.9894 & 18.47 & 4.575 \\
\textbf{$K{=}2$ Asym-Skip \method{} ($\gamma{=}(0,1)$)} & \textbf{3.719$\pm$0.015} & 3.93$\pm$0.31 & 100.0 & 3.284$\pm$0.020 & 0.9889 & 18.26 & 4.559 \\
$K{=}2$ LoRA-Talker + DCMD-C2W & 3.754$\pm$0.027 & 3.65$\pm$0.17 & 100.0 & 3.356$\pm$0.011 & 0.9905 & 18.74 & 4.588 \\
\midrule
\multicolumn{8}{l}{\textbf{(b) Sesame CSM-1B Independent SQUIM Evaluation} (31 unseen speakers, $N{=}40{\times}3$; UTMOS/WER in Table~\ref{tab:csm_main})} \\
Native $K{=}31$ & -- & -- & -- & 3.094$\pm$0.009 & 0.9743 & 19.80 & 4.348 \\
$K{=}8$ Std-NoSkip MLP ($L_2$) & -- & -- & -- & 1.942$\pm$0.070 & 0.8963 & 3.96 & 3.299 \\
$K{=}8$ Backbone-Only / Cross-mapped (BB$\to$Mimi: 2.687) & -- & -- & -- & 2.732$\pm$0.059 & 0.9589 & 16.81 & 4.118 \\
$K{=}8$ NoSkip \method{} (0 skip) & -- & -- & -- & 2.917$\pm$0.035 & 0.9663 & 17.03 & 4.283 \\
$K{=}8$ \method{} ($d_b{=}256$, rec.) & -- & -- & -- & 2.928$\pm$0.037 & 0.9688 & 18.37 & 4.233 \\
\textbf{$K{=}8$ Asym-Skip \method{} ($\gamma{=}(0,1)$)} & \textbf{3.739$\pm$0.043} & \textbf{2.25$\pm$0.61} & 100.0 & \textbf{3.055$\pm$0.029} & \textbf{0.9703} & \textbf{18.44} & \textbf{4.359} \\
\cmidrule(lr){1-8}
$K{=}4$ Std-NoSkip MLP ($L_2$) & -- & -- & -- & 1.388$\pm$0.006 & 0.7871 & $-10.70$ & 2.774 \\
$K{=}4$ Backbone-Only / Cross-mapped (BB$\to$Mimi: 2.093) & -- & -- & -- & 2.364$\pm$0.082 & 0.9353 & 13.25 & 4.124 \\
$K{=}4$ NoSkip \method{} (0 skip) & -- & -- & -- & 2.527$\pm$0.072 & 0.9523 & 12.78 & 4.197 \\
$K{=}4$ \method{} ($d_b{=}256$) & -- & -- & -- & 2.533$\pm$0.073 & 0.9466 & 14.09 & 4.270 \\
\textbf{$K{=}4$ Asym-Skip \method{} ($\gamma{=}(0,1)$)} & \textbf{3.515$\pm$0.051} & \textbf{1.72$\pm$0.40} & 100.0 & \textbf{2.583$\pm$0.083} & 0.9519 & 13.38 & 4.268 \\
\bottomrule
\end{tabular}
\end{table}

\FloatBarrier

\section{Related Work}
\label{sec:related}

\paragraph{Omni-modal speech architectures and serving efficiency.}
Streaming omni-modal models pair large language backbones with neural-codec speech decoders, including Qwen2.5-Omni~\citep{qwen2025qwen25omni}, Qwen3-Omni~\citep{xu2025qwen3omni}, Moshi~\citep{defossez2024moshi}, and Sesame CSM-1B~\citep{sesame2025csm1b}, as well as reproduction studies of Talker BF16 label sensitivity~\citep{chen2026qwen3talkerrepro}. Serving and compression work on these models targets prefill, scheduling, and kernel execution. Systems efforts include unified serving in vLLM-Omni~\citep{vllmomni2026}, SM-partitioned asynchronous SpeechLM lanes in VoxServe~\citep{kamahori2026voxserve}, and automated megakernel boundary selection for streaming TTS such as Qwen3-TTS~\citep{chatterjee2026megakernel}. Model-side methods include token selection~\citep{chen2026avoc,yang2026omniselect}, KV quantization~\citep{yoo2026omnikvquant}, structural compression~\citep{feng2026r2omni}, and MoE expert pruning~\citep{cao2026pwpruning,kim2026maep,huang2026modes,li2026prose}. These optimizations leave the intra-frame depth loop intact and stack with \method{} in our vLLM-Omni benchmarks. On the geometric side, \citet{liu2026moegeometry} introduces a Jacobian--PCA--Grassmann analysis for expert-local functional decorrelation in pretrained MoE Transformers, and we adapt this spectral--Grassmann formulation to residual-input sensitivity between two frozen speech consumers.

\paragraph{RVQ residual estimation, codec resynthesis, and variable-bitrate coding.}
Several lines of work estimate or reduce fine RVQ layers, mostly during model training or for open-loop decoding. During \emph{generative model training}, ResGen~\citep{kim2025resgen} removes depth-dependent sampling steps by predicting collective RVQ embeddings through masked discrete diffusion and variational inference with a Mixture-of-Gaussians negative log-likelihood and stochastic sampling, rather than deterministic post-hoc $L_2$ regression. Our frozen-model baselines, FrozenSkip MLP ($L_2$) and Std-NoSkip MLP ($L_2$), test deterministic isotropic $L_2$ analogues and explain why isotropic regression breaks down under low-rank consumer Jacobians. For single-space decoding, \citet{liu2024codecresynthesis} map codec tokens directly to waveform synthesis, while GIR~\citep{schmidttraub2026gir} predicts all $D{-}1$ fine RVQ layers in continuous codebook space via a CLIP-style symmetric contrastive loss. Our Norm-Matched baseline tests residual-norm scaling alone rather than full contrastive retrieval. Variable-bitrate RVQ~\citep{chae2025vrvqaudio,chae2025vrvqspeech} and training-free marginal-utility allocation such as BAMU~\citep{zhao2026bamu} likewise adjust per-frame bitrates for open-loop coding without addressing closed-loop feedback drift. In codec design, HARP~\citep{yang2026harp} retrains neural audio codecs with harmonic-aware residual partitioning so truncated RVQ layers degrade more gracefully, modifying the codec itself rather than calibrating a frozen checkpoint.

\paragraph{Accelerating multi-codebook speech generation.}
i-LAVA~\citep{purwar2025ilava} identifies CSM-1B's 32-step Mimi RVQ loop as the dominant voice-to-voice bottleneck and truncates RVQ iterations at the cost of acoustic quality. A concurrent third-party OpenReview preprint~\citep{anonymous2026drafting} characterizes cross-frame speculation costs and shows that a fixed codebook-mean correction recovers $92\%$ of the WER penalty from truncating inter-frame feedback, though its $m{=}7$ control still generates all 16 codes and drops feedback information rather than tail compute. Among post-hoc approaches, \citet{durmus2026rvqspec} accelerate the frozen \texttt{MultiCodeDecoder} of Qwen3-TTS through lossless position-aware speculative decoding to achieve roughly $2\times$ speedups with variable acceptance steps when exact discrete recovery is required. \citet{chen2026voicebridge} instead connect a frozen generator to a separately pretrained frozen decoder via a lightweight feedforward bridge that folds residual passes into four geometric groups, which shortens serial depth while keeping all 16 codebook heads and total FLOPs intact.

\method{} discards the tail RVQ passes inside one frozen model and distills dedicated heads for both waveform synthesis and next-frame backbone feedback. Trading exact discrete recovery for fixed-shape truncation inside one static CUDA graph yields three hard system advantages over lossless RVQ speculative decoding~\citep{durmus2026rvqspec}. First, fixed-shape execution eliminates batch-level straggler divergence at $B > 1$ and maintains $\le 11\,\mu\mathrm{s}$ jitter up to $B{=}32$ with zero rollback overhead. Second, it delivers larger relative speedups once MoE backbones are fused ($2.1\times$--$4.1\times$ in vLLM-Omni). Third, it scales to 32-codebook chains such as CSM-1B ($2.5\times$--$3.3\times$ speedups down to $K{=}4$). Other acceleration lines retrain the speech backbone or codec from scratch, such as speculative decoding for autoregressive TTS~\citep{li2025speechspec,lin2025speechspec,nguyen2024mtpspec,xu2027msmtp,bian2026decodebeforeyouhear}, masked or mean-flow distillation in VocalNet-MDM~\citep{cheng2026vocalnetmdm} and FlashTTS~\citep{xie2026flashtts}, and frame-stacked or flattened transformers such as Llama-Mimi~\citep{fejgin2025framestacked,sugiura2025llamamimi}. Parallel work explores block-wise or decoupled diffusion~\citep{su2026ultralowlatency,hwang2026decoupled} and continuous or hybrid tokenizers~\citep{amap2025qtts,meng2024melle,xia2024kalle,song2025distar,luo2026stablear,li2026fulldit,zhang2026duet,yang2025softdiscretization}. Similarly, DiffuPlex~\citep{kim2026diffuplex} adapts full-duplex depth-transformer dialog models to rolling masked diffusion, while RTD~\citep{paswan2026rtd} distills few-step masked diffusion TTS through lightweight LoRA adapters; all of these approaches retrain or modify the generator, codec, or backbone weights rather than keeping every pretrained weight frozen.

\section{Limitations and Broader Impact}
\label{sec:limitations}

Under aggressive truncation ($K{=}2$ on Qwen3-Omni and $K{=}4$ on CSM-1B), speech quality remains below native fidelity. The drop is steepest on the higher-pitched female voice \texttt{chelsie}, where neither Wave-GAN nor conditional FiLM noise closed the gap, and long utterances on Qwen3-Omni at $K{=}4$ also see a mild rise in error rate. On CSM-1B, Sym-Skip ($\gamma{=}(1,1)$) calibration at $K{=}4$ elevates $>4$\,kHz energy; although Asym-Skip ($\gamma{=}(0,1)$) corrects this spectral brightening, objective TorchAudio-SQUIM scores still place $K{=}4$ acoustically below $K{=}8$. We therefore recommend $K{=}4$ on Qwen3-Omni and $K{=}8$ on CSM-1B for near-native automated quality, and reserve CSM-1B $K{=}4$ for a high-speed tier.

Calibration cost grows with speaker diversity: 180 offline teacher-forced utterances suffice at $d_b{=}16$ on 3-speaker Qwen3-Omni, while unseen-speaker generalization on CSM-1B takes $N_{\mathrm{tr}}{=}400$ utterances and a wider $d_b{=}256$ bottleneck. Although our evaluation covers two model families, English and Chinese speech, 36 real multimodal queries ($n{=}12$ per modality), 60 expressive bilingual utterances, and 48 zero-shot 3-turn CSM-1B conversations (scored with WavLM-base-plus-sv, Whisper, UTMOS22, TorchAudio-SQUIM, acoustic $F_0$/RMS contours, and neural emotion embeddings), it does not yet include human blind listening tests, noisy acoustic channels, additional languages, or on-policy closed-loop training such as DAgger or scheduled sampling. On the systems side, our vLLM-Omni 0.32.0 benchmark measures only the Stage-1 Talker runner across $B \in \{1, 8, 32\}$, without live concurrent scheduling of disaggregated Thinker+Talker+Code2Wav stages.

All pretrained weights remain frozen, so \method{} adds no voice-cloning capability beyond the base checkpoints while lowering inference compute per frame. Deployments should keep the underlying safety filters and audio watermarking in place.

\section{Conclusion}
\label{sec:conclusion}

Accelerating frozen hierarchical speech models via shallow depth truncation requires decoupling the autoregressive backbone and waveform decoder and distilling each through consumer-specific nonlinear losses. Both consumers respond along low-rank, largely disjoint sensitivity subspaces and depart from local quadratic surrogates under sequence coupling and vocoder curvature, so isotropic $L_2$ regression and single-space transfer break down well before the serial depth bottleneck disappears. Across both architectures, Asym-Skip ($\gamma{=}(0,1)$) retains the frozen Ridge anchor for static waveform synthesis while removing only the backbone anchor, eliminating closed-loop runaways and cutting bridge weights by $34\%$ on Qwen3-Omni and $65\%$ on CSM-1B while matching or improving static-graph and fused vLLM-Omni latency. Inside the captured CUDA graph, these decoupled heads transfer zero-shot across bilingual prompts, real multimodal queries, unseen speakers, expressive prosody, and 3-turn conversational speech with near-native automated quality and intelligibility. For this near-native tier, $K{=}4$ on Qwen3-Omni-30B-A3B achieves $1.9\times$ speedups under PyTorch Unified CG and $2.1\times$--$2.8\times$ on fused vLLM-Omni Stage-1 Talker decoding, while $K{=}8$ on Sesame CSM-1B reaches $2.5\times$ under PyTorch Unified CG. Deeper truncation offers a higher-speed tier reaching $4.1\times$ on Qwen3-Omni $K{=}2$ Stage-1 Talker decoding in vLLM-Omni and $3.3\times$ on CSM-1B at $K{=}4$ under PyTorch CG. Narrowing the remaining acoustic gap under extreme truncation ($K{\le}2$) via on-policy calibration and validating these operating points with human blind listening tests remain open next steps.

\section*{Reproducibility and Licenses}
Complete hyperparameters, dataset splits, and evaluation protocols are provided in Appendix~\ref{app:protocols}. Pretrained checkpoints, serving runtimes, and evaluation tools follow their public licenses: Qwen3-Omni-30B-A3B-Instruct, Sesame CSM-1B, and vLLM-Omni under Apache-2.0; Whisper-large-v3-turbo, WavLM-base-plus-sv, and UTMOS22 under MIT; and TorchAudio-SQUIM under BSD-2-Clause. The public research benchmarks \texttt{Seed-TTS-Eval}, \texttt{CASIA2}, \texttt{CMU-MOSI}, \texttt{MELD}, and \texttt{MER2025} are used strictly for local offline evaluation without redistribution.
\FloatBarrier
{\small\setlength{\bibsep}{1.5pt plus 0.3pt}
\bibliographystyle{plainnat}
\bibliography{references}}

\clearpage
\appendix

\section{Complete Proofs of Propositions~1--3}
\label{app:proofs}

\subsection{Exact Categorical Fisher Identity}
For a categorical distribution $p(s) = \mathrm{softmax}(\ell(s))$ over vocabulary $\{1,\dots,V\}$ with target $p^* = p(s^*)$, define $f(s) = \DKL(p^* \| p(s)) = \sum_{v=1}^V p^*_v \log p^*_v - \sum_{v=1}^V p^*_v \log p_v(s)$. Differentiating twice:
\begin{align*}
  \nabla_s^2 f(s)
  &= -\sum_{v=1}^V p^*_v \nabla_s^2 \log p_v(s)
   = -\sum_{v=1}^V p^*_v \!\left(\frac{\nabla_s^2 p_v(s)}{p_v(s)} - \frac{\nabla_s p_v(s)\nabla_s p_v(s)^\top}{p_v(s)^2}\right).
\end{align*}
Evaluating at $s = s^*$ sets $p_v(s^*) = p^*_v$, so the first sum vanishes as $-\nabla_s^2(\sum_v p_v(s))|_{s=s^*} = 0$, leaving
\begin{equation*}
  H_{\mathrm{KL}}(s^*) = \sum_{v=1}^V p^*_v \big(\nabla_s \log p_v(s^*)\big)\big(\nabla_s \log p_v(s^*)\big)^\top = J_{\log p}^\top \Diag(p^*) J_{\log p}.
\end{equation*}
For Rademacher $r \in \{\pm 1\}^V$ ($\E[rr^\top] = I_V$), $g = J_{\log p}^\top(\sqrt{p^*}\odot r)$ satisfies $\E[gg^\top] = H_{\mathrm{KL}}(s^*)$ identically.

\subsection{Proof of Proposition~\ref{prop:mse}}
\begin{proof}
\textbf{(a)} Expand $G = \sum_{i=1}^d \lambda_i u_i u_i^\top$ with $\lambda_1 \ge \dots \ge \lambda_d \ge 0$ and orthonormal $\{u_i\}$. Setting $c_i = u_i^\top e$, we have $\norm{P_r e}_2^2 = \sum_{i=1}^r c_i^2$, $\norm{P_r^\perp e}_2^2 = \sum_{i=r+1}^d c_i^2$, and $e^\top G e = \sum_{i=1}^r \lambda_i c_i^2 + \sum_{i=r+1}^d \lambda_i c_i^2$. Bounding $\lambda_r \le \lambda_i \le \lambda_1$ for $i \le r$ and $0 \le \lambda_i \le \lambda_{r+1}$ for $i > r$, multiplying by $\frac{1}{2}$, and taking expectations gives Eq.~(\ref{eq:prop1_sandwich}). If $f_G$ lowers $\E[\norm{P_r e}_2^2]$ by $\delta > 0$ while raising $\E[\norm{P_r^\perp e}_2^2]$ by $\Delta_\perp \in (\delta, (\lambda_r/\lambda_{r+1})\delta)$, then $\mathcal{R}_2(e_G) > \mathcal{R}_2(e_2)$ yet $\mathcal{R}_G(e_G) < \mathcal{R}_G(e_2)$.

\textbf{(b)} For $J_G(W) = \frac{1}{2}\E[\norm{G^{1/2}(Wx - y)}_2^2] + \frac{\gamma}{2}\norm{W}_F^2$, setting $\nabla_W J_G(W) = G W \Sigma_x - G\Sigma_{yx} + \gamma W = 0$ and rotating into the eigenbases $G = U\Diag(\lambda_i)U^\top$ and $\Sigma_x = V\Diag(\sigma_j)V^\top$ with $\widetilde{W} = U^\top W V$ and $\widetilde{C} = U^\top \Sigma_{yx} V$ yields
\begin{equation*}
  (\lambda_i \sigma_j + \gamma)\,\widetilde{W}_{ij} = \lambda_i \widetilde{C}_{ij}
  \;\implies\;
  \widetilde{W}^*_{G,ij} = \frac{\lambda_i}{\lambda_i \sigma_j + \gamma}\,\widetilde{C}_{ij},
\end{equation*}
which zeros $\ker(G)$ whereas isotropic Ridge ($G{=}I$) applies $\frac{1}{\sigma_j + \gamma}$ uniformly. Under $\mathrm{rank}(W) \le d_b$, substituting $Z = G^{1/2}W\Sigma_x^{1/2}$ yields
\begin{equation*}
  \E\!\left[\norm{G^{1/2}(Wx - y)}_2^2\right]
  = \tr(G\Sigma_y) - \norm{G^{1/2}\Sigma_{yx}\Sigma_x^{-1/2}}_F^2 + \norm{Z - G^{1/2}\Sigma_{yx}\Sigma_x^{-1/2}}_F^2,
\end{equation*}
so by Eckart--Young--Mirsky, $Z^*$ is the rank-$d_b$ truncated SVD of $G^{1/2}\Sigma_{yx}\Sigma_x^{-1/2}$ rather than $\Sigma_{yx}\Sigma_x^{-1/2}$.

\textbf{(c)} For any $x$-measurable $G(x) \succeq 0$, expanding $f(x)-y = (f(x)-\E[y\mid x]) + (\E[y\mid x]-y)$ cancels the cross term by the tower property, confirming $\E[y\mid x]$ minimizes quadratic risk when unconstrained. Under non-quadratic two-argument losses $\mathcal{L}(\hat{y}, y)$ (e.g., log-spectral or softmax curvature), the first-order stationarity condition $\E[\nabla_{\hat{y}}\mathcal{L}(\hat{y}, y)\mid x] = 0$ generally yields a Bayes-optimal predictor $f^*(x) \neq \E[y\mid x]$, so $\E[\mathcal{L}(\E[y\mid x], y)] > \min_f \E[\mathcal{L}(f(x), y)]$.
\end{proof}

\subsection{Proof of Proposition~\ref{prop:pullback}}
\begin{proof}
\textbf{(a)} With $e_2 = A_{1\to 2}\hat{y}_1 - y_2 = A_{1\to 2}e_1 - \xi_{1\to 2}$, expanding $\frac{1}{2}\E[e_2^\top G_2 e_2]$ and applying $\E[\xi_{1\to 2}e_1^\top] = 0$ gives Eq.~(\ref{eq:prop2_decomp}).

\textbf{(b)} Since $\tilde{G}_{2\to 1} \succeq \tilde{\lambda}_{2,r}\tilde{P}_{2,r}$ and $P_{1,r}^\perp = I - U_{1,r}U_{1,r}^\top \succeq 0$,
\begin{align*}
  \frac{1}{2}\E[e_1^\top \tilde{G}_{2\to 1} e_1]
  &= \frac{\sigma_\perp^2}{2}\,\tr(\tilde{G}_{2\to 1} P_{1,r}^\perp)
   \ge \frac{\sigma_\perp^2}{2}\,\tilde{\lambda}_{2,r}\,\tr\big(\tilde{P}_{2,r}(I - P_{1,r})\big)
   = \frac{\sigma_\perp^2}{2}\,\tilde{\lambda}_{2,r}\,r\,\big(1 - \ov_r(U_{1,r}, \tilde{U}_{2,r})\big).
\end{align*}

\textbf{(c)} Under orthogonal changes $y'_m = Q_m y_m$ ($Q_m^\top Q_m = I_{d_m}$), $B'_m = Q_m B_m$ and $G'_m = Q_m G_m Q_m^\top$, hence $(B'_m)^\top G'_m B'_m = B_m^\top Q_m^\top (Q_m G_m Q_m^\top) Q_m B_m = B_m^\top G_m B_m$.
\end{proof}

\subsection{Proof of Proposition~\ref{prop:drift}}
\begin{proof}
\textbf{(a)} Let $\tilde{c}_t := c_{t,0:K}$ denote the retained discrete prefix tokens at frame $t$, and write $d^*_t$ and $\hat{d}_t$ for the distributions over discrete prefix histories $\tilde{c}_{1:t-1}$ induced by the native and closed-loop rollouts, respectively. Under the fixed-kernel approximation in which the closed-loop one-step kernel $\hat{p}_t(\cdot \mid \tilde{c}_{1:t-1}) := p(\cdot \mid \hat{s}^{(\cA)}_{1:t-1}(\tilde{c}_{1:t-1}))$ treats the bridged injection prefix $\hat{s}^{(\cA)}_{1:t-1}$ as a deterministic function of $\tilde{c}_{1:t-1}$, Pinsker's and Jensen's inequalities give
\begin{equation*}
  \E_{\tilde{c}_{1:t-1}\sim d^*_t}\!\big[\mathrm{TV}(p^*_t, \hat{p}_t)\big]
  \le \E_{d^*_t}\!\left[\sqrt{\tfrac{1}{2}\DKL(p^*_t \| \hat{p}_t)}\right]
  \le \sqrt{\tfrac{1}{2}\E_{d^*_t}[\DKL(p^*_t \| \hat{p}_t)]}
  \le \sqrt{\epsilon_{\mathrm{TF}}/2}.
\end{equation*}
With $d^*_1 = \hat{d}_1$, one-step Markov coupling gives
\begin{align*}
  \mathrm{TV}(d^*_{t+1}, \hat{d}_{t+1})
  &\le \mathrm{TV}(d^*_t \otimes p^*_t,\; d^*_t \otimes \hat{p}_t) + \mathrm{TV}(d^*_t \otimes \hat{p}_t,\; \hat{d}_t \otimes \hat{p}_t) \\
  &= \E_{d^*_t}[\mathrm{TV}(p^*_t, \hat{p}_t)] + \mathrm{TV}(d^*_t, \hat{d}_t)
   \le \sqrt{\epsilon_{\mathrm{TF}}/2} + \mathrm{TV}(d^*_t, \hat{d}_t).
\end{align*}
Induction gives $\mathrm{TV}(d^*_t, \hat{d}_t) \le (t{-}1)\sqrt{\epsilon_{\mathrm{TF}}/2}$; summing over $t{=}1,\dots,T$ yields $\frac{T(T-1)}{2}\sqrt{\epsilon_{\mathrm{TF}}/2}$. When the bridge feature vector $x_t$ also consumes closed-loop continuous states $(h_t, z_{t,K})$ that differ from the teacher-forced states on the same discrete prefix $\tilde{c}_{1:t-1}$, an additional one-step discrepancy $\epsilon_{\mathrm{state}} := \max_t \E_{\tilde{c}_{1:t-1}\sim d^*_t}[\mathrm{TV}(\hat{p}^{\mathrm{CL}}_t, \hat{p}^{\mathrm{TF}}_t)]$ enters the triangle inequality, yielding $\sum_{t=1}^T \mathrm{TV}(d^*_t, \hat{d}_t) \le \frac{T(T-1)}{2}(\sqrt{\epsilon_{\mathrm{TF}}/2} + \epsilon_{\mathrm{state}})$. For the linearized recurrence $\delta h_t = A_t \delta h_{t-1} + B_t e^{(\cA)}_{t-1}$ with $\delta h_0{=}0$, unrolling gives
\begin{equation*}
  \delta h_t = \sum_{j=0}^{t-1}\!\left(\prod_{s=j+2}^{t} A_s\right)\! B_{j+1} e^{(\cA)}_j
\end{equation*}
(with the empty product $\prod_{s=t+1}^{t} A_s := I$); applying the triangle inequality and $\norm{A_s}_2 \le \rho$ yields Eq.~(\ref{eq:prop3_lin}).

\textbf{(b)} Let $g_K := \E[s^{(m)}_t \mid \mathcal{F}_{t,K}]$. Since $\mathcal{F}_{t,K_1} \subseteq \mathcal{F}_{t,K_2}$, the tower property implies $s^{(m)}_t - g_{K_2}$ is $L^2$-orthogonal to $G(g_{K_2} - g_{K_1})$. Expanding $s^{(m)}_t - g_{K_1} = (s^{(m)}_t - g_{K_2}) + (g_{K_2} - g_{K_1})$ inside $\E[\norm{G^{1/2}(\cdot)}_2^2]$ removes the cross term and yields Eq.~(\ref{eq:prop3_mono}).
\end{proof}

\section{Theoretical Verification and Truncation Diagnostics}
\label{app:diagnostics}
The tables and figure in this appendix support Sections~\ref{sec:problem} and~\ref{sec:theory}. They report companion error-subspace decompositions at moderate depths (Table~\ref{tab:app_prop_verify}; aggressive depths appear in Table~\ref{tab:prop_verify} in Section~\ref{sec:theory_verify}), nested across-$K$ monotonicity (Table~\ref{tab:app_across_k}), paired open- vs.\ closed-loop truncation collapse (Table~\ref{tab:app_open_vs_closed}), and open-loop acoustic diagnostics (Table~\ref{tab:app_open_loop_diag}).

\paragraph{Training-free dynamic depth gating diagnostics.}
For the dynamic per-frame depth gating probe on Qwen3-Omni (Section~\ref{sec:problem}), we decode 20 bilingual utterances (10 EN, 10 ZH; $1{,}950$ frames) and evaluate local frame-level multi-resolution STFT log-magnitude $L_1$ distortion $D(t, K)$ across $K \in \{0, 1, 2, 3, 4, 6, 8, 12\}$ using batched local Code2Wav windows ($12$ left and $3$ right context frames, uniform table-mean fill). For three distortion tolerances $\tau \in \{0.567, 0.612, 0.665\}$ calibrated at the 35th, 55th, and 75th percentiles of $D(t, 4)$, the oracle depth $K^*(t; \tau) = \min\{K \in \{0,1,2,3,4,6,8,12,15\} : D(t, K) \le \tau\}$ averages $6.16$, $4.78$, and $3.61$ steps, respectively. We evaluate 12 online causal proxies against $K^*(t; \tau)$ and $D(t, 2)$: nine zero-extra-step features ($H(\mathrm{cb}_0)$, $1 - p_{\max}(\mathrm{cb}_0)$, negative top-2 margin $-(p_1 - p_2)$, hidden-state velocity $\|h_t - h_{t-1}\|_2$, $\|h_t\|_2$, coarse embedding jump $1 - \cos(e_{0,t}, e_{0,t-1})$, $\|e_{0,t}\|_2$, repeat indicator $\mathbb{I}[c_{t,0} = c_{t-1,0}]$, and text-region indicator), two post-step-1 features ($H(\mathrm{cb}_1)$, $\|e_{1,t}\|_2$), and one post-step-2 feature ($H(\mathrm{cb}_2)$), alongside non-causal reference frame RMS energy as an acoustic upper bound ($\rho{=}0.378$ with $K^*$ at $\tau{=}0.567$ and $\rho{=}0.535$ with $D_{K=2}$). All zero-step proxies correlate weakly with $K^*$ (e.g., $H(\mathrm{cb}_0)$ achieves Spearman $\rho{=}0.051$--$0.063$ across the three tolerances and $\rho{=}0.073$ with $D_{K=2}$; $\|e_{0,t}\|_2$ reaches $0.119$--$0.148$); $H(\mathrm{cb}_1)$ reaches $0.276$ at $\tau{=}0.567$ (up to $0.363$ at $\tau{=}0.665$ and $0.402$ on $D_{K=2}$), and 5-fold cross-utterance Ridge regression over all 12 causal features reaches at most $\rho{=}0.303$.

\begin{table}[htbp]
\centering
\caption{Companion held-out error-subspace decomposition at moderate depths (Qwen3-Omni $K{=}4$, $n_{\mathrm{utt}}{=}12$; CSM-1B $K{=}8$, $n_{\mathrm{utt}}{=}16$; column definitions follow Table~\ref{tab:prop_verify} and Section~\ref{sec:theory}).}
\label{tab:app_prop_verify}
\footnotesize
\setlength{\tabcolsep}{4pt}
\begin{tabular}{lrrrrrr}
\toprule
Method & $\|e\|_2^2$ (L2) & $\|P_{\mathrm{row},32} e\|_2^2$ & $\frac{1}{2}\mathrm{Pooled}\,G$ & $\frac{1}{2}\mathrm{Local}\,G_t$ & $\frac{1}{2}\mathrm{Seq}\,G$ & Exact KL / STFT $\downarrow$ \\
\midrule
\multicolumn{7}{l}{\textbf{Qwen3-Omni (K4) --- Talker Consumer} (exact Fisher $\sqrt{p}r$; Exact = cb$_0$ KL $\downarrow$)} \\
Mean-Emb & 2.60 & 0.20 (7.6\%) & 0.165 & 0.126 & 0.136 & 0.3612 \\
Dual-Ridge / FrozenSkip MLP ($L_2$) & 1.28 & 0.08 (6.6\%) & 0.075 & 0.082 & 0.102 & 0.1064 \\
Cross-space C2W$\to$Talker & 1.95 & 0.10 (5.1\%) & 0.089 & 0.076 & 0.088 & 0.1133 \\
\textbf{\method{} (ours)} & 1.33 & 0.09 (6.7\%) & 0.080 & 0.078 & 0.090 & \textbf{0.0988} \\
\midrule
\multicolumn{7}{l}{\textbf{Qwen3-Omni (K4) --- Code2Wav Consumer} (MR-STFT Gram; Exact = MR-STFT $\downarrow$; Prop.\ 1c regime)} \\
Mean-Emb & 10243.1 & 431.1 (4.2\%) & 73429 & 77606 & 96706 & 1.1259 \\
Dual-Ridge / FrozenSkip MLP ($L_2$) & 8754.0 & 265.9 (3.0\%) & 46470 & 71391 & 48534 & 0.8514 \\
Cross-space Talker$\to$C2W & 8687.6 & 249.4 (2.9\%) & 43877 & 84878 & 57565 & 0.8004 \\
\textbf{\method{} (Base MR-STFT)} & 11068.4 & 279.7 (2.5\%) & 48970 & 61658 & 48546 & \textbf{0.8008} \\
\textbf{\method{} (+Perceptual)} & 10313.4 & 277.2 (2.7\%) & 48988 & 68935 & 47504 & \textbf{0.7991} \\
\midrule
\multicolumn{7}{l}{\textbf{Sesame CSM-1B (K8) --- Backbone Consumer} (exact Fisher $\sqrt{p}r$; Exact = cb$_0$ KL $\downarrow$)} \\
Mean-Emb & 463.55 & 4.77 (1.0\%) & 0.138 & 0.115 & 0.132 & 0.5084 \\
Dual-Ridge ($L_2$) & 452.61 & 4.03 (0.9\%) & 0.117 & 0.098 & 0.119 & 0.3849 \\
FrozenSkip MLP ($L_2$) & 462.02 & 3.65 (0.8\%) & 0.106 & 0.091 & 0.110 & 0.2557 \\
Cross-space Mimi$\to$BB & 459.62 & 3.81 (0.8\%) & 0.110 & 0.089 & 0.117 & 0.3302 \\
\textbf{\method{} (ours)} & 470.54 & 4.49 (0.9\%) & 0.141 & 0.098 & 0.102 & \textbf{0.1239} \\
\midrule
\multicolumn{7}{l}{\textbf{Sesame CSM-1B (K8) --- Mimi Consumer} (MR-STFT Gram; Exact = MR-STFT $\downarrow$)} \\
Mean-Emb & 598.2 & 98.3 (16.4\%) & 353245 & 83224 & 261820 & 0.9415 \\
Dual-Ridge ($L_2$) & 413.5 & 70.0 (16.9\%) & 274395 & 40268 & 147597 & 0.8232 \\
FrozenSkip MLP ($L_2$) & 418.2 & 69.8 (16.7\%) & 266592 & 54820 & 145356 & 0.8103 \\
Cross-space BB$\to$Mimi & 615.0 & 103.1 (16.8\%) & 366993 & 102442 & 261780 & 1.0699 \\
\textbf{\method{} (ours)} & 594.6 & 72.1 (12.1\%) & 279444 & 36298 & 112565 & \textbf{0.7770} \\
\bottomrule
\end{tabular}
\end{table}

\begin{table}[htbp]
\centering
\caption{Nested conditional residual variance and exact consumer loss across RVQ depth $K$ (held-out Ridge $R^2$ in parentheses; Proposition~\ref{prop:drift}b), evaluated on the strictly nested reduced feature set $X_{t,\le K}=[h_t, s^{(\cA)}_{t,\le K}, s^{(\cW)}_{t,\le K}]$ without $(z_{t,K}, E^{(\cA)}_K[c_{t,K}])$.}
\label{tab:app_across_k}
\small
\setlength{\tabcolsep}{4.5pt}
\begin{tabular}{lrrrrrr}
\toprule
 & \multicolumn{3}{c}{Autoregressive Backbone Consumer} & \multicolumn{3}{c}{Waveform Decoder Consumer} \\
\cmidrule(lr){2-4}\cmidrule(lr){5-7}
Depth $K$ & Raw $\|Y\|_2^2$ & Resid.\ ($R^2$) & Exact KL $\downarrow$ & Raw $\|Y\|_2^2$ & Resid.\ ($R^2$) & Exact STFT $\downarrow$ \\
\midrule
\multicolumn{7}{l}{\textbf{Qwen3-Omni-30B-A3B} ($Q{=}16$, strictly nested $X_{t,\le K}=[h_t, s^{(\cA)}_{t,\le K}, s^{(\cW)}_{t,\le K}]$)} \\
$K=0$ & 5.14 & 2.90 (0.436) & 0.5964 & 16680.7 & 13533.6 (0.189) & 1.5742 \\
$K=1$ & 4.28 & 2.50 (0.416) & 0.3932 & 14183.5 & 12295.5 (0.133) & 1.3420 \\
$K=2$ & 3.59 & 2.15 (0.401) & 0.3146 & 12639.6 & 11154.6 (0.117) & 1.2113 \\
$K=4$ & 2.60 & 1.69 (0.347) & 0.2020 & 10243.1 & 9262.4 (0.096) & 0.9812 \\
$K=6$ & 1.85 & 1.31 (0.292) & 0.1243 & 8195.7 & 7530.1 (0.081) & 0.8293 \\
$K=8$ & 1.26 & 0.97 (0.230) & 0.0777 & 6300.9 & 5890.9 (0.065) & 0.7131 \\
$K=12$ & 0.42 & 0.38 (0.101) & 0.0237 & 2668.0 & 2539.0 (0.048) & 0.5062 \\
\midrule
\multicolumn{7}{l}{\textbf{Sesame CSM-1B} ($Q{=}32$, strictly nested $X_{t,\le K}=[h_t, s^{(\cA)}_{t,\le K}, s^{(\cW)}_{t,\le K}]$)} \\
$K=0$ & 694.1 & 676.2 (0.026) & 6.9444 & 3749.0 & 1937.6 (0.483) & 1.9036 \\
$K=1$ & 658.1 & 640.2 (0.027) & 5.0497 & 1974.1 & 1632.9 (0.173) & 1.7065 \\
$K=2$ & 624.8 & 609.4 (0.025) & 3.8837 & 1475.5 & 1287.7 (0.127) & 1.4690 \\
$K=4$ & 566.3 & 554.4 (0.021) & 2.2830 & 1016.0 & 929.7 (0.085) & 1.2040 \\
$K=8$ & 463.5 & 456.3 (0.016) & 0.4793 & 598.2 & 574.4 (0.040) & 0.9345 \\
$K=16$ & 287.4 & 284.8 (0.009) & 0.0568 & 244.6 & 242.1 (0.010) & 0.6288 \\
$K=24$ & 128.9 & 128.6 (0.003) & 0.0146 & 81.8 & 81.7 (0.001) & 0.4076 \\
\bottomrule
\end{tabular}
\end{table}

\begin{table}[htbp]
\centering
\caption{Paired open-loop teacher-forced vs.\ closed-loop autoregressive truncation on frozen Qwen3-Omni ($N{=}30$: 15 EN + 15 ZH, uniform table-mean fill $\mu_{\mathrm{tab}}$, unpenalized greedy decoding $\mathrm{rep}{=}1.0$; native UTMOS 4.302, ERR 1.52\%).}
\label{tab:app_open_vs_closed}
\footnotesize
\setlength{\tabcolsep}{4pt}
\begin{tabular}{lccccccc}
\toprule
 & \multicolumn{3}{c}{Open-Loop Teacher-Forced ($N{=}30$)} & \multicolumn{4}{c}{Closed-Loop Autoregressive ($N{=}30$)} \\
\cmidrule(lr){2-4}\cmidrule(lr){5-8}
Depth $K$ & UTMOS $\uparrow$ & SIM-O $\uparrow$ & AVG ERR (\%) $\downarrow$ & UTMOS $\uparrow$ & SIM-O $\uparrow$ & AVG ERR (\%) $\downarrow$ & Len.\ R / EOS (\%) \\
\midrule
$K=1$ & 1.242 & 0.7735 & 35.34 & 1.424 & 0.4061 & 91.20 & 4.01 / 0 \\
$K=2$ & 1.819 & 0.8326 & 12.16 & 1.359 & 0.6033 & 60.00 & 2.76 / 37 \\
$K=4$ & 3.190 & 0.9445 & 3.52 & 2.286 & 0.7930 & 25.71 & 2.47 / 50 \\
$K=6$ & 4.038 & 0.9786 & 2.73 & 3.760 & 0.9119 & 11.12 & 1.62 / 80 \\
$K=8$ & 4.211 & 0.9899 & 2.58 & 4.133 & 0.9577 & 6.87 & 1.23 / 90 \\
\bottomrule
\end{tabular}
\end{table}

\begin{table}[htbp]
\centering
\caption{Open-loop acoustic resynthesis diagnostics on Qwen3-Omni ($N{=}60$ held-out, identical ground-truth prefixes): log-spectral distance (LSD) and residual norm ratio. Under open-loop teacher forcing, single-space C2W linear regression, Dual-Ridge, and FrozenSkip MLP ($L_2$) yield identical waveform-head predictions and are grouped together.}
\label{tab:app_open_loop_diag}
\small
\setlength{\tabcolsep}{4.5pt}
\begin{tabular}{llccccc}
\toprule
Depth & Method & UTMOS $\uparrow$ & SIM-O $\uparrow$ & AVG ERR (\%) $\downarrow$ & LSD $\downarrow$ & Norm Ratio \\
\midrule
$K=4$ & Mean-Emb & 2.867 & 0.9236 & 4.00 & 0.758 & 0.00 \\
$K=4$ & RMS-Matched & 3.244 & 0.9431 & 5.20 & 0.920 & 0.46 \\
$K=4$ & Norm-Matched (GIR-inspired) & 3.904 & 0.9854 & 2.65 & 0.667 & 0.96 \\
$K=4$ & Ridge / C2W-$L_2$ (shared anchor) & 4.052 & 0.9878 & 2.36 & 0.607 & 0.33 \\
$K=4$ & \textbf{\method{}} & \textbf{4.216} & \textbf{0.9920} & \textbf{2.27} & \textbf{0.587} & 0.55 \\
\midrule
$K=2$ & Mean-Emb & 1.623 & 0.7410 & 14.46 & 0.963 & 0.00 \\
$K=2$ & RMS-Matched & 2.225 & 0.8072 & 12.78 & 1.137 & 0.56 \\
$K=2$ & Norm-Matched (GIR-inspired) & 3.016 & 0.9763 & 3.20 & 0.749 & 0.95 \\
$K=2$ & Ridge / C2W-$L_2$ (shared anchor) & 3.006 & 0.9762 & 2.99 & 0.699 & 0.34 \\
$K=2$ & \textbf{\method{}} & \textbf{3.761} & \textbf{0.9876} & \textbf{2.75} & \textbf{0.657} & 0.68 \\
\midrule
$K=1$ & Mean-Emb & 1.243 & 0.6549 & 43.32 & 1.099 & 0.00 \\
$K=1$ & RMS-Matched & 1.528 & 0.6822 & 89.38 & 1.346 & 0.63 \\
$K=1$ & Norm-Matched (GIR-inspired) & 2.420 & 0.9643 & 4.88 & 0.839 & 0.95 \\
$K=1$ & Ridge / C2W-$L_2$ (shared anchor) & 2.103 & 0.9508 & 3.88 & 0.798 & 0.33 \\
$K=1$ & \textbf{\method{}} & \textbf{3.047} & \textbf{0.9773} & \textbf{3.27} & \textbf{0.726} & 0.74 \\
\bottomrule
\end{tabular}
\end{table}

\begin{figure}[htbp]
  \centering
  \includegraphics[width=\textwidth]{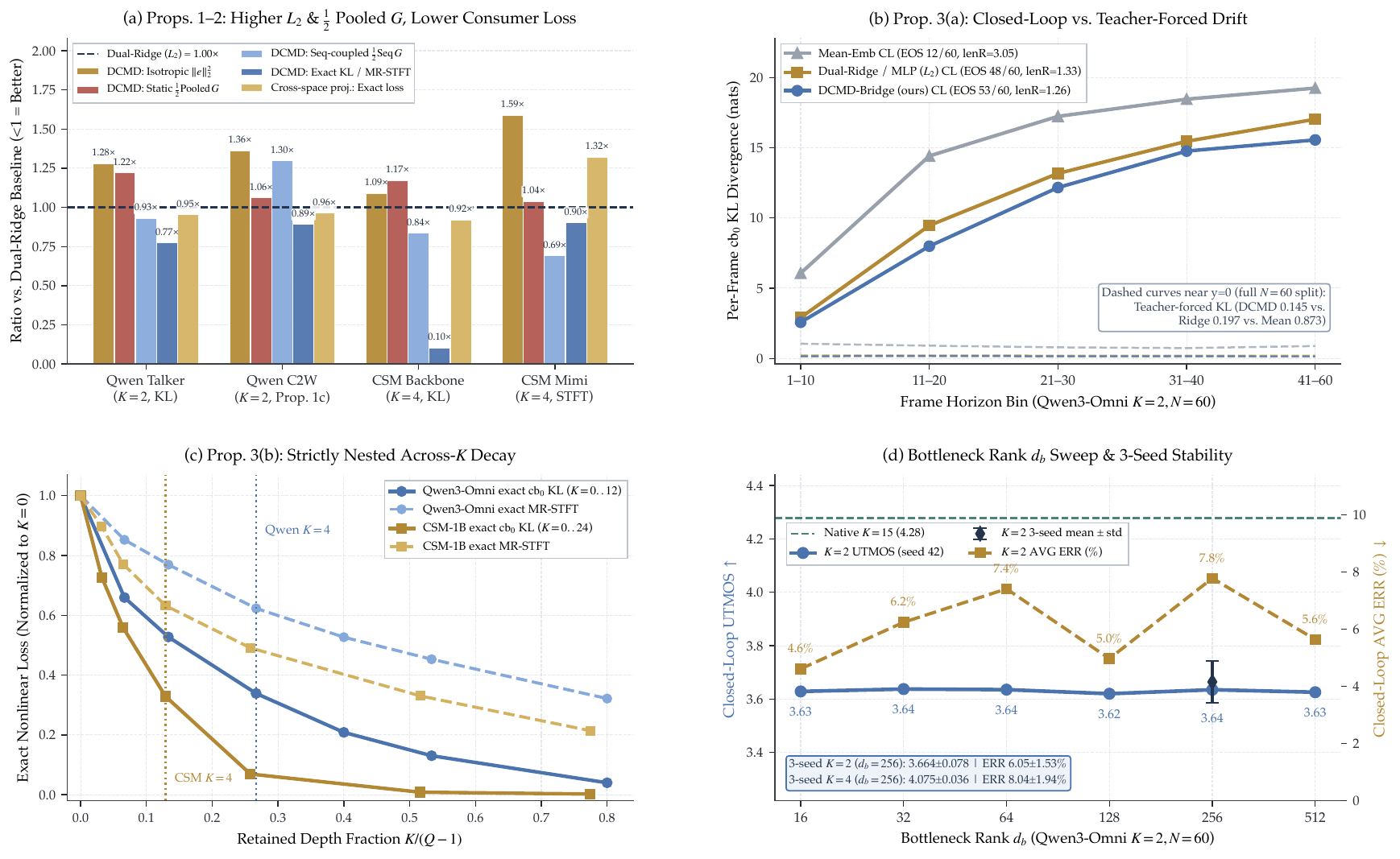}
  \caption{Empirical verification of Propositions~1--3 and bottleneck rank sensitivity. (a)~Isotropic $L_2^2$, static $\frac{1}{2}\mathrm{Pooled}\,G$, sequence-coupled $\frac{1}{2}\mathrm{Seq}\,G$, and exact nonlinear consumer loss normalized to the $L_2$ baseline (Table~\ref{tab:prop_verify}). (b)~Closed-loop vs.\ teacher-forced per-frame KL drift on Qwen3-Omni evaluated on the full $N{=}60$ held-out split, where mean TF KL is $0.145/0.197/0.873$ compared with $0.1504/0.1942/0.8143$ on the $n_{\mathrm{utt}}{=}12$ Jacobian-probe subset in Table~\ref{tab:prop_verify}. (c)~Monotonic across-$K$ loss decay on both architectures using strictly nested reduced features (Table~\ref{tab:app_across_k}). (d)~Bottleneck width sweep across $d_b \in \{16,\dots,512\}$ and 3-seed calibration stability on Qwen3-Omni.}
  \label{fig:theory_rank}
\end{figure}

\FloatBarrier
\section{Extended Baselines, Scaling, Breakdowns, and Negative Results}
\label{app:negatives}
The tables below support Section~\ref{sec:results}. Table~\ref{tab:qwen_baselines_loso} covers single-space codec-residual baselines inspired by published resynthesis methods, zero-shot cross-gender LOSO, and full bilingual $K{=}0$. Table~\ref{tab:csm_scaling} gives CSM-1B greedy calibration-scale and rank ablations, Table~\ref{tab:rank_seed} the Qwen3-Omni rank sweep and 3-seed robustness, and Table~\ref{tab:app_qwen_breakdown} per-speaker and duration breakdowns on $N{=}210$.

\paragraph{Secondary $N{=}60$ greedy checkpoints.}
Table~\ref{tab:qwen_baselines_loso} is fully unified on stateless $k{=}1$ checkpoints across its $N{=}60$ greedy single-space controls, $N{=}210$ official single-space controls, official cross-gender LOSO, and official $K{=}0$ panels (under unpenalized $N{=}60$ greedy decoding at $\mathrm{rep}{=}1.0$, where occasional repetition loops raise ERR variance, stateless $k{=}1$ Sym-Skip scores $4.138$ UTMOS / $7.06\%$ ERR and Asym-Skip scores $4.195$ UTMOS / $5.01\%$ ERR for $K{=}4$). Table~\ref{tab:ablation_2x2_acoustic} likewise uses the default stateless $k{=}1$ $d_b{=}(256,512)$ SiLU/learnable-$\alpha$ checkpoint ($4.138$ UTMOS, $7.06\%$ ERR, $\mathrm{Len.\,R}{=}1.19{\pm}0.72$ on $N{=}60$ greedy; $4.195$ UTMOS, $3.80\%$ ERR, $100.0\%$ EOS on $N{=}210$ official decoding in Table~\ref{tab:qwen_main}); only its sub-sampled $N_{\mathrm{cal}} \le 120$ sample-efficiency curve ($k{=}3$ CausalConv1d, $d_b{=}256$, Base MR-STFT) and the independent 3-seed $d_b$ rank sweep in Table~\ref{tab:rank_seed} ($k{=}1$, $d_b{=}256$, GELU/fixed-$\alpha$, Base MR-STFT; $4.075$ UTMOS, $8.04\%$ ERR, $\mathrm{Len.\,R}{=}1.18$--$1.28$) retain earlier training recipes.

\paragraph{Ablation endpoints and sample-efficiency details (Table~\ref{tab:ablation_2x2_acoustic}).}
In the $K{=}2$ calibration-scale sweep, Dual-Ridge reaches SIM-O $0.8316 / 0.8849 / 0.9358$ and AVG ERR $20.18\% / 17.24\% / 7.73\%$ at $N_{\mathrm{cal}}{=}30/60/120$. Its non-monotonic UTMOS dip from $2.57$ at $N_{\mathrm{cal}}{=}120$ to $2.33$ at $N_{\mathrm{cal}}{=}180$ stems from isolated validation-MSE ridge selection, where $\lambda_c$ drops to $10^4$ for $N_{\mathrm{cal}}{=}120$ compared with $3{\times}10^4$ for $N_{\mathrm{cal}}{=}30/60$ and in the full $N_{\mathrm{cal}}{=}180$ $K{=}2$ anchor, together with unpenalized greedy variance on $N{=}60$. Sub-sampled \method{} runs over $N_{\mathrm{cal}}\in\{30,60,120\}$ use the $k{=}3$ CausalConv1d head, which matches stateless $k{=}1$ closely at $N_{\mathrm{cal}}{=}180$ ($3.666$ vs.\ $3.675$ UTMOS). In the acoustic-recipe panel, the Base MR-STFT endpoints omitted from the compact arrow rows are $0.9506$ SIM-O, $7.99\%$ AVG ERR, and $1.338$ HF Ratio at $K{=}1$, and $0.9640$, $7.14\%$, and $1.125$ at $K{=}4$.

\begin{table}[htbp]
\centering
\caption{Unified stateless $k{=}1$ single-space baselines, official-decoding controls ($N{=}210$), cross-gender zero-shot LOSO ($N{=}20$), and extreme $K{=}0$ depth removal ($N{=}60$) on Qwen3-Omni-30B-A3B (seed 42). All \method{} entries use the unified stateless $k{=}1$ architecture ($d_b{=}(256,512)$) with TorchAudio-SQUIM WB-PESQ. Best non-native per group in bold.}
\label{tab:qwen_baselines_loso}
\scriptsize
\setlength{\tabcolsep}{4.0pt}
\renewcommand{\arraystretch}{0.91}
\begin{tabular}{lccccc}
\toprule
Method & UTMOS $\uparrow$ & SIM-O $\uparrow$ & AVG ERR (\%) $\downarrow$ & EOS (\%) & WB-PESQ $\uparrow$ \\
\midrule
\multicolumn{6}{l}{\textbf{(a) Single-Space \& Euclidean Baselines} ($N{=}60$ greedy, unified stateless $k{=}1$)} \\
Native $K{=}15$ ($N{=}60$ greedy) & 4.278 & 1.0000 & 2.51 & -- & 3.994 \\
\cmidrule(lr){1-6}
$K{=}4$ Mean-Emb & 2.040 & 0.7451 & 33.56 & 41.7 & 2.366 \\
$K{=}4$ RMS-Matched & 2.146 & 0.7176 & 119.00 & 46.7 & 2.479 \\
$K{=}4$ Norm-Matched (GIR-inspired) & 2.394 & 0.8301 & 30.13 & 41.7 & 2.631 \\
$K{=}4$ Single-space C2W ($L_2$, Liu-inspired) & 2.605 & 0.8125 & 40.30 & 41.7 & 2.575 \\
$K{=}4$ FrozenSkip MLP ($L_2$) & 3.933 & 0.9558 & 7.36 & 90.0 & 3.656 \\
$K{=}4$ Std-NoSkip MLP ($L_2$) & 4.026 & 0.9670 & \textbf{4.52} & 91.7 & 3.692 \\
$K{=}4$ Sym-Skip \method{} ($k{=}1$) & 4.138 & 0.9650 & 7.06 & 90.0 & \textbf{3.835} \\
\textbf{$K{=}4$ Asym-Skip \method{} ($k{=}1$)} & \textbf{4.195} & \textbf{0.9719} & 5.01 & \textbf{93.3} & 3.817 \\
\cmidrule(lr){1-6}
$K{=}2$ Mean-Emb & 1.384 & 0.5478 & 90.67 & 20.0 & 1.488 \\
$K{=}2$ RMS-Matched & 1.560 & 0.5214 & 88.54 & 1.7 & 1.644 \\
$K{=}2$ Norm-Matched (GIR-inspired) & 1.440 & 0.6854 & 62.37 & 20.0 & 1.744 \\
$K{=}2$ Single-space C2W ($L_2$, Liu-inspired) & 1.489 & 0.6638 & 72.78 & 20.0 & 1.655 \\
$K{=}2$ FrozenSkip MLP ($L_2$) & 2.325 & 0.9190 & 10.66 & 85.0 & 2.014 \\
$K{=}2$ Std-NoSkip MLP ($L_2$) & 2.762 & 0.9503 & 6.87 & 85.0 & 2.434 \\
$K{=}2$ Sym-Skip \method{} ($k{=}1$) & 3.692 & \textbf{0.9688} & \textbf{5.56} & 88.3 & 3.210 \\
\textbf{$K{=}2$ Asym-Skip \method{} ($k{=}1$)} & \textbf{3.721} & 0.9635 & 5.70 & \textbf{93.3} & \textbf{3.345} \\
\midrule
\multicolumn{6}{l}{\textbf{(b) Official-Decoding Single-Space Controls} ($N{=}210$, seed 42; cf.\ Sym-Skip / Asym-Skip in Tables~\ref{tab:qwen_main} and \ref{tab:noskip_asymmetric})} \\
$K{=}4$ RMS-Matched & 1.944 & 0.7908 & 54.05 & 96.7 & 1.985 \\
$K{=}4$ Norm-Matched (GIR-inspired) & 2.588 & 0.9029 & 12.17 & 95.7 & 2.607 \\
$K{=}4$ Single-space C2W ($L_2$, Liu-inspired) & 2.821 & 0.8938 & 6.95 & 95.7 & 2.633 \\
$K{=}2$ RMS-Matched & 1.365 & 0.6000 & 170.21 & 83.3 & 1.287 \\
$K{=}2$ Norm-Matched (GIR-inspired) & 1.309 & 0.7583 & 100.32 & 76.2 & 1.356 \\
$K{=}2$ Single-space C2W ($L_2$, Liu-inspired) & 1.328 & 0.7529 & 56.10 & 76.2 & 1.315 \\
\midrule
\multicolumn{6}{l}{\textbf{(c) Cross-Gender Zero-Shot LOSO} (\texttt{ethan}+\texttt{aiden} $\to$ \texttt{chelsie}, $N{=}20$, official decoding, unified stateless $k{=}1$)} \\
$K{=}4$ Dual-Ridge ($L_2$) & 3.731 & 0.9363 & 1.38 & 100.0 & 3.467 \\
$K{=}4$ FrozenSkip MLP ($L_2$) & 3.731 & 0.9363 & 1.65 & 100.0 & 3.467 \\
$K{=}4$ Sym-Skip \method{} ($k{=}1$) & 3.923 & \textbf{0.9570} & \textbf{1.11} & 100.0 & 3.594 \\
\textbf{$K{=}4$ Asym-Skip \method{} ($k{=}1$)} & \textbf{4.038} & 0.9461 & 1.96 & 100.0 & \textbf{3.702} \\
\cmidrule(lr){1-6}
$K{=}2$ Dual-Ridge ($L_2$) & 2.070 & 0.8929 & 1.20 & 100.0 & 1.741 \\
$K{=}2$ FrozenSkip MLP ($L_2$) & 2.070 & 0.8929 & 1.20 & 100.0 & 1.741 \\
$K{=}2$ Sym-Skip \method{} ($k{=}1$) & 3.090 & \textbf{0.9476} & 3.66 & 100.0 & 2.727 \\
\textbf{$K{=}2$ Asym-Skip \method{} ($k{=}1$)} & \textbf{3.238} & 0.9300 & \textbf{1.13} & 100.0 & \textbf{2.966} \\
\midrule
\multicolumn{6}{l}{\textbf{(d) Extreme $K{=}0$ Depth Removal} ($N{=}60$ bilingual, official decoding, unified stateless $k{=}1$)} \\
Native $K{=}15$ ($N{=}60$ official) & 4.260 & 1.0000 & 1.60 & 100.0 & 4.007 \\
$K{=}0$ Dual-Ridge ($L_2$) & 1.249 & 0.8298 & 105.57 & 80.0 & 1.158 \\
$K{=}0$ FrozenSkip MLP ($L_2$) & 1.253 & 0.8303 & 29.59 & 86.7 & 1.188 \\
\textbf{$K{=}0$ Sym-Skip \method{} ($k{=}1$)} & \textbf{2.594} & 0.9564 & 3.14 & 98.3 & 2.170 \\
\textbf{$K{=}0$ Asym-Skip \method{} ($k{=}1$)} & 2.545 & \textbf{0.9641} & \textbf{3.11} & \textbf{100.0} & \textbf{2.181} \\
\bottomrule
\end{tabular}
\end{table}

\begin{table}[htbp]
\centering
\caption{Calibration-scale ($N_{\mathrm{tr}}\in\{74,200,400\}$), bottleneck rank ($d_b\in\{32,64,256\}$), and Mimi loss ablations on Sesame CSM-1B (greedy decoding, $N{=}42$ utterances across 31 unseen \texttt{Seed-TTS-Eval} EN speakers; native UTMOS 4.012, SIM-P 0.9503, WER 1.33\%).}
\label{tab:csm_scaling}
\footnotesize
\setlength{\tabcolsep}{4.2pt}
\begin{tabular}{lccccc}
\toprule
Configuration & UTMOS $\uparrow$ & SIM-P $\uparrow$ & SIM-N $\uparrow$ & EN WER (\%) $\downarrow$ & HF (med) \\
\midrule
\multicolumn{6}{l}{\textit{Depth $K{=}8$ --- Greedy $N{=}42$ utterances (31 disjoint unseen speakers)}} \\
Std-NoSkip MLP ($L_2$, 9-cfg, $N_{\mathrm{tr}}{=}400$) & 2.156 & 0.7877 & 0.7925 & 49.62 & 0.23 \\
Calibration scale: $N_{\mathrm{tr}}{=}74$ ($d_b{=}64$, +Perceptual) & 3.596 & 0.8975 & 0.9143 & 16.23 & 1.29 \\
Calibration scale: $N_{\mathrm{tr}}{=}200$ ($d_b{=}64$, +Perceptual) & 3.661 & 0.9200 & 0.9380 & 11.67 & 1.29 \\
Full scale: $N_{\mathrm{tr}}{=}400$ ($d_b{=}64$, Base MR-STFT) & 3.660 & 0.9263 & 0.9474 & 9.86 & 1.01 \\
Full scale: $N_{\mathrm{tr}}{=}400$ ($d_b{=}32$, +Perceptual) & 3.513 & 0.9153 & 0.9300 & 14.16 & 1.11 \\
\textbf{Full scale: $N_{\mathrm{tr}}{=}400$ ($d_b{=}64$, +Perceptual)} & \textbf{3.664} & 0.9260 & 0.9475 & \textbf{9.86} & 1.07 \\
Full scale: $N_{\mathrm{tr}}{=}400$ ($d_b{=}256$, +Perceptual) & 3.534 & 0.9203 & 0.9345 & 17.46 & 1.16 \\
\midrule
\multicolumn{6}{l}{\textit{Depth $K{=}4$ --- Greedy $N{=}42$ utterances (31 disjoint unseen speakers)}} \\
Std-NoSkip MLP ($L_2$, 9-cfg, $N_{\mathrm{tr}}{=}400$) & 1.548 & 0.6560 & 0.6495 & 75.34 & 0.03 \\
Calibration scale: $N_{\mathrm{tr}}{=}74$ ($d_b{=}64$, +Perceptual) & 2.901 & 0.8547 & 0.8637 & 28.22 & 1.54 \\
Calibration scale: $N_{\mathrm{tr}}{=}200$ ($d_b{=}64$, +Perceptual) & 3.372 & 0.9188 & 0.9289 & 13.79 & 1.75 \\
Full scale: $N_{\mathrm{tr}}{=}400$ ($d_b{=}64$, Base MR-STFT) & 3.483 & 0.9177 & 0.9310 & 12.51 & 1.56 \\
Full scale: $N_{\mathrm{tr}}{=}400$ ($d_b{=}32$, +Perceptual) & 3.292 & 0.9106 & 0.9253 & 11.83 & 1.79 \\
Full scale: $N_{\mathrm{tr}}{=}400$ ($d_b{=}64$, +Perceptual) & 3.489 & 0.9180 & 0.9313 & 12.51 & 1.70 \\
\textbf{Full scale: $N_{\mathrm{tr}}{=}400$ ($d_b{=}256$, +Perceptual)} & \textbf{3.637} & \textbf{0.9385} & \textbf{0.9533} & \textbf{6.87} & 1.57 \\
\bottomrule
\end{tabular}
\end{table}

\begin{table}[htbp]
\centering
\caption{Bottleneck rank $d_b$ sweep ($K{=}2$, seed 42) and 3-seed calibration stability ($d_b{=}256$, 6\,ep Talker / 12\,ep Base MR-STFT C2W, independently re-seeded) for \method{} on Qwen3-Omni ($N{=}60$ greedy, no repetition penalty; native UTMOS 4.278, ERR 2.51\%).}
\label{tab:rank_seed}
\small
\setlength{\tabcolsep}{4.2pt}
\begin{tabular}{lcccccc}
\toprule
Configuration & Trainable / head & Val KL $\downarrow$ & Val STFT $\downarrow$ & UTMOS $\uparrow$ & SIM-O $\uparrow$ & AVG ERR (\%) $\downarrow$ \\
\midrule
\multicolumn{7}{l}{\textit{(a) Bottleneck Rank Sweep ($K{=}2$, seed 42; consumer Jacobian erank: 19.8 C2W / 70.3 Talker)}} \\
\textbf{$d_b = 16$ (compact)} & 0.11M & \textbf{0.1109} & \textbf{0.9159} & 3.629 & 0.9658 & \textbf{4.61} \\
$d_b = 32$ & 0.21M & 0.1130 & 0.9169 & \textbf{3.638} & \textbf{0.9665} & 6.24 \\
$d_b = 64$ & 0.41M & 0.1133 & 0.9186 & 3.636 & 0.9607 & 7.41 \\
$d_b = 128$ & 0.81M & 0.1176 & 0.9203 & 3.620 & 0.9640 & 4.97 \\
$d_b = 256$ (default) & 1.65M & 0.1170 & 0.9237 & 3.635 & 0.9644 & 7.78 \\
$d_b = 512$ & 3.42M & 0.1218 & 0.9243 & 3.626 & 0.9636 & 5.64 \\
\midrule
\multicolumn{7}{l}{\textit{(b) 3-Seed Calibration Robustness ($d_b{=}256$, Base MR-STFT)}} \\
$K{=}2$, seed 42 & 1.65M & 0.1170 & 0.9237 & 3.635 & 0.9644 & 7.78 \\
$K{=}2$, seed 123 & 1.65M & 0.1186 & 0.9223 & 3.606 & 0.9622 & 4.86 \\
$K{=}2$, seed 777 & 1.65M & 0.1161 & 0.9182 & 3.752 & 0.9686 & 5.50 \\
\textbf{$K{=}2$ Mean $\pm$ Std} & 1.65M & -- & -- & \textbf{3.664 $\pm$ 0.078} & \textbf{0.9651 $\pm$ 0.0033} & \textbf{6.05 $\pm$ 1.53} \\
$K{=}4$, seed 42 & 1.65M & 0.0659 & 0.7577 & 4.042 & 0.9581 & 8.70 \\
$K{=}4$, seed 123 & 1.65M & 0.0647 & 0.7592 & 4.069 & 0.9601 & 9.56 \\
$K{=}4$, seed 777 & 1.65M & 0.0674 & 0.7601 & 4.114 & 0.9648 & 5.86 \\
\textbf{$K{=}4$ Mean $\pm$ Std} & 1.65M & -- & -- & \textbf{4.075 $\pm$ 0.036} & \textbf{0.9610 $\pm$ 0.0034} & \textbf{8.04 $\pm$ 1.94} \\
\bottomrule
\end{tabular}
\end{table}

\begin{table}[htbp]
\centering
\caption{Per-speaker ($n{=}70$ each; official built-in preset voices) and per-length-bucket breakdown on the Qwen3-Omni $N{=}210$ official-decoding test set (UTMOS $\uparrow$ / AVG ERR \% $\downarrow$). Full-capacity +Perceptual bridges use $d_b{=}(256,512)$.}
\label{tab:app_qwen_breakdown}
\small
\setlength{\tabcolsep}{5pt}
\begin{tabular}{lccc}
\toprule
Method & \texttt{ethan} ($n{=}70$) & \texttt{aiden} ($n{=}70$) & \texttt{chelsie} ($n{=}70$) \\
\midrule
Native $K{=}15$ & 4.213 / 3.12 & 4.313 / 4.00 & 4.280 / 2.87 \\
Std-NoSkip MLP ($L_2$) $K{=}4$ & 4.101 / 3.43 & 4.132 / 3.87 & 3.824 / 3.64 \\
\textbf{\method{} $K{=}4$ ($d_b{=}(256,512)$)} & 4.190 / 3.69 & 4.252 / 4.17 & 4.143 / 3.54 \\
Std-NoSkip MLP ($L_2$) $K{=}2$ & 2.832 / 4.31 & 2.752 / 3.87 & 2.595 / 4.93 \\
\textbf{\method{} $K{=}2$ ($d_b{=}(256,512), \mu_{\mathrm{emp}}$)} & 3.825 / 2.93 & 3.919 / 3.80 & 3.399 / 4.68 \\
\midrule
 & Short ($n{=}78$) & Medium ($n{=}65$) & Long ($n{=}67$) \\
\midrule
Native $K{=}15$ & 4.232 / 3.39 & 4.278 / 2.76 & 4.302 / 3.82 \\
Std-NoSkip MLP ($L_2$) $K{=}4$ & 3.947 / 3.48 & 4.084 / 3.45 & 4.040 / 4.03 \\
\textbf{\method{} $K{=}4$ ($d_b{=}(256,512)$)} & 4.119 / 3.11 & 4.233 / 3.36 & 4.247 / 5.03 \\
Std-NoSkip MLP ($L_2$) $K{=}2$ & 2.678 / 3.54 & 2.772 / 3.96 & 2.738 / 5.75 \\
\textbf{\method{} $K{=}2$ ($d_b{=}(256,512), \mu_{\mathrm{emp}}$)} & 3.663 / 3.69 & 3.766 / 2.81 & 3.725 / 4.90 \\
\method{} $K{=}1$ ($d_b{=}(256,512)$) & 3.002 / 4.05 & 3.088 / 15.33 & 3.074 / 7.57 \\
\bottomrule
\end{tabular}
\end{table}

\paragraph{Negative results.}
We summarize six negative variants encountered during development:
\begin{itemize}[leftmargin=1.4em,itemsep=1pt,topsep=2pt]
  \item Training-free $\mathrm{cb}_0$ entropy gating fails to predict oracle per-frame depth ($\rho{=}0.051$; Section~\ref{sec:problem}).
  \item Updating the otherwise frozen linear anchor under AdamW degrades small-sample generalization (Section~\ref{sec:method}).
  \item FrozenSkip MLP ($L_2$) and $k{=}3$ causal convolutions collapse to closed-form Ridge, and adding $k{=}3$ temporal context to \method{} gives no gain over stateless $k{=}1$ (Table~\ref{tab:ablation_2x2_acoustic}).
  \item Talker-only LoRA collapses without a separate perceptual waveform bridge (Table~\ref{tab:qwen_lora_noskip}).
  \item Multi-scale STFT Wave-GAN and conditional FiLM noise do not improve over deterministic perceptual distillation on Qwen3-Omni, and Mimi's perceptual upgrade adds negligible gain over Base MR-STFT on CSM-1B.
  \item In the 4-factor +Perceptual decoupling (Table~\ref{tab:ablation_2x2_acoustic}), scaling the Code2Wav head from $d_b{=}256$/12\,ep to $512$/20\,ep yields zero UTMOS gain ($\Delta{=}{-}0.009/{-}0.010$) while raising the median HF ratio from $1.280$ to $1.497$.
\end{itemize}

\FloatBarrier
\section{Experimental Protocols and Compute Budget}
\label{app:protocols}
Table~\ref{tab:app_protocols_verified} summarizes the hyperparameters, loss weights, calibration splits, and evaluation settings. Every calibration run uses a single NVIDIA A800 80GB PCIe GPU in BF16 and completes in $\approx 3.6$--$8$\,min/head on Qwen3-Omni and $\approx 2$--$5$\,min/head on CSM-1B.

\paragraph{Formal distillation loss definitions (Eqs.~\ref{eq:loss_a}--\ref{eq:loss_w}).}
Let $\hat{w}, w \in \R^{L}$ denote the predicted and native $24$\,kHz waveforms truncated to equal length $L$ (zero-padded to $2048$ if shorter in Mel evaluation), and let $S_n(\cdot) = |\mathrm{STFT}_n(\cdot)|$ be the magnitude spectrogram with Hann window size $n$ and hop length $n/4$:
\begin{itemize}[leftmargin=1.4em,itemsep=1pt,topsep=1pt]
  \item \textbf{4-scale MR-STFT ($\mathcal{L}_{\mathrm{stft}}$):} For $n \in \{256, 512, 1024, 2048\}$,
  \begin{equation*}
    \mathcal{L}_{\mathrm{stft}} = \frac{1}{4}\sum_{n} \!\left(\frac{\|S_n(w) - S_n(\hat{w})\|_F}{\|S_n(w)\|_F + 10^{-6}} + \mathrm{mean}|\log\max(S_n(w), 10^{-5}) - \log\max(S_n(\hat{w}), 10^{-5})|\right).
  \end{equation*}
  \item \textbf{4-scale log-Mel ($\mathcal{L}_{\mathrm{mel}}$):} Using area-normalized Slaney-style HTK triangular Mel filterbanks $M_{n,m}$ over $[40, 12{,}000]$\,Hz for $(n, m) \in \{(256, 40), (512, 64), (1024, 80), (2048, 128)\}$, let $\widetilde{S} = M_{n,m} S_n(\cdot)$; $\mathcal{L}_{\mathrm{mel}}$ averages the same spectral convergence plus log-magnitude $L_1$ at $\varepsilon{=}10^{-5}$ over the four scales.
  \item \textbf{High-frequency energy balance ($\mathcal{L}_{\mathrm{hf}}$):} On the $n{=}1024$ power spectrogram $S_{1024}^2$ masked to frequency bins $f \ge 4{,}000$\,Hz, let $E(\cdot)$ denote mean squared magnitude across $f \ge 4$\,kHz bins and frames; then
  $\mathcal{L}_{\mathrm{hf}} = |\log\max(E(\hat{w}), 10^{-8}) - \log\max(E(w), 10^{-8})|$.
  \item \textbf{Feature matching (Code2Wav \& Mimi):} On Code2Wav (\texttt{Qwen3OmniMoeCode2Wav}), $\mathcal{L}_{\mathrm{pre}}$ and $\mathcal{L}_{\mathrm{up}}$ are unweighted $L_1$ distances on the \texttt{pre\_transformer} output and final \texttt{upsample} feature map; $\mathcal{L}_{\mathrm{dec}}$ averages mean-magnitude-normalized $L_1$ over causal ConvNet \texttt{decoder} blocks $\mathcal{I}_{\mathrm{dec}} = \{1, 2, 3, 4\}$:
  \begin{equation*}
    \mathcal{L}_{\mathrm{dec}} = \frac{1}{|\mathcal{I}_{\mathrm{dec}}|}\sum_{i \in \mathcal{I}_{\mathrm{dec}}} \frac{\mathrm{mean}|\hat{F}^{(i)} - F^{(i)}|}{\max(\mathrm{mean}|F^{(i)}|,\; 10^{-3})}.
  \end{equation*}
  On Mimi, $\mathcal{L}_{\mathrm{tr}}$ is unweighted $L_1$ on \texttt{decoder\_transformer} output, and $\mathcal{L}_{\mathrm{fm}}$ applies the same normalized $L_1$ formula over \texttt{decoder\_seanet} layers $\{3, 6, 9, 12\}$.
  \item \textbf{Backbone hidden MSE ($\mathcal{L}_{\mathrm{hid}}$):} On final-layer hidden states $h_{1:T}$,
  \begin{equation*}
    \mathcal{L}_{\mathrm{hid}} = \frac{\mathrm{MSE}(\hat{h}_{1:T}, h^*_{1:T})}{\mathrm{stop\_grad}\big(\mathrm{Var}(h^*_{1:T})\big) + 10^{-6}},
  \end{equation*}
  paired with EOS-weighted next-token KL using $w_T{=}2.0$ on Qwen3-Omni, $w_T{=}2.5$ on CSM-1B, and $w_t{=}1.0$ for $t < T$.
\end{itemize}

\paragraph{ASR transcription and text normalization protocol.}
For ASR evaluation, all 24\,kHz waveforms are resampled to 16\,kHz and transcribed with Whisper-large-v3-turbo in BF16 using greedy decoding with \texttt{do\_sample=False}, \texttt{task="transcribe"}, and explicit language tag \texttt{english} or \texttt{chinese}. English strings undergo Unicode \texttt{NFKC} normalization, lowercasing, regex removal of characters outside \texttt{[a-z0-9' ]}, and whitespace collapsing, after which word error rate is computed with \texttt{jiwer.wer}. Chinese strings undergo \texttt{NFKC} normalization and regex removal of characters outside \texttt{[\textbackslash u4e00-\textbackslash u9fff0-9a-zA-Z]}; character error rate is then computed with \texttt{jiwer.cer}.

\paragraph{Dataset splits and deduplication.}
Calibration and evaluation prompts are deduplicated by SHA-256 transcript hash. Neither the $N{=}210$ bilingual Qwen3-Omni split nor the 12 \texttt{Seed-TTS-Eval} multimodal audio queries overlap the 180 calibration prompts; the secondary $N{=}60$ greedy split is also disjoint from calibration and shares 11 prompt IDs and 39 texts with $N{=}210$. On CSM-1B, the $1{,}088$ English shard rows are partitioned jointly by speaker metadata and SHA-256 transcript hash. The 12 \texttt{CASIA2} photographs come exclusively from the authentic subset of \texttt{CASIA2} across 8 public scene categories.

\paragraph{Software environment and numerical checks.}
Calibration and PyTorch CUDA graph benchmarks use \texttt{PyTorch 2.8.0} with \texttt{cu128}, \texttt{flash-attn 2.8.3}, and \texttt{transformers 5.25.1}. Fused serving runs vLLM-Omni 0.32.0 with \texttt{Triton 3.7.1}, \texttt{FlashAttention-2}, \texttt{TritonExperts} FusedMoE, \texttt{vllm 0.32.0+cu129}, and \texttt{PyTorch 2.13.0+cu129}. On Qwen3-Omni for $K{=}4$, swapping $\mu^{(m)}_{\mathrm{tab}}$ for $\mu^{(m)}_{\mathrm{emp}}$ changes the frozen linear anchor output by at most $2.74{\times}10^{-6}$ on Talker and $1.29{\times}10^{-5}$ on Code2Wav. On the first five native calibration utterances, comparing the unperturbed parallel BF16 teacher-forced forward pass with KV caching disabled against the sequential KV-cache autoregressive trajectory yields $96.84\%$ $\mathrm{cb}_0$ argmax agreement and $100.0\%$ EOS agreement; this check verifies BF16 operator parity rather than closed-loop perturbed state feedback ($\epsilon_{\mathrm{state}}$ in Section~\ref{sec:theory}, beyond the fixed-kernel bound in Proposition~\ref{prop:drift}a).

\paragraph{Latency accounting and benchmark parity.}
In the Table~\ref{tab:qwen_lora_noskip}d Unified CG benchmark, fp32 merging of all 80 Talker $q/k/v/o$ LoRA adapters yields probe error $\le 1.4{\times}10^{-6}$. Compact $d_b{=}16$ \method{} measures $10.697 / 14.268 / 22.768$\,ms at $K{=}4$ and $8.986 / 12.193 / 20.508$\,ms at $K{=}2$ for $B\in\{1,8,32\}$, within $0.14\%$ of full $d_b{=}(256,512)$; merged LoRA-Talker + DCMD-C2W saves $0.042$--$0.065$\,ms ($0.22\%$--$0.53\%$) by omitting the Talker bridge head, and unmerged LoRA adds $+0.72$--$0.99$\,ms ($+4.33\%$--$7.98\%$) from 80 unmerged adapter modules totaling roughly $160$ GEMMs. For direct chunk parity with the 12-frame ($0.96$\,s) streaming Code2Wav chunk (Table~\ref{tab:mm_e2e_timing}), standalone Qwen3-Omni 12-frame TTFP without and with Code2Wav (Table~\ref{tab:systems}) is $295.6 / 303.9$\,ms at $K{=}15$, $167.0 / 175.1$\,ms at $K{=}4$, $143.3 / 151.4$\,ms at $K{=}2$, and $131.6 / 139.6$\,ms at $K{=}1$. End-to-end multimodal RTF and TTFP (Table~\ref{tab:mm_e2e_timing}) use $T_{\mathrm{aud}} = 80 N_f$\,ms with $\mathrm{RTF}_{\mathrm{ser}} = (t_{\mathrm{th,tot}} + t_{\mathrm{ho}} + t_{\mathrm{talk}} + t_{\mathrm{c2w}})/T_{\mathrm{aud}}$, $\mathrm{RTF}_{\mathrm{pipe}} = (\max(t_{\mathrm{th,tot}},\, t_{\mathrm{th,f8}} + t_{\mathrm{ho}} + t_{\mathrm{talk}}) + t_{\mathrm{c2w,12}})/T_{\mathrm{aud}}$, and $\mathrm{TTFP} = t_{\mathrm{th,f8}} + t_{\mathrm{ho}} + t_{\mathrm{talk,12}} (+ t_{\mathrm{c2w,12}})$; Matched-Len.\ RTF evaluates each backend at the native CG $K{=}15$ frame counts $[61, 47, 111, 100, 79, 180]$ (mean $96.3$ over the six timing queries).

\paragraph{Expressive prosody and multi-turn evaluation protocol.}
The expressive and conversational stress tests (Section~\ref{sec:prosody}, Table~\ref{tab:expressive_prosody}) span six prosodic categories (anger/urgency, contrastive emphasis, conversational paralinguistics, joy/exclamation, question/surprise, and sadness/hesitation) with $N{=}60$ bilingual Qwen3-Omni prompts ($10$ per category, zero-shot from neutral text calibration) and $N{=}48$ real 3-turn cross-speaker CSM-1B conversations ($8$ per category, zero-shot from single-turn calibration to 3-turn continuation). Acoustic prosody metrics align each synthesized utterance to its native reference using \texttt{librosa.pyin} frame-level log-$F_0$ (Pearson correlation, semitone RMSE, and dynamic-range ratio \textbf{F0\,stdR}) and $25$\,ms-window, $10$\,ms-hop RMS energy contours (Pearson correlation and \textbf{RMS\,stdR}). Neural emotion fidelity uses \texttt{audeering/wav2vec2-large-robust-12-ft-emotion-msp-dim} to compute cosine similarity over 1024-d pooled embeddings (\textbf{EmoCos}) alongside 3D arousal/dominance/valence MAE and Pearson correlations ($r_A / r_D / r_V$). For the paired same-session Asym-Skip vs.\ Sym-Skip systems benchmark (Section~\ref{sec:systems_mm}), both variants are timed back-to-back on the same A800 GPU across standalone Unified CG and both vLLM-Omni 0.32.0 MRv2 profiles, with bridge parameter counts falling from $15.56\mathrm{M}$ to $10.31\mathrm{M}$ ($-5.25\mathrm{M}$ / $-33.8\%$, $-10.02$\,MiB BF16) on Qwen3-Omni and from $24.42\mathrm{M}$ to $8.67\mathrm{M}$ ($-15.75\mathrm{M}$ / $-64.5\%$, $-60.07$\,MiB FP32) on CSM-1B.

\paragraph{Statistical conventions.}
All pairwise deltas and $95\%$ confidence intervals from $2{,}000$ item-level paired bootstrap resamples are computed on unrounded per-item scores, so reported deltas can differ by $0.001$ from differences between rounded 3-decimal table means. Tables~\ref{tab:bootstrap_cis} and~\ref{tab:bootstrap_cis_batchd} collect all primary and supplement pairwise deltas and $95\%$ confidence intervals.

\begin{table}[htbp]
\centering
\caption{Experimental protocols, hyperparameters, and single-GPU calibration budgets across both architectures.}
\label{tab:app_protocols_verified}
\scriptsize
\setlength{\tabcolsep}{3.5pt}
\begin{tabular}{l p{0.37\textwidth} p{0.36\textwidth}}
\toprule
Component & Qwen3-Omni-30B-A3B & Sesame CSM-1B \\
\midrule
RVQ structure & $Q{=}16$ codebooks (15 serial MTP steps) & $Q{=}32$ Mimi codebooks (31 serial depth steps) \\
Consumer dims $(d_\cA, d_\cW, d_\mathcal{D})$ & $(1024, 1024, 1024)$; $d_{\mathrm{in}}{=}5120$ ($3072$ at $K{=}0$) & $(2048, 512, 1024)$; $d_{\mathrm{in}}{=}7680$ \\
Dataset \& split & \texttt{Seed-TTS-Eval} EN+ZH: $162$ fit $+ 18$ val (3 preset voices, 11{,}588 fr / 15.5\,min) & \texttt{Seed-TTS-Eval} EN (3 shards, 1{,}088 rows): $400$ fit $+ 30$ val (331 spks, 17{,}994 fr / 24.0\,min) \\
Ridge skip $\lambda$ grid & $\{10^1, \dots, 10^6\}$ (val MSE), then frozen ($5.24\mathrm{M}$/h) & $\{10^1, \dots, 10^6\}$ (val MSE), then frozen ($15.73\mathrm{M}$ BB / $3.93\mathrm{M}$ Mimi) \\
Backbone head opt. & AdamW, $\mathrm{lr}{=}3{\times}10^{-4}$, $\mathrm{wd}{=}5{\times}10^{-2}$, 6 ep, accum 4, drop $0.15$ & AdamW, $\mathrm{lr}{=}6{\times}10^{-4}$, $\mathrm{wd}{=}2{\times}10^{-2}$, 10 ep, accum 8, drop $0.10$ \\
Backbone loss weights & $\mathcal{L}_{\mathrm{KL}}\,(2.0{\times}\text{EOS}) + 0.25\,\mathcal{L}_{\mathrm{hid}} + 0.02\,\mathcal{L}_{\mathrm{trust}}$ & $\mathcal{L}_{\mathrm{KL}}\,(2.5{\times}\text{EOS}) + 0.25\,\mathcal{L}_{\mathrm{hid}} + 0.03\,\mathcal{L}_{\mathrm{trust}}$ \\
Waveform head opt. & AdamW, $\mathrm{wd}{=}10^{-2}$, accum 4, drop $0.05$; Base: 12 ep ($8{\times}10^{-4}$); +Perc.: 20 ep ($6{\times}10^{-4}$), crops $\le 96$ fr & AdamW, $\mathrm{lr}{=}7{\times}10^{-4}$, $\mathrm{wd}{=}10^{-2}$, 12 ep, accum 8, drop $0.05$ \\
Perceptual loss (+Perc.) & $1.0\,\mathcal{L}_{\mathrm{mel}} + 0.5\,\mathcal{L}_{\mathrm{stft}} + 0.35\,\mathcal{L}_{\mathrm{pre}} + 0.20\,\mathcal{L}_{\mathrm{up}} + 0.45\,\mathcal{L}_{\mathrm{dec}} + 0.15\,\mathcal{L}_{\mathrm{hf}}$ & $1.0\,\mathcal{L}_{\mathrm{mel}} + 0.5\,\mathcal{L}_{\mathrm{stft}} + 0.35\,\mathcal{L}_{\mathrm{tr}} + 0.45\,\mathcal{L}_{\mathrm{fm}} + 0.15\,\mathcal{L}_{\mathrm{hf}}$ \\
Base MR-STFT loss & $1.0\,\mathcal{L}_{\mathrm{stft}} + 0.5\,\mathcal{L}_{\mathrm{pre}} + 0.25\,\mathcal{L}_{\mathrm{up}}$ & $1.0\,\mathcal{L}_{\mathrm{stft}} + 0.35\,\mathcal{L}_{\mathrm{tr}}$ \\
Bottleneck rank $d_b$ & Compact $16$ ($0.11\mathrm{M}$/h); full $(256,512)$ ($1.65\mathrm{M}$ T / $3.42\mathrm{M}$ C2W) & $32/64/256$ ($0.33/0.64/2.57\mathrm{M}$ BB; $0.28/0.54/2.18\mathrm{M}$ Mimi) \\
Jacobian probe estimation & Hutchinson Rademacher, $M{=}12$ probes, $n_{\mathrm{utt}}{=}12$ & Hutchinson Rademacher, $M{=}12$ probes, $n_{\mathrm{utt}}{=}16$ \\
LoRA-Talker baseline & $r{=}8, \alpha{=}16$, 20L $q/k/v/o$ ($1.39\mathrm{M}$), 6 ep, $\mathrm{lr}\in\{1,3\}{\times}10^{-4}$, $\mathrm{wd}{=}10^{-2}$, accum 4, $\mathcal{L}_{\mathrm{KL}}+0.25\mathcal{L}_{\mathrm{hid}}$ & -- \\
Std-NoSkip MLP ($L_2$) & 2-layer LN--GELU ($d_b{=}256$, drop $0.05$, 0 skip), $\mathrm{lr}\in\{3{\times}10^{-4},10^{-3},3{\times}10^{-3}\}\times\mathrm{wd}\in\{10^{-3},10^{-2},5{\times}10^{-2}\}$, 80 ep, bs 256 & Identical 9-cfg grid, target-standardized, 80 ep \\
Unified CG benchmark & $\texttt{max\_seq}{=}384$, 30 warmup + 120 timed replays (unfused HF kernels) & $B\in\{1,8,32\}$, dedicated GPU \\
Fused-engine CG bench. & vLLM-Omni 0.32.0 (\texttt{TritonExperts} FusedMoE + FA2 + MRv2 FULL CG), \texttt{default} \& \texttt{h200\_opt}, 3 passes & -- \\
Merged LoRA CG bench. & 80 Talker $q/k/v/o$ merged in fp32 ($\le 1.4{\times}10^{-6}$ err) vs.\ unmerged, $\texttt{max\_seq}{=}384$, 3 passes & -- \\
NoSkip / Hybrid \method{} & Target-std.\ MLP ($d_b{=}(256,512)$, 0 skip), LR grid, consumer distillation; both + hybrid skip pairings & Target-std.\ MLP ($d_b{=}256$, 0 skip), LR grid; both + hybrid skip pairings ($N{=}40{\times}3$) \\
Official eval decoding & $\tau{=}0.9, k{=}50, \mathrm{rep}{=}1.05$, 3 paired seeds $\{42,142,242\}$ on $N{=}210$ ($\le 240$ fr) + MM $N{=}36$ ($\le 400$ fr) & 3 paired seeds $\{42,142,242\}$ ($\tau{=}0.9, k{=}50$, $\le 200$ fr, $N{=}40{\times}3$) + greedy $N{=}42$ \\
Secondary acoustic eval & \multicolumn{2}{l}{TorchAudio-SQUIM~\citep{kumar2023squim} (16\,kHz): \texttt{SQUIM\_OBJECTIVE} (WB-PESQ, STOI, SI-SDR) + \texttt{SQUIM\_SUBJECTIVE} (same-speaker NMR MOS; 16{,}176 WAVs)} \\
ASR eval (Whisper) & \multicolumn{2}{l}{\texttt{Whisper-large-v3-turbo} (BF16, greedy, \texttt{task="transcribe"}, explicit EN/ZH lang); NFKC + punct strip; \texttt{jiwer} WER/CER} \\
Uncertainty quant. & $2{,}000\times$ paired bootstrap 95\% CIs (item-level, 1-seed \& 3-seed) & $2{,}000\times$ item-level 3-seed averaged bootstrap 95\% CIs ($N{=}40$) \\
\bottomrule
\end{tabular}
\end{table}

\begin{table}[htbp]
\centering
\caption{Complete archive of primary item-level paired bootstrap deltas and $95\%$ confidence intervals ($2{,}000$ resamples on unrounded per-item scores; \textbf{n.s.} marks intervals crossing zero). Each row corresponds to a primary comparison reported in Section~\ref{sec:results}.}
\label{tab:bootstrap_cis}
\scriptsize
\setlength{\tabcolsep}{4.5pt}
\renewcommand{\arraystretch}{0.95}
\begin{tabular}{llllrr}
\toprule
Cohort / Split & Depth & Comparison (Arm A vs.\ Arm B) & Metric & $\Delta$ (A$-$B) & $95\%$ Bootstrap CI \\
\midrule
\multicolumn{6}{l}{\textbf{(a) Qwen3-Omni-30B-A3B Main Bilingual ($N{=}210$, Official Decoding; Tables~\ref{tab:qwen_main}, \ref{tab:qwen_lora_noskip}, \ref{tab:qwen_3seed_squim})}} \\
Bilingual ($N{=}210$) & $K{=}4$ & \method{} ($\mu_{\mathrm{tab}}$) vs.\ Native $K{=}15$ & UTMOS & $-0.073$ & $[-0.100, -0.049]$ \\
Bilingual ($N{=}210$) & $K{=}4$ & \method{} ($\mu_{\mathrm{tab}}$) vs.\ Native $K{=}15$ & AVG ERR (pp) & $+0.47$ & $[-0.40, +1.31]$ (n.s.) \\
Bilingual ($N{=}210$) & $K{=}4$ & Compact $d_b{=}16$ vs.\ $d_b{=}(256,512)$ ($\mu_{\mathrm{tab}}$) & UTMOS & $-0.011$ & $[-0.037, +0.016]$ (n.s.) \\
Bilingual ($N{=}210$) & $K{=}4$ & Retrained $\mu_{\mathrm{emp}}$ vs.\ $\mu_{\mathrm{tab}}$ & UTMOS & $-0.009$ & $[-0.048, +0.024]$ (n.s.) \\
Bilingual ($N{=}210$) & $K{=}2$ & \method{} ($\mu_{\mathrm{tab}}$) vs.\ Talker-Only & UTMOS & $+2.033$ & $[+1.983, +2.080]$ \\
Bilingual ($N{=}210$) & $K{=}2$ & Retrained $\mu_{\mathrm{emp}}$ vs.\ $\mu_{\mathrm{tab}}$ & UTMOS & $+0.085$ & $[+0.038, +0.134]$ \\
Bilingual ($N{=}210$) & $K{=}4$ & \method{} ($\mu_{\mathrm{tab}}$) vs.\ Std-NoSkip MLP ($L_2$) & UTMOS & $+0.176$ & $[+0.138, +0.213]$ \\
Bilingual ($N{=}210$) & $K{=}2$ & \method{} ($\mu_{\mathrm{tab}}$) vs.\ Std-NoSkip MLP ($L_2$) & UTMOS & $+0.903$ & $[+0.837, +0.971]$ \\
Bilingual ($N{=}210$) & $K{=}2$ & \method{} ($\mu_{\mathrm{emp}}$) vs.\ Std-NoSkip MLP ($L_2$) & UTMOS & $+0.988$ & $[+0.917, +1.059]$ \\
Bilingual ($N{=}210$) & $K{=}4$ & NoSkip \method{} vs.\ Std-NoSkip MLP ($L_2$) & UTMOS & $+0.160$ & $[+0.129, +0.191]$ \\
Bilingual ($N{=}210$) & $K{=}2$ & NoSkip \method{} vs.\ Std-NoSkip MLP ($L_2$) & UTMOS & $+0.979$ & $[+0.907, +1.053]$ \\
Bilingual ($N{=}210$) & $K{=}4$ & LoRA-Talker + DCMD-C2W vs.\ \method{} ($d_b{=}16$) & UTMOS & $+0.026$ & $[+0.005, +0.048]$ \\
Bilingual ($N{=}210$) & $K{=}2$ & LoRA-Talker + DCMD-C2W vs.\ \method{} ($d_b{=}16$) & UTMOS & $+0.244$ & $[+0.184, +0.307]$ \\
3-Seed ($N{=}210{\times}3$) & $K{=}4$ & LoRA-Talker + DCMD-C2W vs.\ \method{} ($\mu_{\mathrm{tab}}$) & UTMOS & $+0.013$ & $[-0.002, +0.027]$ (n.s.) \\
3-Seed ($N{=}210{\times}3$) & $K{=}2$ & Retrained $\mu_{\mathrm{emp}}$ vs.\ $\mu_{\mathrm{tab}}$ & UTMOS & $+0.040$ & $[+0.011, +0.069]$ \\
\midrule
\multicolumn{6}{l}{\textbf{(b) Sesame CSM-1B Unseen Speakers (3 Paired Seeds $\times N{=}40$; Table~\ref{tab:csm_main})}} \\
Unseen 3-Seed & $K{=}8$ & \method{} ($d_b{=}256$) vs.\ Std-NoSkip MLP ($L_2$) & UTMOS & $+1.432$ & $[+1.299, +1.565]$ \\
Unseen 3-Seed & $K{=}4$ & \method{} ($d_b{=}256$) vs.\ Std-NoSkip MLP ($L_2$) & UTMOS & $+1.925$ & $[+1.775, +2.078]$ \\
Unseen 3-Seed & $K{=}8$ & \method{} ($d_b{=}256$) vs.\ FrozenSkip MLP ($L_2$) & UTMOS & $+1.159$ & $[+1.023, +1.300]$ \\
Unseen 3-Seed & $K{=}4$ & \method{} ($d_b{=}256$) vs.\ FrozenSkip MLP ($L_2$) & UTMOS & $+1.801$ & $[+1.655, +1.950]$ \\
Unseen 3-Seed & $K{=}8$ & \method{} ($d_b{=}256$) vs.\ Backbone-Only & UTMOS & $+0.231$ & $[+0.206, +0.254]$ \\
Unseen 3-Seed & $K{=}4$ & \method{} ($d_b{=}256$) vs.\ Backbone-Only & UTMOS & $+0.262$ & $[+0.215, +0.307]$ \\
Unseen 3-Seed & $K{=}8$ & \method{} ($d_b{=}256$) vs.\ Cross-mapped (BB$\to$Mimi) & UTMOS & $+0.156$ & $[+0.126, +0.187]$ \\
Unseen 3-Seed & $K{=}4$ & \method{} ($d_b{=}256$) vs.\ Cross-mapped (BB$\to$Mimi) & UTMOS & $+0.426$ & $[+0.371, +0.485]$ \\
Unseen 3-Seed & $K{=}4$ & \method{} $d_b{=}256$ vs.\ $d_b{=}64$ & UTMOS & $+0.288$ & $[+0.137, +0.435]$ \\
Unseen 3-Seed & $K{=}8$ vs.\ $4$ & \method{} ($d_b{=}256$) depth monotonicity & UTMOS & $+0.248$ & $[+0.120, +0.381]$ \\
Unseen 3-Seed & $K{=}8$ vs.\ $4$ & \method{} ($d_b{=}256$) nominal WER difference & EN WER (pp) & $+1.76$ & $[-0.58, +4.42]$ (n.s.) \\
\midrule
\multicolumn{6}{l}{\textbf{(c) Qwen3-Omni Real Multimodal Zero-Shot ($N{=}36$, 12/Modality; Table~\ref{tab:mm_n36})}} \\
Multimodal ($N{=}36$) & $K{=}4$ & \method{} ($\mu_{\mathrm{tab}}$) vs.\ Std-NoSkip MLP ($L_2$) & UTMOS & $+0.196$ & $[+0.109, +0.294]$ \\
Multimodal ($N{=}36$) & $K{=}4$ & Retrained $\mu_{\mathrm{emp}}$ vs.\ $\mu_{\mathrm{tab}}$ & UTMOS & $-0.025$ & $[-0.085, +0.035]$ (n.s.) \\
Multimodal ($N{=}36$) & $K{=}2$ & Retrained $\mu_{\mathrm{emp}}$ vs.\ $\mu_{\mathrm{tab}}$ & UTMOS & $+0.136$ & $[+0.009, +0.296]$ \\
Multimodal ($N{=}36$) & $K{=}2$ & \method{} ($\mu_{\mathrm{emp}}$) vs.\ Std-NoSkip MLP ($L_2$) & UTMOS & $+0.963$ & $[+0.825, +1.105]$ \\
\midrule
\multicolumn{6}{l}{\textbf{(d) Controlled Ablations and Extreme-Depth Diagnostics (Tables~\ref{tab:ablation_2x2_acoustic}, \ref{tab:noskip_asymmetric}, \ref{tab:qwen_baselines_loso})}} \\
Qwen ($N{=}60$ greedy) & $K{=}0$ & \method{} vs.\ FrozenSkip MLP ($L_2$) & UTMOS & $+1.247$ & $[+1.130, +1.354]$ \\
Qwen ($N{=}60$ greedy) & $K{=}0$ & \method{} vs.\ FrozenSkip MLP ($L_2$) & AVG ERR (pp) & $-14.75$ & $[-23.69, -6.17]$ \\
Qwen ($N{=}60$ greedy) & $K{=}2$ & \method{} ($k{=}1$) vs.\ FrozenSkip MLP ($L_2$) & UTMOS & $+1.343$ & $[+1.175, +1.508]$ \\
Qwen ($N{=}60$ greedy) & $K{=}2$ & \method{} ($k{=}1$) vs.\ FrozenSkip MLP ($L_2$) & AVG ERR (pp) & $-8.32$ & $[-14.96, -2.58]$ \\
Qwen ($N{=}60$ greedy) & $K{=}2$ & $k{=}3$ CausalConv1d vs.\ stateless $k{=}1$ & UTMOS & $-0.008$ & $[-0.090, +0.084]$ (n.s.) \\
Qwen ($N{=}60$ greedy) & $K{=}2$ & Full +Perceptual ($512$/20\,ep) vs.\ Base MR-STFT & UTMOS & $+0.098$ & $[+0.036, +0.162]$ \\
CSM 3-Seed & $K{=}8$ & Drop Mimi skip vs.\ keep Mimi skip & UTMOS & $-0.167$ & $[-0.187, -0.147]$ \\
CSM 3-Seed & $K{=}4$ & Drop Mimi skip vs.\ keep Mimi skip & UTMOS & $-0.123$ & $[-0.160, -0.083]$ \\
Qwen ($N{=}210$) & $K{=}4$ & Keep Code2Wav skip vs.\ NoSkip & UTMOS & $+0.016$ & $[+0.004, +0.028]$ \\
\bottomrule
\end{tabular}
\end{table}

\begin{table}[htbp]
\centering
\caption{Companion archive of item-level paired bootstrap deltas and $95\%$ confidence intervals ($2{,}000$ resamples on unrounded per-item scores; \textbf{n.s.} marks intervals crossing zero) covering Asym-Skip ($\gamma{=}(0,1)$) 3-seed/multimodal comparisons, unified stateless $k{=}1$ single-space/LOSO/$K{=}0$ controls, and expressive prosody / multi-turn dialogue evaluations (Tables~\ref{tab:mm_n36}, \ref{tab:qwen_3seed_squim}, \ref{tab:expressive_prosody}, and \ref{tab:qwen_baselines_loso}).}
\label{tab:bootstrap_cis_batchd}
\scriptsize
\setlength{\tabcolsep}{4.3pt}
\renewcommand{\arraystretch}{0.92}
\begin{tabular}{llllrr}
\toprule
Cohort / Split & Depth & Comparison (Arm A vs.\ Arm B) & Metric & $\Delta$ (A$-$B) & $95\%$ Bootstrap CI \\
\midrule
\multicolumn{6}{l}{\textbf{(a) Sesame CSM-1B 3-Seed Independent SQUIM: Asym-Skip $\gamma{=}(0,1)$ ($N{=}40{\times}3$; Table~\ref{tab:qwen_3seed_squim})}} \\
Unseen 3-Seed & $K{=}8$ & Asym-Skip vs.\ Sym-Skip \method{} & WB-PESQ & $+0.128$ & $[+0.037, +0.218]$ \\
Unseen 3-Seed & $K{=}8$ & Asym-Skip vs.\ Sym-Skip \method{} & SQ-MOS & $+0.126$ & $[+0.038, +0.218]$ \\
Unseen 3-Seed & $K{=}8$ & Asym-Skip vs.\ NoSkip \method{} & WB-PESQ & $+0.138$ & $[+0.095, +0.179]$ \\
Unseen 3-Seed & $K{=}8$ & Asym-Skip vs.\ Native $K{=}31$ & WB-PESQ & $-0.039$ & $[-0.145, +0.066]$ (n.s.) \\
Unseen 3-Seed & $K{=}8$ & Asym-Skip vs.\ Native $K{=}31$ & SQ-MOS & $+0.011$ & $[-0.079, +0.099]$ (n.s.) \\
Unseen 3-Seed & $K{=}8$ & Asym-Skip vs.\ Std-NoSkip MLP ($L_2$) & WB-PESQ & $+1.113$ & $[+0.993, +1.237]$ \\
Unseen 3-Seed & $K{=}4$ & Asym-Skip vs.\ Std-NoSkip MLP ($L_2$) & WB-PESQ & $+1.195$ & $[+1.070, +1.327]$ \\
Unseen 3-Seed & $K{=}4$ & Asym-Skip vs.\ NoSkip \method{} & WB-PESQ & $+0.056$ & $[+0.015, +0.104]$ \\
\midrule
\multicolumn{6}{l}{\textbf{(b) Qwen3-Omni 3-Seed ($N{=}210{\times}3$) \& Multimodal ($N{=}36$): Asym-Skip $\gamma{=}(0,1)$ (Tables~\ref{tab:mm_n36}, \ref{tab:qwen_3seed_squim})}} \\
3-Seed ($N{=}210{\times}3$) & $K{=}4$ & Asym-Skip vs.\ Sym-Skip ($\mu_{\mathrm{tab}}$) & UTMOS & $-0.015$ & $[-0.031, +0.001]$ (n.s.) \\
3-Seed ($N{=}210{\times}3$) & $K{=}2$ & Asym-Skip vs.\ Sym-Skip ($\mu_{\mathrm{tab}}$) & UTMOS & $+0.073$ & $[+0.042, +0.102]$ \\
3-Seed ($N{=}210{\times}3$) & $K{=}2$ & Asym-Skip vs.\ Sym-Skip ($\mu_{\mathrm{emp}}$) & UTMOS & $+0.032$ & $[+0.002, +0.063]$ \\
3-Seed ($N{=}210{\times}3$) & $K{=}4$ & Asym-Skip vs.\ Std-NoSkip MLP ($L_2$) & UTMOS & $+0.159$ & $[+0.132, +0.184]$ \\
3-Seed ($N{=}210{\times}3$) & $K{=}2$ & Asym-Skip vs.\ Std-NoSkip MLP ($L_2$) & UTMOS & $+0.979$ & $[+0.933, +1.027]$ \\
Multimodal ($N{=}36$) & $K{=}4$ & Asym-Skip vs.\ Std-NoSkip MLP ($L_2$) & UTMOS & $+0.199$ & $[+0.119, +0.288]$ \\
Multimodal ($N{=}36$) & $K{=}2$ & Asym-Skip vs.\ Std-NoSkip MLP ($L_2$) & UTMOS & $+1.026$ & $[+0.849, +1.218]$ \\
Multimodal ($N{=}36$) & $K{=}2$ & Asym-Skip vs.\ Sym-Skip ($\mu_{\mathrm{tab}}$) & UTMOS & $+0.199$ & $[+0.082, +0.325]$ \\
Multimodal ($N{=}36$) & $K{=}4$ & Asym-Skip vs.\ NoSkip \method{} & WB-PESQ & $+0.045$ & $[+0.011, +0.080]$ \\
\midrule
\multicolumn{6}{l}{\textbf{(c) Unified Stateless $k{=}1$ Single-Space, LOSO \& Extreme $K{=}0$ Controls (Table~\ref{tab:qwen_baselines_loso})}} \\
Bilingual ($N{=}210$) & $K{=}4$ & Asym-Skip vs.\ Single-space C2W (Liu) & UTMOS & $+1.375$ & $[+1.266, +1.482]$ \\
Bilingual ($N{=}210$) & $K{=}2$ & Asym-Skip vs.\ Single-space C2W (Liu) & UTMOS & $+2.397$ & $[+2.333, +2.469]$ \\
Bilingual ($N{=}210$) & $K{=}4$ & Sym-Skip vs.\ Norm-Matched (GIR) & UTMOS & $+1.607$ & $[+1.512, +1.702]$ \\
Bilingual ($N{=}210$) & $K{=}2$ & Sym-Skip vs.\ Norm-Matched (GIR) & UTMOS & $+2.321$ & $[+2.252, +2.396]$ \\
Qwen ($N{=}60$ greedy) & $K{=}2$ & Asym-Skip vs.\ Sym-Skip ($k{=}1$) & WB-PESQ & $+0.135$ & $[+0.048, +0.224]$ \\
LOSO ($N{=}20$ off.) & $K{=}4$ & Sym-Skip vs.\ FrozenSkip MLP ($L_2$) & UTMOS & $+0.192$ & $[+0.077, +0.314]$ \\
LOSO ($N{=}20$ off.) & $K{=}2$ & Sym-Skip vs.\ FrozenSkip MLP ($L_2$) & UTMOS & $+1.020$ & $[+0.711, +1.350]$ \\
LOSO ($N{=}20$ off.) & $K{=}2$ & Asym-Skip vs.\ Sym-Skip ($k{=}1$) & WB-PESQ & $+0.239$ & $[+0.062, +0.404]$ \\
Qwen ($N{=}60$ off.) & $K{=}0$ & Sym-Skip vs.\ FrozenSkip MLP ($L_2$) & UTMOS & $+1.341$ & $[+1.233, +1.439]$ \\
Qwen ($N{=}60$ off.) & $K{=}0$ & Sym-Skip vs.\ FrozenSkip MLP ($L_2$) & AVG ERR (pp) & $-26.46$ & $[-54.82, -9.36]$ \\
\midrule
\multicolumn{6}{l}{\textbf{(d) Expressive Prosody (Qwen $N{=}60$) \& Real 3-Turn Dialogue (CSM $N{=}48$; Table~\ref{tab:expressive_prosody})}} \\
Expressive ($N{=}60$) & $K{=}4$ & Sym-Skip vs.\ Std-NoSkip MLP ($L_2$) & UTMOS & $+0.300$ & $[+0.204, +0.392]$ \\
Expressive ($N{=}60$) & $K{=}2$ & Sym-Skip ($\mu_{\mathrm{emp}}$) vs.\ Std-NoSkip ($L_2$) & UTMOS & $+1.020$ & $[+0.861, +1.177]$ \\
Expressive ($N{=}60$) & $K{=}2$ & Asym-Skip vs.\ Std-NoSkip MLP ($L_2$) & UTMOS & $+1.145$ & $[+1.003, +1.292]$ \\
Expressive ($N{=}60$) & $K{=}2$ & Asym-Skip vs.\ Std-NoSkip MLP ($L_2$) & EmoCos & $+0.0656$ & $[+0.0405, +0.0892]$ \\
Expressive ($N{=}60$) & $K{=}2$ & Asym-Skip vs.\ Sym-Skip ($\mu_{\mathrm{tab}}$) & UTMOS & $+0.292$ & $[+0.195, +0.394]$ \\
Expressive ($N{=}60$) & $K{=}2$ & Asym-Skip vs.\ Sym-Skip ($\mu_{\mathrm{emp}}$) & UTMOS & $+0.126$ & $[+0.017, +0.246]$ \\
CSM 3-Turn ($N{=}48$) & $K{=}8$ & Asym-Skip vs.\ Native $K{=}31$ & UTMOS & $-0.174$ & $[-0.392, +0.048]$ (n.s.) \\
CSM 3-Turn ($N{=}48$) & $K{=}8$ & Asym-Skip vs.\ Native $K{=}31$ & WB-PESQ & $-0.024$ & $[-0.248, +0.201]$ (n.s.) \\
CSM 3-Turn ($N{=}48$) & $K{=}8$ & Asym-Skip vs.\ Sym-Skip \method{} & UTMOS & $+0.327$ & $[+0.101, +0.565]$ \\
CSM 3-Turn ($N{=}48$) & $K{=}8$ & Asym-Skip vs.\ Sym-Skip \method{} & WB-PESQ & $+0.415$ & $[+0.209, +0.630]$ \\
CSM 3-Turn ($N{=}48$) & $K{=}8$ & Asym-Skip vs.\ Std-NoSkip MLP ($L_2$) & UTMOS & $+1.467$ & $[+1.258, +1.667]$ \\
CSM 3-Turn ($N{=}48$) & $K{=}8$ & Asym-Skip vs.\ Std-NoSkip MLP ($L_2$) & EmoCos & $+0.2991$ & $[+0.2167, +0.3766]$ \\
CSM 3-Turn ($N{=}48$) & $K{=}4$ & Asym-Skip vs.\ Std-NoSkip MLP ($L_2$) & UTMOS & $+1.115$ & $[+0.921, +1.302]$ \\
CSM 3-Turn ($N{=}48$) & $K{=}4$ & Asym-Skip vs.\ Sym-Skip \method{} & UTMOS & $+0.192$ & $[-0.027, +0.414]$ (n.s.) \\
\bottomrule
\end{tabular}
\end{table}

\end{document}